\pdfoutput=1
\documentclass[letterpaper,10pt,conference]{ieeeconf}
\IEEEoverridecommandlockouts
\usepackage{amsmath,amssymb,bm,mathtools}
\usepackage{graphicx,booktabs,xcolor,array}
\usepackage{cite}
\usepackage{float}
\floatstyle{ruled}\newfloat{algorithm}{tbp}{loa}\floatname{algorithm}{Algorithm}
\newcounter{algl}
\newlength{\algindent}
\newenvironment{algorithmic}[1][]{\small\setcounter{algl}{0}\setlength{\algindent}{0pt}\begin{list}{}{\setlength{\leftmargin}{1.55em}\setlength{\itemsep}{1pt}\setlength{\parsep}{0pt}}}{\end{list}}
\newcommand{\State}{\stepcounter{algl}\item[\scriptsize\arabic{algl}.]\hspace*{\algindent}}
\newcommand{\Require}{\item[]\textbf{Given} }
\newcommand{\Comment}[1]{\quad{\itshape (#1)}}
\newcommand{\For}[1]{\State\textbf{for} #1 \textbf{do}\addtolength{\algindent}{.7em}}
\newcommand{\While}[1]{\State\textbf{while} #1 \textbf{do}\addtolength{\algindent}{.7em}}

\newcommand{\Repeat}{\State\textbf{repeat}\addtolength{\algindent}{.7em}}
\newcommand{\EndFor}{\addtolength{\algindent}{-.7em}\State\textbf{end for}}
\newcommand{\EndWhile}{\addtolength{\algindent}{-.7em}\State\textbf{end while}}

\newcommand{\Until}[1]{\addtolength{\algindent}{-.7em}\State\textbf{until} #1}

\providecommand{\qed}{\hfill\QED}
\usepackage{tikz}
\usetikzlibrary{calc,arrows.meta}
\usepackage[hidelinks]{hyperref}
\tikzset{
  ic/.style={x=1mm,y=1mm,line cap=round,line join=round},
  icframe/.style={draw=black!25,line width=0.3pt,rounded corners=0.6mm},
  obs/.style={fill=black!55,draw=none},
  nom/.style={line width=0.55pt,black},
  zon/.style={fill=teal!35,draw=teal!70!black,line width=0.35pt},
  sbox/.style={draw=blue!60,dashed,line width=0.3pt},
  bad/.style={red!80!black,line width=0.6pt},
  tgt/.style={fill=green!55!black!70,draw=none},
  lbl/.style={font=\sffamily\fontsize{4.2}{4.4}\selectfont,inner sep=0.3pt},
}
\newcommand{\iczono}[2]{\filldraw[zon] ($(#1)+(-#2,-0.45*#2)$) -- ++(0.9*#2,-0.45*#2) -- ++(1.1*#2,0.45*#2) -- ++(0,0.9*#2) -- ++(-0.9*#2,0.45*#2) -- ++(-1.1*#2,-0.45*#2) -- cycle;}
\newcommand{\icframe}{\useasboundingbox (0,0) rectangle (15.5,10); \draw[icframe] (0,0) rectangle (15.5,10);}
\newcommand{\icarrow}{\tikz[baseline=-0.6ex]\draw[-{Stealth[length=1.2mm]},black!60,line width=0.5pt] (0,0)--(2.6mm,0);}

\newcommand{\IcPlanTrack}{\tikz[ic]{\icframe
  \fill[obs] (6.5,0) rectangle (9,4.6);
  \fill[tgt] (13,7) rectangle (14.6,8.8);
  \draw[nom] (1.5,2) .. controls (5,6) and (9,5.4) .. (13.6,7.8);
  \draw[bad,dashed] (4.2,4.1) .. controls (6,4.2) and (7,3.6) .. (7.6,3.2);
  \node[bad,font=\fontsize{6}{6}\selectfont] at (7.6,3.2) {$\times$};
  }}
\newcommand{\IcZbrsChain}{\tikz[ic]{\icframe
  \fill[obs] (6.5,0) rectangle (9,4.6);
  \fill[tgt] (13,7) rectangle (14.6,8.8);
  \draw[nom] (1.5,2) .. controls (5,6.4) and (9,6) .. (13.6,7.8);
  \foreach \p/\s in {{1.9,2.5}/0.9,{4.3,5.1}/1.0,{7.6,6.4}/1.0,{10.8,7.0}/0.9}{\iczono{\p}{\s}}
  }}

\newcommand{\IcTube}{\tikz[ic]{\icframe
  \fill[obs] (6,0) rectangle (9,3.6); \fill[obs] (6,6.4) rectangle (9,10);
  \draw[black!50,dashed,line width=0.3pt] (5.2,0) rectangle (9.8,4.4); \draw[black!50,dashed,line width=0.3pt] (5.2,5.6) rectangle (9.8,10);
  \fill[orange!35] (0.8,3.6) rectangle (5.0,6.4); \draw[nom] (0.8,5) -- (5.0,5);
  \node[bad,font=\fontsize{6}{6}\selectfont] at (7.5,5) {$\times$};
  }}
\newcommand{\IcZbrsTube}{\tikz[ic]{\icframe
  \fill[obs] (6,0) rectangle (9,3.6); \fill[obs] (6,6.4) rectangle (9,10);
  \draw[nom] (0.8,5) -- (14.5,5);
  \foreach \x/\s in {2/1.6,4.3/1.2,7.5/0.65,10.6/1.2,13.2/1.6}{\iczono{\x,5}{\s}}
  \draw[sbox] (6.25,3.85) rectangle (8.75,6.15);}}

\newcommand{\IcFunnels}{\tikz[ic]{\icframe
  \fill[obs] (7,6) rectangle (10,10);
  \fill[tgt] (12.6,1) rectangle (14.4,2.8);
  \draw[nom] (1.5,7.5) .. controls (6,4) and (9,2.5) .. (13.5,1.9);
  \foreach \x/\y/\a/\b in {3/6.3/2.6/1.6,6.2/4.2/2.7/1.8,9.5/2.9/2.4/1.4}{\draw[blue!70!black,fill=blue!12,line width=0.35pt] (\x,\y) ellipse ({\a} and {\b});}
  \draw[bad] (7.2,6) -- (8.5,6); \node[lbl] at (2.6,1.6) {SOS};}}
\newcommand{\IcZbrsBoxes}{\tikz[ic]{\icframe
  \fill[obs] (7,6) rectangle (10,10);
  \fill[tgt] (12.6,1) rectangle (14.4,2.8);
  \draw[nom] (1.5,7.5) .. controls (6,4) and (9,2.5) .. (13.5,1.9);
  \foreach \x/\y/\s/\w in {3/6.3/1.2/1.8,6.4/4.1/1.1/1.6,9.7/2.9/1.0/1.5}{\draw[sbox] (\x-\w,\y-\w) rectangle (\x+\w,\y+\w); \iczono{\x,\y}{\s}}
  }}

\newcommand{\IcPolyTree}{\tikz[ic]{\icframe
  \draw[black!40,line width=0.3pt] (5,0) -- (5,10) (10.5,0) -- (10.5,10) (5,5) -- (10.5,5);
  \fill[violet!25,draw=violet!70!black,line width=0.35pt] (1.4,2.2) -- (4.2,1.6) -- (4.6,4.2) -- (2,4.6) -- cycle;
  \fill[violet!25,draw=violet!70!black,line width=0.35pt] (6,6) -- (9.4,5.8) -- (9.8,8.6) -- (6.4,8.8) -- cycle;
  \fill[violet!25,draw=violet!70!black,line width=0.35pt] (11.4,2) -- (14.4,2.4) -- (14,4.8) -- (11.2,4.4) -- cycle;
  \draw[-{Stealth[length=1mm]},black!70,line width=0.4pt] (4.6,3.6) -- (6.3,6.4); \draw[-{Stealth[length=1mm]},black!70,line width=0.4pt] (9.6,6.6) -- (11.6,4.3);
  \node[lbl] at (7.8,2.2) {MIP};}}
\newcommand{\IcZbrsSmooth}{\tikz[ic]{\icframe
  \draw[nom] (1.5,2.5) .. controls (5,9) and (10,1) .. (14,7.5);
  \foreach \p/\s in {{2.6,4.4}/0.9,{5.6,6.3}/0.9,{8.6,4.4}/0.9,{11.7,4.4}/0.9,{13.6,6.7}/0.8}{\iczono{\p}{\s}}
  }}

\newcommand{\IcSmartAbs}{\tikz[ic]{\icframe
  \fill[tgt] (12.6,6.4) rectangle (14.6,8.4);
  \foreach \x/\y/\a/\b in {2.6/2.8/2.2/1.6,7.0/4.6/2.4/1.8,11.2/6.4/1.9/1.4}{\draw[blue!70!black,fill=blue!12,line width=0.35pt] (\x,\y) ellipse ({\a} and {\b});}
  \draw[-{Stealth[length=1mm]},black!70,line width=0.4pt] (3.6,3.6) -- (5.6,4.3); \draw[-{Stealth[length=1mm]},black!70,line width=0.4pt] (8.4,5.4) -- (10.4,6.2);
  \node[lbl] at (3.2,8.4) {SDP};}}
\newcommand{\IcZbrsSegment}{\tikz[ic]{\icframe
  \fill[tgt] (12.6,6.4) rectangle (14.6,8.4);
  \draw[nom] (1.6,2.2) .. controls (6,3.4) and (9,5) .. (13.4,7.4);
  \foreach \x/\y in {2.2/2.4,3.9/2.8,5.6/3.3,7.3/4.0,9.0/4.8,10.7/5.7,12.2/6.6}{\iczono{\x,\y}{0.7}}
  \node[lbl] at (3.2,8.4) {QP};}}

\newcommand{\IcForward}{\tikz[ic]{\icframe
  \fill[tgt] (12.4,6.6) rectangle (14.4,8.6);
  \fill (1.8,2.5) circle (0.45);
  \foreach \a in {-18,-6,6,18,30}{\draw[black!60,line width=0.35pt] (1.8,2.5) -- ++(\a:4);}
  \foreach \x/\y/\r in {6.6/3.6/1.2,10.6/5.2/2.0}{\draw[orange!80!black,dashed,line width=0.4pt,fill=orange!12] (\x,\y) circle (\r);}
  \foreach \x/\y in {10.0/5.6,11.4/4.6,9.6/4.4,11.0/6.4,10.4/5.0}{\fill[orange!80!black] (\x,\y) circle (0.25);}
  }}
\newcommand{\IcBackward}{\tikz[ic]{\icframe
  \fill[tgt] (12.4,6.6) rectangle (14.4,8.6);
  \foreach \p/\s in {{10.6,6.2}/1.3,{7.6,4.6}/1.2,{4.6,3.2}/1.1}{\iczono{\p}{\s}}
  \draw[-{Stealth[length=1mm]},black!70,line width=0.45pt] (12.6,7.0) .. controls (9,5.6) and (6,3.6) .. (2.2,2.2);
  }}

\newcommand{\IcGrid}{\tikz[ic]{\icframe
  \foreach \i in {1,...,14}{\draw[black!35,line width=0.2pt] (\i,0) -- (\i,10);}
  \foreach \j in {1,...,9}{\draw[black!35,line width=0.2pt] (0,\j) -- (15.5,\j);}
  \fill[blue!25,opacity=0.8] (6,3) rectangle (11,8); \fill[tgt] (12,7) rectangle (14,9);
  }}
\newcommand{\IcSampled}{\tikz[ic]{\icframe
  \fill[tgt] (12,7) rectangle (14,9);
  \draw[nom] (13,8) .. controls (9,8) and (8,3) .. (2,2.2);
  \draw[nom] (8.6,5.4) .. controls (6,7.4) .. (2.4,8);
  \foreach \p/\s in {{10.6,7.4}/0.8,{8.9,5.2}/0.8,{6.4,3.0}/0.8,{3.6,2.4}/0.8,{6.2,6.9}/0.75,{3.6,7.8}/0.75}{\iczono{\p}{\s}}
  }}

\newcommand{\IcOnline}{\tikz[ic]{\icframe
  \fill (2,5) circle (0.5);
  \node[draw,rounded corners=0.4mm,fill=black!8,lbl,minimum width=5mm,minimum height=3mm] (o) at (8.2,5) {NLP};
  \draw[-{Stealth[length=1mm]},line width=0.4pt] (2.6,5) -- (o.west); \draw[-{Stealth[length=1mm]},line width=0.4pt] (o.east) -- (14.6,5);
  }}
\newcommand{\IcLPCtrl}{\tikz[ic]{\icframe
  \iczono{3.6,5}{2.0}\iczono{11.6,5}{2.0}
  \fill (3.2,5.4) circle (0.45);
  \draw[-{Stealth[length=1mm]},line width=0.45pt] (3.6,5.4) .. controls (6.8,7.6) and (9,7.2) .. (11.2,5.6);
  \node[lbl] at (7.6,8.6) {LP};
  \node[lbl] at (3.6,1.4) {$\Lambda_k$}; \node[lbl] at (11.6,1.4) {$\Lambda_{k+1}$};}}

\newcommand{\IcElasticTube}{\tikz[ic]{\icframe
 \draw[nom] (1,3) --(5,4)--(9,6)--(14,7);
 \foreach \x/\y/\s in {1.8/3.2/0.8,5/4/1.3,9/6/1.8,13.4/6.9/1.4}{
 \begin{scope}[shift={(\x,\y)},scale=\s]
 \filldraw[orange!30,draw=orange!75!black,line width=0.35pt] (-1,0)--(-0.5,-0.85)--(0.5,-0.85)--(1,0)--(0.5,0.85)--(-0.5,0.85)--cycle;
 \end{scope}}}}
\newcommand{\IcParallelTube}{\tikz[ic]{\icframe
 \draw[nom] (1.5,2.6)--(5.2,4)--(9.5,5.7)--(13.5,7.2);
 \foreach \x/\y/\w/\h in {1.5/2.6/0.65/0.8,5.2/4/1.0/1.7,9.5/5.7/1.5/1.1,13.5/7.2/1.15/1.8}{
 \begin{scope}[shift={(\x,\y)},xslant=0.3]
 \filldraw[fill=orange!30,draw=orange!75!black,line width=0.35pt] (-\w,-\h) rectangle (\w,\h);
 \end{scope}}}}
\newcommand{\IcTubeTree}{\tikz[ic]{\icframe
 \draw[nom] (2,8)--(5.5,6.8)--(9,5)--(13.5,5);
 \draw[nom] (2,2)--(5.5,3.2)--(9,5);
 \foreach \p/\s in {{2,8}/1.4,{2,2}/1.4,{5.5,6.8}/1.1,{5.5,3.2}/1.1,{9,5}/1.2}{\iczono{\p}{\s}}
 \fill[tgt] (12.4,3.9) rectangle (14.6,6.1);}}

\newcommand{\ztree}{Z-Tree}                     % a zonotope tree
\newcommand{\ztrees}{Z-Trees}
\newcommand{\R}{\mathbb{R}}

\newcommand{\Ns}{{\color{blue}N_{\mathrm{steps}}}}
\newcommand{\Dr}[1]{{\color{blue}\tilde D_{#1}}}
\newcommand{\pr}[1]{{\color{blue}\tilde p_{#1}}}
\newcommand{\U}{\mathcal{U}}
\newcommand{\W}{\mathcal{W}}
\newcommand{\Xs}{\mathcal{X}_{\mathrm{s}}}
\newcommand{\Xt}{\mathcal{X}_{\mathrm{t}}}
\newcommand{\Xd}{\mathcal{X}_{\mathrm{d}}}
\newcommand{\Bx}{\mathcal{B}_{x,k}}
\newcommand{\Bu}{\mathcal{B}_{u,k}}
\newcommand{\Pre}{\mathrm{Pre}}
\newcommand{\zono}[2]{\langle #1,\,#2\rangle}
\newcommand{\diag}{\mathrm{diag}}
\newcommand{\IH}{\mathrm{IH}}
\newcommand{\xn}{\tilde{x}}
\newcommand{\un}{\tilde{u}}
\newcommand{\wb}{\overline{w}}
\newcommand{\one}{\mathbf{1}}
\newcommand{\abs}[1]{\lvert #1\rvert}
\newcommand{\norm}[1]{\lVert #1\rVert}
\newcommand{\hinterval}[1]{\mathopen{[\![}#1\mathclose{]\!]}}
\newcommand{\ivl}[1]{\boldsymbol{[}#1\boldsymbol{]}}

\newtheorem{theorem}{Theorem}
\newtheorem{lemma}{Lemma}
\newtheorem{proposition}{Proposition}
\newtheorem{corollary}{Corollary}
\newtheorem{assumption}{Assumption}

\newtheorem{problem}{Problem}

\newtheorem{remark}{Remark}

\graphicspath{{./}}
\allowdisplaybreaks[1]
\title{\LARGE\bfseries Zonotope Trees: Robust Motion Planning via Backward Reachability}
\author{Mohamed Serry$^{1,2}$ and Jun Liu$^{1}$%
\\[0.55em]\parbox{0.86\textwidth}{\centering\normalsize\itshape\textcolor{red}{Working manuscript, version of December 31, 2026. Changes in this version are shown in blue: a refined selection of the node to extend, a revised steering and two-pass refinement of the edges, updated numerical examples, and a shortened and clarified presentation.}}%
\thanks{$^{1}$Department of Applied Mathematics, University of Waterloo, Waterloo, ON, Canada.}%
\thanks{$^{2}$Department of Mechanical and Mechatronics Engineering, University of Waterloo, Waterloo, ON, Canada.}%
\thanks{Correspondence to Mohamed Serry at \texttt{mserry@uwaterloo.ca}. Jun Liu can be reached at \texttt{j.liu@uwaterloo.ca}.}%
\thanks{This work was supported in part by the Natural Sciences and Engineering Research Council of Canada (NSERC).}}
\hypersetup{pdftitle={Zonotope Trees: Robust Motion Planning via Backward Reachability},pdfauthor={Mohamed Serry and Jun Liu}}
\begin{document}
\maketitle
\thispagestyle{empty}
\pagestyle{empty}

\begin{abstract}
We present zonotope trees (\ztrees{}) for discrete-time nonlinear systems with bounded additive disturbances. The planner grows a tree backward from the target, with each edge associated with a sequence of {\color{blue}zonotopic backward reachable sets} along a synthesized nominal trajectory. These sets certify that, from every state in each zonotope, an admissible control input exists that steers the system into the next zonotope for all admissible disturbances. {\color{blue}The sets lie in local safe boxes, which enforce the state constraints and avoid obstacles at every step, and the controls respect their input bounds.} {\color{blue}The key step is the computation of these sets along an edge. Rather than propagating sets backward, we propagate a zonotopic template forward under affine feedback and enlarge it in two passes of sequential convex programming. The first pass scales the generators with the feedback fixed; the second also optimizes the input maps, so that an admissible input is only required to exist. Nodes are selected for extension by comparing certified sets rather than nominal states. The order of the templates is reduced during the forward propagation, which keeps both passes tractable and does not affect soundness, since any template yields a valid certificate. We adopt sufficient linear conditions for set containment, coupled to a bound on the linearization error, which certify that scaled zonotopes are subsets of the actual backward reachable sets.} We establish the soundness of the resulting tree. Numerical examples illustrate the proposed approach using three perturbed systems relevant to autonomous vehicle applications, namely a four-state kinematic bicycle, a six-state planar quadrotor, and a nine-state reduced-order three-dimensional quadrotor.
\end{abstract}

\section{Introduction}\label{sec:intro}

Motion planning is central to the design of autonomous systems, such as robots and aerial and ground vehicles. It involves synthesizing control inputs that steer a system to a desired target set while avoiding unsafe states and respecting state and input constraints. In robust motion planning, safety and reachability must be guaranteed despite disturbances and uncertainties. For example, a vehicle approaching a narrow passage may have sufficient clearance along a nominal trajectory but insufficient control authority to compensate for a disturbance, thereby compromising safety. Likewise, two nominal trajectories connecting the same state to the target may both be feasible, yet only one may admit a neighbourhood of initial states from which safe arrival can be guaranteed. Planning should therefore account for the deviations from a nominal trajectory that can be compensated for. {\color{blue}Table~\ref{tab:gaps} summarizes the approaches reviewed below, their limitations and how \ztrees{} address them.}

\subsection*{Nominal and tracking-aware planning}
A common approach is to first generate a nominal trajectory from the initial state to the target \cite{LaValle06}. This can be done by trajectory optimization \cite{ChenZhanTomizuka19,ZhaoLinTomizuka18,KurtzLin20} or by sampling-based search, such as rapidly-exploring random trees (RRT) and their asymptotically optimal and kinodynamic variants \cite{LaValleKuffnerJr01,KaramanFrazzoli10,KaramanFrazzoli11,WebbvandenBerg13,LiLittlefieldBekris16}. A tracking controller is then designed to keep the system close to the nominal trajectory \cite{GraichenTreuerZeitz07,LeeLeokMcClamroch10}. When planning and controller design are decoupled, however, nothing guarantees that the tracking error can be compensated for without violating the state or input constraints. Uncertainty-aware sampling-based planners propagate state distributions along candidate trajectories and bound collision probabilities \cite{LudersKothariHow10,vandenBergAbbeelGoldberg11}. {\color{blue}These guarantees, however, are probabilistic rather than worst-case, are derived for linear (or linearized) systems with Gaussian disturbances, and are evaluated along a given trajectory under a given feedback law. They do not certify a set of initial states from which arrival at the target is ensured for every admissible disturbance.}

Control contraction metrics \cite{SinghLandryMajumdarSlotinePavone19,ZhaoLakshmananAckermanGahlawatPavoneHovakimyan22} and FaSTrack \cite{HerbertEtAl17,ChenEtAl21FaSTrack} provide tracking-error bounds, based on invariant sets, that can be incorporated into the planning process. {\color{blue}For contraction metrics, however, the bounds require solving sum-of-squares (SOS) programs, which approximate nonpolynomial dynamics by polynomial ones, their verification typically relies on sampling without formal guarantees, and the feedback requires geodesics, which can only be computed approximately.} For some differentially flat systems, such as quadrotor UAVs, closed-form, asymptotically decaying tracking-error bounds can be incorporated into geometric trajectory synthesis \cite{SerryYuanChangLiu26}, which makes planning for such systems efficient. However, these bounds apply uniformly to all trajectories satisfying prescribed constraints, and they cannot be trivially extended to other classes of autonomous systems. Alternatively, safety filters based on control barrier functions, Hamilton--Jacobi value functions or predictive control \cite{AmesEtAl17,FukudaSatohSakata20,WabersichEtAl23} can modify the nominal control input online to enforce safety. Safety alone, however, does not ensure that the system reaches the target, and computing barrier or value functions with formal guarantees is not trivial.

\subsection*{Tube-based model predictive control (TMPC)}
TMPC accounts for uncertainty explicitly by constructing, over a finite prediction horizon, a sequence of sets (tube cross-sections) that contain the possible states of the system under feedback \cite{LangsonChryssochoosRakovicMayne04,MayneSeronRakovic05}. The cross-sections and their feedback laws are constrained to satisfy the state and input constraints for all admissible disturbances. In rigid TMPC, the cross-sections are translates of a fixed set \cite{FontesRakovicKolmanovsky17}, whereas more flexible tube parameterizations allow their size and shape to vary along the horizon. Nonlinear TMPC can exploit varying tube sizes \cite{KohlerSolopertoMullerAllgower21,RakovicDaiXia22,SasfiZeilingerKohler23}. Configuration-constrained TMPC \cite{VillanuevaMullerHouska24} provides a framework for jointly optimizing polytopic cross-sections and the control inputs at their vertices for uncertain linear systems. Zonotopic tube parameterizations have also been considered in \cite{DiaconescuEtAl24,ZhangPleusAlthoff26}.

These methods incorporate robust constraint satisfaction into trajectory and controller design. In a typical receding-horizon implementation, however, an optimization problem is solved online from the current state, and recursive feasibility and convergence to a target depend on additional conditions, such as appropriate terminal constraints and terminal controllers. If arrival at a prescribed terminal set is required within a fixed prediction horizon, the problem may be infeasible even when a robustly feasible trajectory exists over a longer horizon. Moreover, including nonconvex state constraints, such as obstacle avoidance, directly in the online optimization can substantially increase its computational complexity, particularly in cluttered environments.

\subsection*{Reachability analysis}
Robust backward reachability provides a natural framework for {\color{blue}robust motion planning}. Grid-based Hamilton--Jacobi methods approximate value functions that characterize robust reachable sets \cite{BansalEtAl17,Mitchell07}. Abstraction-based methods replace the system by a finite state model and synthesize correct-by-construction controllers \cite{Tabuada09,i14sym,ZamaniPolaMazoTabuada12}, with mature tools \cite{RunggerZamani16,LiLiu18}. Lazy and smart abstractions seek to construct only the part of the abstraction required for the task \cite{EgidioAlvesLimaJungers22,CalbertEgidioJungers24,CalbertBanseLegatJungers24}. Discretizing an entire high-dimensional state space, however, can have a cost exponential in the state dimension.

Iterative set-propagation methods \cite{AlthoffFrehseGirard21} avoid state-space gridding by representing sets with ellipsoids {\color{blue}\cite{KurzhanskiValyi97,KurzhanskiyVaraiya07}}, zonotopes \cite{Girard05,GirardLeGuernicMaler06,Althoff10}, constrained zonotopes \cite{ScottRaimondoMarsegliaBraatz16,RaghuramanKoeln22} or polytopes, and accounting for nonlinear dynamics through conservative linearization or hybridization \cite{AsarinDangGirard03,AlthoffStursbergBuss08,GirardMartin11}. While over-approximations of forward reachable sets are useful for verification, under-approximations of \emph{robust backward} reachable sets identify states from which arrival at the target can be guaranteed. Inner and backward approximations have been developed for linear systems with constrained zonotopes \cite{YangZhangJeanninOzay22} and ellipsoids \cite{KurzhanskiyVaraiya11}, for high-dimensional systems by Lagrangian methods \cite{MaidensKaynamaMitchellOishiDumont13}, for polynomial systems by SOS optimization \cite{YinArcakPackardSeiler21,XueFranzleZhan19}, for nonlinear systems from outer approximations or with the Minkowski difference \cite{KochdumperAlthoff20,WetzlingerKulmburgAlthoff24}, for nonlinear control systems with disturbances \cite{GoubaultPutot20}, and for linear systems with inputs \cite{SerryLiu22}. Reachability has also been incorporated directly into controller synthesis through reachset-based interpolation control \cite{SchurmannAlthoff17} and reachability-based trajectory design \cite{KousikEtAl20}.

In our earlier work \cite{SerryYangOzayLiuACC}, we compute zonotopic under-approximations of the backward reachable sets along a prescribed nominal trajectory of a nonlinear system using under-approximating zonotopic operators for the Minkowski difference and intersection. The resulting sets are used to synthesize a tracking controller by simple optimization. Since the nominal trajectory is prescribed, however, the backward computation may terminate prematurely when insufficient margins are available to accommodate the disturbances and the nonlinear approximation errors. This motivates the integration of trajectory selection and backward reachability analysis into the planning process in {\color{blue}the present work}.

{\color{blue}\emph{The present work also differs from \cite{SerryYangOzayLiuACC} in how the under-approximation is obtained.} There, each set is computed from its successor by explicit under-approximating operators for the Minkowski difference and the intersection. Here, we adopt linear conditions which certify that \emph{scaled} zonotopes are subsets of the actual backward reachable sets. The scaling factors and the certificate maps are unknowns, so no set difference or intersection has to be computed, and the sets can be optimized jointly along an edge.}

\subsection*{Reachability-based planning and trees of certified sets}
Reachability-guided sampling \cite{Shkolnik09}, incremental search for reachability analysis \cite{BhatiaFrazzoli04,PlakuKavrakiVardi09} and R3T \cite{WuSadraddiniTedrake20} use (approximate) forward reachable sets to guide exploration. Robust-RRT \cite{WuLewSoloveySchmerlingPavone22} propagates forward reachable sets under a prescribed controller and bounded uncertainty; its probabilistic completeness result relies on exact reachable sets, for which sampled approximations are used in practice. Zonotopes are also employed in geometric planners such as HZ-MP \cite{XieBetzAlanwar26}, where constrained zonotopes encoded as a hybrid zonotope represent obstacle-free regions rather than reachable sets. Forward-reachability-based planners typically explore from the initial state toward the target. In contrast, we seek to explore backward from the target so that each certified set represents a collection of states with a guaranteed continuation to the target.

The composition of certified sets and their associated controllers has been studied extensively in the context of sequential composition of funnels \cite{BurridgeRizziKoditschek99}. LQR-trees \cite{Tedrake10,Reist16} cover the state space with funnels along time-varying LQR trajectories, certified by SOS programming or estimated by simulation. Funnel libraries \cite{MajumdarTedrake17} extend this approach to systems with bounded disturbances. SOS certificates can be computationally demanding, and the application of polynomial certificates to nonpolynomial dynamics requires appropriately bounded approximation errors. Simulation-based estimates alone do not certify all admissible disturbance sequences. Sampling-based polytopic trees \cite{SadraddiniTedrake19trees} grow trees of polytopes backward from the target for piecewise-affine systems without disturbances, combining trajectory optimization and set computation in a mixed-integer program for each extension.

Smart abstractions \cite{CalbertEgidioJungers24} grow a tree of ellipsoidal cells backward from the target through an RRT-like procedure with RRT$^\ast$ rewiring. Each transition is certified by an affine feedback law designed via semidefinite programming, using a linearization and a Lipschitz bound on the remainder. Obstacles are avoided by shrinking the ellipsoids, and a shortest-path search on the resulting graph yields a controller. The approach builds on state-feedback abstractions with ellipsoidal cells \cite{EgidioAlvesLimaJungers22}, is implemented in Dionysos.jl \cite{CalbertBanseLegatJungers24}, and is further developed in \cite[Ch.~8]{Calbert24thesis}; the underlying simulation relations are characterized in \cite{CalbertGirardJungers26}. {\color{blue}Zonotopes do not generalize ellipsoids: neither family contains the other. Ellipsoids have a compact representation, a smooth boundary, and a mature calculus based on quadratic forms and semidefinite programming. Zonotopes, in contrast, are closed under linear maps and Minkowski sums, so propagating a set through the linearized dynamics and adding a zonotopic bound on the disturbance or the remainder is exact, whereas the sum of two ellipsoids is generally not an ellipsoid and must be over-approximated. In addition, a zonotope may have more generators than the state dimension, which allows more flexible shapes, and box-shaped input bounds are handled directly.}

\subsection*{Proposed approach}
We propose zonotope trees (\ztrees{}) for discrete-time nonlinear systems with bounded additive disturbances. The tree is grown backward from the target. Each edge is associated with a nominal trajectory and a sequence of zonotopes. The zonotopes and the corresponding control laws certify that every state in the initial zonotope of an edge can be steered into its parent set for all admissible disturbance sequences. {\color{blue}At every step, each zonotope must lie in a local safe box that enforces the state constraints and avoids the obstacles, and the control laws respect the input bounds.} Composing such edges yields a certified continuation to the target from every state in every node of the tree (Fig.~\ref{fig:overview}).

{\color{blue}This overcomes several limitations of the approaches in Table~\ref{tab:gaps}. Planning and certification are performed together, rather than certifying a given trajectory afterwards. The certificates hold for all admissible disturbances, rather than probabilistically or through simulation. Nonlinear dynamics are handled by conservative linearization with a rigorous error bound, without polynomial approximations or SOS programs. The cost of each step grows polynomially with the state dimension, without state-space gridding, and the certified sets and their control laws are retained and reused.} {\color{blue}The certificates also guide the growth of the tree: parents are selected by comparing certified sets rather than distances between nominal states, and only the selected edge is refined.}

\paragraph*{Contributions} Table~\ref{tab:gaps} places the method in the context of related approaches. The main contributions are as follows.
\begin{enumerate}
\item We develop {\color{blue}zonotope} trees of certified backward reachable sets, with soundness guarantees, for discrete-time nonlinear systems with bounded additive disturbances, input constraints, state constraints and obstacles (Theorem~\ref{thm:sound}).
{\color{blue}\item We compute the certified sets of an edge from forward-propagated templates and enlarge them in two passes of sequential convex programming. The second pass optimizes the input maps and only requires an admissible input to exist (Theorem~\ref{cor:chain} and Proposition~\ref{cor:joint}).
\item We guide the growth of the tree by certified sets. Candidate parents are ranked by a cost-to-go metric with a penalty on nodes whose extensions gave thin sets, and the parent is chosen through the distance from the sample to the certified sets and through their disturbance share (Section~\ref{sec:select}).}
\item We show through numerical examples, covering perturbed systems with four to nine states, that the approach is effective and scalable in addressing reachability tasks under uncertainty{\color{blue}, and we compare its set propagation with the ellipsoidal extension step of smart abstractions (Section~\ref{sec:ellipsoids})}.
\end{enumerate}

\begin{table*}[!tp]
\centering\footnotesize
\caption{Comparison of planning and control methods with \ztrees{}. The sketches show each approach (left) and \ztrees{} (right). Grey boxes denote obstacles, green squares targets, black curves nominal trajectories, orange regions tracking bounds or tube sections, teal hexagons certified zonotopes and dashed blue boxes safe regions.}\label{tab:gaps}
\renewcommand{\arraystretch}{1.1}
\newcommand{\sk}[2]{#1\,\raisebox{3.6mm}{\icarrow}\,#2}
\begin{tabular}{@{}>{\raggedright\arraybackslash}m{0.21\linewidth}>{\raggedright\arraybackslash}m{0.22\linewidth}>{\centering\arraybackslash}m{36mm}>{\raggedright\arraybackslash}m{0.28\linewidth}@{}}
\toprule
Approach & {\color{blue}Limitation} & Sketch & {\color{blue}How \ztrees{} overcome it}\\\midrule
Plan-then-track \cite{LaValleKuffnerJr01,KaramanFrazzoli11,LiLittlefieldBekris16,GraichenTreuerZeitz07}; certificates along given trajectories \cite{SerryYangOzayLiuACC} & {\color{blue}The plan ignores the tracking error, and a certificate computed afterwards may fail, for example when the backward computation along a prescribed trajectory terminates prematurely.} & \sk{\IcPlanTrack}{\IcZbrsChain} & Trajectories and certified sets are generated together; a trajectory is kept only as far as its sets can be certified, and every node of the tree is a certified set (Theorem~\ref{thm:sound}).\\\midrule
Contraction metrics \cite{SinghLandryMajumdarSlotinePavone19}, FaSTrack \cite{ChenEtAl21FaSTrack}, UAV reach--avoid control \cite{SerryYuanChangLiu26} & {\color{blue}Trajectory-independent tracking bounds can exclude narrow passages; contraction-metric bounds typically rely on SOS programs, which approximate nonpolynomial dynamics by polynomial ones, and on sampling without formal guarantees.} & \sk{\IcTube}{\IcZbrsTube} & Local safe boxes bound the zonotopes at each step. The sets can shrink near obstacles and grow where more clearance is available. {\color{blue}Nonlinear dynamics are handled by conservative linearization, with a rigorous bound on the linearization error, so no polynomial approximation is needed.}\\\midrule
Tube-based MPC: rigid \cite{FontesRakovicKolmanovsky17}, nonlinear \cite{KohlerSolopertoMullerAllgower21,RakovicDaiXia22}, polytopic \cite{VillanuevaMullerHouska24} and elastic zonotopic TMPC \cite{DiaconescuEtAl24} & {\color{blue}Fixed-horizon feasibility and nonconvex obstacle constraints can complicate the online optimization.} & \sk{\IcElasticTube}{\IcTubeTree} & Certified edges are composed without prescribing a global arrival horizon; local safe boxes give componentwise safety constraints during refinement. Certified continuations are retained and reused.\\\midrule
Zonotopic TMPC for linear systems with additive and parametric uncertainty \cite{ZhangPleusAlthoff26} & {\color{blue}Linear dynamics, with a fixed gain and online scaling of parallelotopes.} & \sk{\IcParallelTube}{\IcZbrsChain} & For nonlinear dynamics with additive disturbances, the second pass optimizes the input maps and the scaling factors of the generators jointly. It admits higher-order zonotopes without enumerating facets.\\\midrule
Funnels, LQR-trees and funnel libraries \cite{BurridgeRizziKoditschek99,Tedrake10,Reist16,MajumdarTedrake17} & {\color{blue}SOS certificates are computationally demanding, and simulation-based estimates do not certify all admissible disturbance sequences.} & \sk{\IcFunnels}{\IcZbrsBoxes} & Zonotopes with many generators; the input box and the safe box are constraints of every step, so every set respects input bounds and obstacles; certificates use closed-form operations and {\color{blue}convex programs}. {\color{blue}Nonlinear dynamics are handled by conservative linearization, so neither SOS programs nor polynomial approximations are needed.}\\\midrule
Polytopic trees \cite{SadraddiniTedrake19trees} & {\color{blue}Piecewise-affine dynamics without disturbances, and one mixed-integer program per extension.} & \sk{\IcPolyTree}{\IcZbrsSmooth} & Smooth nonlinear dynamics with a rigorous linearization-error bound, bounded disturbances, and closed-form set propagation refined by {\color{blue}convex programs}.\\\midrule
State-feedback and smart abstractions \cite{EgidioAlvesLimaJungers22,CalbertEgidioJungers24,CalbertBanseLegatJungers24} & {\color{blue}One ellipsoid and one affine feedback per transition, designed by semidefinite programming, with a Lipschitz bound on the linearization remainder.} & \sk{\IcSmartAbs}{\IcZbrsSegment} & Zonotopes along whole trajectory segments; Hessian enclosures by interval arithmetic; joint allocation of input and successor coefficients; no semidefinite programs.\\\midrule
R3T \cite{WuSadraddiniTedrake20}, Robust-RRT \cite{WuLewSoloveySchmerlingPavone22}, CC-RRT \cite{LudersKothariHow10}, LQG-MP \cite{vandenBergAbbeelGoldberg11} & {\color{blue}Forward sets of a fixed or open-loop controller, sampled approximations of reachable sets, or probabilistic guarantees for linear-Gaussian models.} & \sk{\IcForward}{\IcBackward} & The tree grows backward from the target; its nodes are rigorous under-approximations of backward reachable sets, and the controller is designed edge by edge with the sets.\\\midrule
Hamilton--Jacobi reachability \cite{BansalEtAl17,Mitchell07}, abstractions \cite{Tabuada09,i14sym,RunggerZamani16,LiLiu18} & {\color{blue}State-space discretization, with a cost exponential in the state dimension.} & \sk{\IcGrid}{\IcSampled} & No gridding: the cost of a step is polynomial in the state dimension and the zonotope order, and only neighbourhoods of sampled trajectories are certified.\\\midrule
MPC-based tracking \cite{LangsonChryssochoosRakovicMayne04}, safety filters \cite{AmesEtAl17,WabersichEtAl23} & {\color{blue}Online replanning or correction of the nominal control; formal barrier or value functions are not trivial to compute.} & \sk{\IcOnline}{\IcLPCtrl} & For input-affine dynamics, a feasible LP at each step. Forward certificates also admit explicit affine feedback.\\
\bottomrule
\end{tabular}
\end{table*}

Section~\ref{sec:notation} introduces the notation, and Section~\ref{sec:problem} defines the task. {\color{blue}Section~\ref{sec:overview} outlines the approach, whose steps are developed in the following sections: sampling (Section~\ref{sec:sampling}), steering of candidate trajectories (Section~\ref{sec:steer}), forward reachable sets and selection (Section~\ref{sec:step}), refinement (Section~\ref{sec:qp}), and tree growth and feedback (Section~\ref{sec:tree}).} Section~\ref{sec:examples} presents the numerical examples and a comparison with the ellipsoidal extension step of smart abstractions, and Section~\ref{sec:conclusion} concludes the paper and states its limitations. The appendices give implementation details and additional proofs.

\section{Notation}\label{sec:notation}
We write $\R$ and $\mathbb Z$ for the real numbers and the integers, respectively.
For real $a\le b$, we denote the closed interval by $[a,b]$, the open interval by $]a,b[$ and the half-open intervals by $[a,b[$ and $]a,b]$. Replacing the comma by a semicolon restricts an interval to the integers. For example, $[a;b]=[a,b]\cap\mathbb Z$.

Inequalities between vectors or matrices are entrywise. In particular, $a<b$ in $\R^n$ means that $a_i<b_i$ for every $i\in[1;n]$.
For $a,b\in(\R\cup\{-\infty,+\infty\})^n$ with $a\le b$, the closed \emph{hyperinterval} (or \emph{box}) is $\hinterval{a,b}=\{x\in\R^n\mid a\le x\le b\}$. For finite endpoints, $\hinterval{a,b}=\prod_{i=1}^n[a_i,b_i]$, with $c=\operatorname{center}(\hinterval{a,b})=(a+b)/2$ and $r=\operatorname{radius}(\hinterval{a,b})=(b-a)/2$. Thus $\hinterval{a,b}=\{x\in\R^n\mid\abs{x-c}\le r\}$. Unless stated otherwise, boxes are bounded.

We write $\mathbf 0_n$ and $\one_n$ for the zero vector and the vector of ones in $\R^n$, $\mathbf e_i$ for the $i$th coordinate vector and $I_n$ for the identity matrix. We omit dimensions when clear.
Absolute values and the product $\circ$ are also entrywise. For $d\in\R^n$, $\diag(d)\in \mathbb{R}^{n\times n}$ has diagonal entries $d_1,\ldots,d_n$ and zeros elsewhere.
For $A\in\R^{n\times m}$, $A^\dagger\in\R^{m\times n}$ denotes its Moore--Penrose inverse. If $A$ has rank $n$, then $A^\dagger=A^\top(AA^\top)^{-1}$ and $AA^\dagger=I_n$.

For $x\in\R^n$ and $A\in\R^{n\times m}$, the maximum norm and its induced matrix norm are $\norm{x}_\infty=\max_{i\in[1;n]}\abs{x_i}$ and $\norm{A}_\infty=\max_{i\in[1;n]}\sum_{j=1}^m\abs{A_{ij}}$. We use $\norm{\cdot}_1$ and $\norm{\cdot}_2$ for the $\ell_1$ and Euclidean vector norms. The closed unit ball in the maximum norm is $\mathcal B_n=\hinterval{-\one_n,\one_n}$.

{\color{blue}For $X,Y\subseteq\R^n$, $X\setminus Y$ is the set difference and $X\oplus Y=X+Y=\{x+y\mid x\in X,\ y\in Y\}$ the Minkowski sum; for a vector $z$, $z+Y=\{z+y\mid y\in Y\}$.}

For $c\in\R^n$ and $G\in\R^{n\times p}$, the \emph{zonotope} with centre $c$ and generator matrix $G$ is $\zono{c}{G}=c+G\mathcal B_p=\{c+G\beta\mid\norm{\beta}_\infty\le1\}$. The columns of $G$ are its generators and $p/n$ is its order. For a linear map $A$ and zonotopes $Z_i=\zono{c_i}{G_i}$ in $\R^n$, we have $AZ_1=\zono{Ac_1}{AG_1}$ and $Z_1\oplus Z_2=\zono{c_1+c_2}{[\,G_1\ G_2\,]}$. The interval hull $\IH(X)$ of a nonempty bounded set $X$ is the smallest closed hyperinterval containing $X$. Since the maximum deviation from $c_i$ in coordinate $i$ is $\sum_{j=1}^p\abs{G_{ij}}$, we have $\IH(\zono{c}{G})=\hinterval{c-\abs{G}\one,\,c+\abs{G}\one}$.

\section{Problem statement}\label{sec:problem}

We consider the discrete-time system
\begin{equation}\label{eq:sys}
x_{k+1}=f(x_k,u_k)+w_k,\qquad u_k\in\U,\quad w_k\in\W,
\end{equation}
with state $x_k\in\R^n$, input $u_k\in\R^m$, input set $\U=\hinterval{\underline u,\overline u}$ and disturbance set $\W=\hinterval{-\wb,\wb}$. The operating domain $\Xd\subset\R^n$ is a box, the obstacles are boxes $\mathcal O_l=\hinterval{\underline x^{(l)},\overline x^{(l)}}$, $l=1,\dots,N_{\mathrm o}$, and the safe set and the target are
\begin{equation}
\Xs=\Xd\setminus\textstyle\bigcup_{l}\mathcal O_l,\qquad \Xt=\hinterval{\underline x_{\mathrm t},\overline x_{\mathrm t}}\subseteq\Xs .
\end{equation}

\begin{assumption}\label{ass:f}
The map $f$ is twice continuously differentiable on an open neighbourhood of $\Xd\times\U$, and $f_x$ (derivative of $f$ with respect to $x$) is nonsingular on $\Xd\times\U$. The boxes $\Xd$ and $\U$ are compact with nonempty interior.
\end{assumption}

For $f(x,u)=x+\tau R(x,u)$, the bound $\tau\sup_{\Xd\times\U}\|R_x\|<1$ suffices for nonsingularity of $f_{x}$.

\begin{problem}\label{prob}
Given $x_0\in\Xs$, find a finite integer $N\ge0$, a set $\Lambda_0\ni x_0$ and a feedback $\mu$ such that, for every $z_0\in\Lambda_0$ and disturbance sequence, the dynamics $z_{k+1}=f(z_k,\mu(z_k,k))+w_k$ satisfy $\mu(z_k,k)\in\U$ for $0\le k<N$, $z_k\in\Xs$ for $0\le k\le N$, and $z_N\in\Xt$. The terminal time is common to all these trajectories.
\end{problem}

\begin{figure}[t]
\centering
\includegraphics[width=\linewidth]{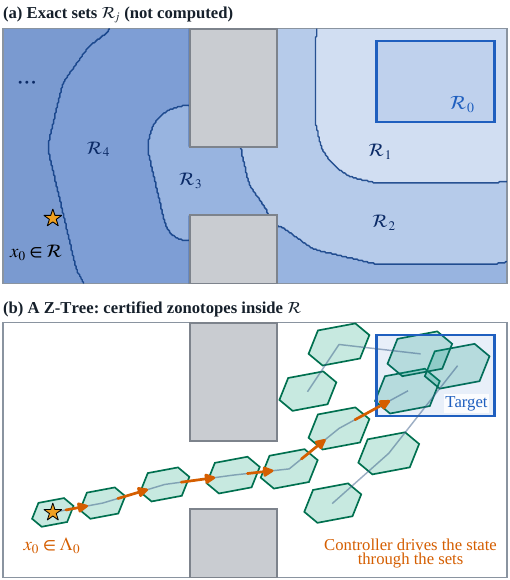}
\caption{Motivation. (a) The exact sets $\mathcal R_j$ are the states from which safe arrival at the target is guaranteed at time $j$. (b) A \ztree{} certifies zonotopic subsets of $\mathcal R$, grown backward from the target, together with control laws. From any state in a node, the controller drives the state through the chain of sets to the target.}\label{fig:overview}
\end{figure}

\begin{figure*}[t]
\centering
\includegraphics[width=\textwidth]{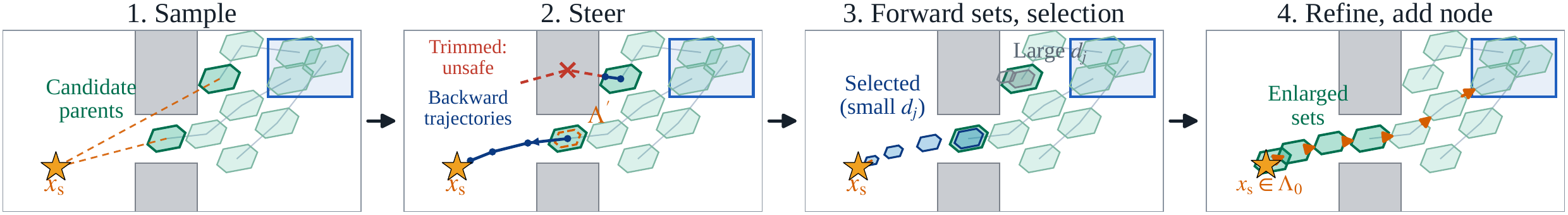}
\caption{{\color{blue}One iteration of tree growth: the four steps of Section~\ref{sec:overview} (schematic). Dark hexagons are the candidate parents, the cross marks an unsafe part that is trimmed, $\Lambda'$ is the recentred and deflated parent, and $d_j$ is the distance from the sample to the certified initial set.}}\label{fig:steps}
\end{figure*}

\subsection{Motivation}\label{sec:motivation}
Problem~\ref{prob} can in principle be solved by backward reachability. For a set $\mathcal X\subseteq\R^n$, define the robust one-step predecessor
\begin{equation}\label{eq:pre}
\Pre(\mathcal X)=\{x:\ \exists u\in\U\ \text{s.t.}\ f(x,u)+w\in\mathcal X\ \ \forall w\in\W\},
\end{equation}
and the exact-horizon sets
\begin{equation*}
 \mathcal R_0=\Xt,\quad \mathcal R_{j+1}=\Xs\cap\Pre(\mathcal R_j),
 \qquad \mathcal R=\bigcup_{j\ge0}\mathcal R_j .
\end{equation*}
{\color{blue}By induction, $\mathcal R_j$ is the set of states from which a feedback can ensure safe arrival at the target set at time $j$ for all admissible disturbances, and every $x\in\mathcal R$ belongs to some $\mathcal R_j$. Hence Problem~\ref{prob} has a solution for $x_0$ if and only if $x_0\in\mathcal R$ (Fig.~\ref{fig:overview}a). For nonlinear systems, however, the sets $\mathcal R_j$ are generally nonconvex and cannot be computed exactly, and computing them on a grid has a cost exponential in the state dimension. We therefore construct certified subsets of $\mathcal R$, in the form of a tree of zonotopes grown backward from the target, without computing the sets $\mathcal R_j$ globally (Fig.~\ref{fig:overview}b).}

\section{Overview of the approach}\label{sec:overview}
{\color{blue}The tree is grown by repeating four steps (Fig.~\ref{fig:steps}), each detailed in the indicated sections. Every set is certified for all admissible disturbances, so that the tree is sound by construction (Theorem~\ref{thm:sound}).
\begin{enumerate}
\item \emph{Sample.} A state $x_{\mathrm s}$ is drawn, and the nodes of the tree that are nearest to it in a cost-to-go metric become the candidate parents; nodes whose earlier extensions gave no set or a thin set are penalized (Sections~\ref{sec:sampling} and~\ref{sec:select}).
\item \emph{Steer.} For each candidate parent, one nominal trajectory is synthesized backward in time from its centre towards $x_{\mathrm s}$ by sequential quadratic programs, started from an input sequence that is common to all candidates. The trajectory is trimmed to its longest safe final segment, and the parent is recentred at the end of that trajectory (Section~\ref{sec:steer}).
\item \emph{Forward reachable sets and selection.} For each trajectory, a template zonotope is propagated forward along the nominal trajectory under affine feedback and scaled so that the last set lies in the recentred parent. The certificate conditions of Section~\ref{sec:step} (safe boxes, input bounds and a bound on the linearization error) turn this into a certified initial set. The candidates are compared through the distance from $x_{\mathrm s}$ to their certified sets and through the share of these sets that the disturbance takes up, and the best one is selected (Section~\ref{sec:step}).
\item \emph{Refine.} Only the selected edge is refined, with its nominal trajectory fixed, in two passes{\color{blue}, both solved by sequential convex programming: the first optimizes the scaling factors of the generators under the affine feedback, and the second also optimizes the input maps} (Section~\ref{sec:qp}). The first set of the refined edge becomes a new node, and a state in a node is driven to the target by following the edges to the root (Section~\ref{sec:tree}).
\end{enumerate}}

{\color{blue}\begin{remark}[Design choices]\label{rem:design}
The sampling, steering and propagation steps presented in the following sections were chosen after extensive numerical experiments that explored different variants of each step. The proposed approaches were selected because they provide a good balance between efficiency and accuracy.
\end{remark}}

\section{Sampling}\label{sec:sampling}
Each extension of the tree starts from a sample $x_{\mathrm s}$, which decides where the tree grows. {\color{blue}The certificates of the following sections do not depend on how $x_{\mathrm s}$ is drawn, so the sampling strategy affects the coverage and the efficiency of the tree but not its soundness.} {\color{blue}A useful strategy, adopted in the numerical examples, divides the growth into two phases: an \emph{exploration} phase followed by a \emph{connection} phase. In the exploration phase, samples are drawn uniformly at random from a box in $\Xd$ (Appendix~\ref{app:tree}); a sample is dismissed if it lies in an obstacle, if it has no safe box with radii above a small margin (Appendix~\ref{app:horizon}), or if it already lies in the set of one of its nearest nodes. In the connection phase, every sample is the initial state $x_0$ (more generally, a state in a small neighbourhood of $x_0$; the examples use $x_0$ itself). The share of the node budget given to each phase is a design parameter; the examples use $80\%$ for exploration and $20\%$ for connection.}

{\color{blue}Other strategies can be used in the same way, for example goal biasing, in which $x_0$ is drawn with a fixed probability throughout the growth, as in RRTs \cite{LaValleKuffnerJr01}; low-discrepancy sequences; denser sampling near obstacles, in narrow passages or where earlier extensions failed; and sampling near a reference path, such as one produced by a coarse global planner.}

\section{Steering candidate trajectories}\label{sec:steer}
{\color{blue}For a sample $x_{\mathrm s}$ and a candidate parent $\Lambda=\zono{c}{G}$, steering synthesizes a nominal trajectory that ends in $\Lambda$ and starts near $x_{\mathrm s}$. The trajectory is not required to be exact or optimal: it is certified afterwards (Section~\ref{sec:step}), so inaccuracies of the steering affect the quality of the edge but not its soundness. It has three parts: a backward rollout with an approximate predecessor (Section~\ref{sec:pred}), the optimization of the inputs (Section~\ref{sec:trajopt}) and a forward correction (Section~\ref{sec:correct}).}

\subsection{Approximate predecessor}\label{sec:pred}
\begin{figure*}[t]
\centering
\includegraphics[width=\textwidth]{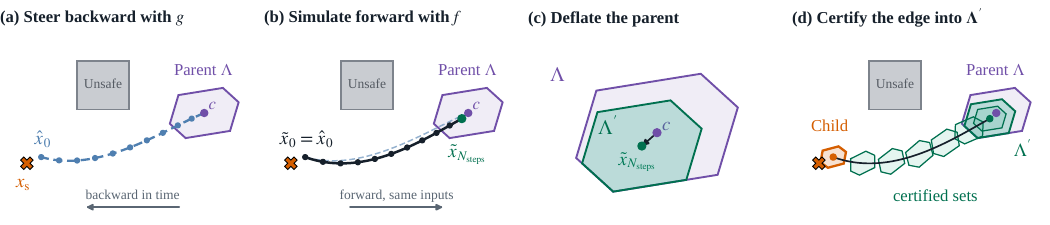}
\caption{Planning with an approximate predecessor. (a) The backward trajectory from the parent centre $c$ is rolled out with the approximate predecessor $g$ \eqref{eq:fp}; it proposes the end point $\hat x_0$. (b) The nominal trajectory is simulated forward from $\hat x_0$ with the exact dynamics and the same inputs; it ends at $\xn_\Ns\neq c$. (c) The parent is recentred at $\xn_\Ns$ and its generators are deflated, which gives the {\color{blue}terminal} set $\Lambda'\subseteq\Lambda$ of the edge; the deflation is exaggerated for clarity. (d) The edge is certified into $\Lambda'$, hence into the parent.}\label{fig:pred}
\end{figure*}
{\color{blue}Steering rolls trajectories backward from $c$ with an \emph{approximate predecessor} $g(x,u)$. It approximates the exact predecessor $\chi(x,u)$, defined by $f(\chi(x,u),u)=x$, which is never required. The map $g$ is computed by a fixed-point iteration that uses only evaluations of $f$; closed-form expressions are used when available, as for the three-dimensional quadrotor (Appendix~\ref{app:steer}). Because the nominal trajectory is afterwards simulated forward with the exact dynamics (Section~\ref{sec:correct}), the guarantee of the tree does not depend on the accuracy of $g$ (Fig.~\ref{fig:pred} and Corollary~\ref{cor:pred}).}

\emph{Fixed-point iteration.} For $f(x,u)=x+\tau R(x,u)$, the exact predecessor $y^\ast=\chi(x,u)$ satisfies $y^\ast=x-\tau R(y^\ast,u)$, {\color{blue}i.e., $y^{\ast}$ is a fixed point of $x-\tau R(\cdot,u)$.} We approximate it by the fixed-point iteration
\begin{equation}\label{eq:fp}
y_0=x,\qquad y_{k+1}=y_k+\big(x-f(y_k,u)\big)=x-\tau R(y_k,u),
\end{equation}
whose first iterate $y_1=2x-f(x,u)=x-\tau R(x,u)$ is an explicit Euler step of length $-\tau$ for the underlying vector field.

Let $A=f_x$ and $B=f_u$. The fixed-point iteration converges geometrically to $\chi$ if $\norm{I-A}\le q<1$ near the predecessor, and so do the Jacobians used by the trajectory optimization (Theorem~\ref{thm:fp} in Appendix~\ref{app:pred}). Since $I-A=-\tau\,\partial R/\partial x$, the condition holds with $q\le\tau\sup\norm{\partial R/\partial x}$ for a small enough step $\tau$. The residual $x-f(y_k,u)$ is the next step $y_{k+1}-y_k$ and is computed anyway, so the fixed-point iteration stops when $\norm{x-f(y_k,u)}_\infty\le\epsilon_\chi$ and returns $g(x,u)=y_k$. For dynamics with a triangular structure, such as the bicycle, the iteration terminates after finitely many steps (Appendix~\ref{app:predtri}). Steering also needs the Jacobians of the map; we use those of the predecessor at the computed point, $A^{-1}$ and $-A^{-1}B$.

\begin{figure*}[t]
\centering
\includegraphics[width=\textwidth]{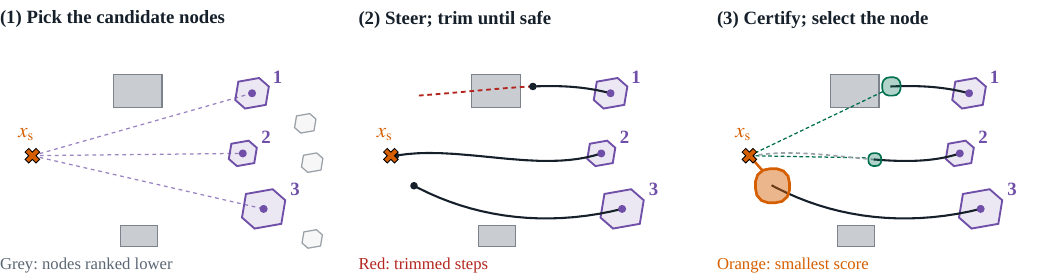}
\caption{Selecting the node to extend. {\color{blue}One trajectory is steered from each candidate {\color{blue}parent} towards the sample, all from the same initial guess, and is trimmed until it is safe. The trajectories are certified, and the initial set with the smallest score \eqref{eq:score} (orange) gives the potential child node. In this schematic of three nodes, the trajectory of node 1 is trimmed at an obstacle, and the trajectory of node 2 ends closest to the sample, but only its part next to the parent can be certified (dashed: dropped steps), so node 3 is selected.}}\label{fig:select}
\end{figure*}

\subsection{Trajectory optimization}\label{sec:trajopt}
{\color{blue}The number of steps $\Ns$ of an edge is a user-defined parameter. It may be fixed, as in our examples, or take different values for different edges (Appendix~\ref{app:horizon}); the certification of an edge does not depend on it.} The inputs $\mathbf u=(u_0,\dots,u_{\Ns-1})\in\U^\Ns$ of an edge are chosen by sequential quadratic programs that steer the backward trajectory from the centre $c$ of a candidate towards the sample $x_{\mathrm s}$. Starting from a constant input sequence, the \emph{initial guess}, each iteration rolls the trajectory backward with the approximate predecessor, $\hat x_\Ns=c$, $\hat x_k=g(\hat x_{k+1},u_k)$, and linearizes it about the current inputs $\bar{\mathbf u}$ as $\hat x_k^{\mathrm{lin}}(\mathbf u)=\hat x_k+S_k(\mathbf u-\bar{\mathbf u})$, where the sensitivities $S_k$ are obtained from the Jacobians $A^{-1}$ and $-A^{-1}B$ of the predecessor (Appendix~\ref{app:steer}). The new inputs are the solution of
\begin{equation}\label{eq:trajqp}
\begin{aligned}
\min_{\mathbf u\in{\color{blue}\U_{\mathrm s}^{\Ns}}}\ & r_u\sum_{k=0}^{\Ns-1}\norm{\diag(u_{\mathrm{half}})^{-1}(u_k-u_{\mathrm c})}_2^2\\
&+\frac{\omega}{\Ns}\sum_{k=1}^{\Ns-1}\sum_{i\in\mathcal I}\Big(\frac{\hat x^{\mathrm{lin}}_{k,i}(\mathbf u)-x^{\mathrm{ref}}_i}{x_{\mathrm{half},i}}\Big)^2\\
&+\frac1{\lambda_{\mathrm s}}\sum_{i=1}^{n}\Big(\frac{\hat x^{\mathrm{lin}}_{0,i}(\mathbf u)-x_{\mathrm s,i}}{h_i}\Big)^2 .
\end{aligned}
\end{equation}
Here {\color{blue}$u_{\mathrm c}$ is a reference input and $u_{\mathrm{half}}$ is a vector of input scales: the centre and the radius of $\U$ for the bicycle and the three-dimensional quadrotor, and the hover input, $u_{\mathrm c}=u_{\mathrm{half}}=\tfrac12m_{\mathrm q}g\,\one$, for the planar quadrotor. The nominal inputs are restricted to the box $\U_{\mathrm s}=\{u:\ \abs{u-u_{\mathrm c}}\le\theta_{\mathrm s}u_{\mathrm{half}}\}\subseteq\U$ with $\theta_{\mathrm s}\in\,]0,1]$ (Appendix~\ref{app:params}), which leaves a part of the input range to the feedback. Further,} $x_{\mathrm{half}}$ is the radius of the operating domain. The set $\mathcal I$ collects the non-position states that have safety bounds, such as heading, attitude and velocities, and $x^{\mathrm{ref}}_i$ is their rest value. The second term keeps these states away from their bounds along the way. The third term penalizes, rather than imposes, the end point, since a prescribed end point may be unreachable with bounded inputs; $h_i$ is a fixed length scale for the positions and equals $x_{\mathrm{half},i}$ for the other states.

{\color{blue}The bounds of $\U_{\mathrm s}$} are constraints of the QP, whereas obstacles and state bounds are not: they are enforced afterwards by trimming (Section~\ref{sec:select}) and by the certificate.

{\color{blue}The iterations are safeguarded and run until convergence. Let $J(\mathbf u)$ be the cost of \eqref{eq:trajqp} evaluated on the backward trajectory itself rather than on its linearization. The step from $\bar{\mathbf u}$ to the solution of the QP is halved until $J$ decreases. The iterations stop when the relative decrease of $J$ falls below a tolerance, when no step decreases $J$, when the progress over the last iterations is small, or after $n_{\mathrm r}$ iterations (Appendix~\ref{app:horizon}). If the trimmed trajectory is too short, the optimization is repeated with a larger $\lambda_{\mathrm s}$.}

\subsection{Forward correction}\label{sec:correct}
\emph{Forward trajectory.} {\color{blue}The sets of Section~\ref{sec:step} are computed along a nominal trajectory that satisfies $\xn_{k+1}=f(\xn_k,\un_k)$ exactly, as assumed in \eqref{eq:lin}. The backward states $\hat x_k$ do not, because $g$ is only an approximate predecessor: each backward step leaves a small residual $f(\hat x_k,u_k)-\hat x_{k+1}\neq0$, since the fixed-point iteration is stopped at a tolerance. Only the start $\hat x_0$ and the inputs are therefore kept, and the nominal trajectory is simulated forward with the exact dynamics,}
\begin{equation}\label{eq:fwd}
\xn_0=\hat x_0,\qquad \xn_{k+1}=f(\xn_k,u_k),\quad k=0,\dots,\Ns-1,
\end{equation}
and the certificate requires a safe box around every $\xn_k$ (Lemma~\ref{lem:safebox}). Its last state $\xn_\Ns$ may differ from the candidate centre $c$: the error of $g$ accumulated over the edge appears there (Fig.~\ref{fig:pred}b).

\emph{Deflated parent.} The {\color{blue}terminal} set of the edge must be centred at $\xn_\Ns$. Let $\xi$ solve $G\xi=\xn_\Ns-c$. Any solution with $\norm{\xi}_\infty\le1$ is valid; one with a small $\norm{\xi}_\infty$ is preferred (Appendix~\ref{app:pred}). The {\color{blue}terminal} set of the edge is the parent recentred at $\xn_\Ns$ with deflated generators (Fig.~\ref{fig:pred}c),
\begin{equation}\label{eq:deflate}
\Lambda'=\zono{\xn_\Ns}{G'},\qquad G'=G\,\diag(\one-\abs{\xi}).
\end{equation}

\begin{lemma}[Deflation]\label{lem:deflate}
Let $\Lambda=\zono{c}{G}$ and $\norm{\xi}_\infty\le1$. Then $\zono{c+G\xi}{\,G\,\diag(\one-\abs{\xi})}\subseteq\Lambda$.
\end{lemma}
\begin{proof}
A point of the deflated set is $c+G\big(\xi+(\one-\abs{\xi})\circ\beta\big)$ with $\norm{\beta}_\infty\le1$, and $\abs{\xi_i+(1-\abs{\xi_i})\beta_i}\le\abs{\xi_i}+1-\abs{\xi_i}=1$ for every $i$.
\end{proof}

A trajectory with $\norm{\xi}_\infty\ge\tfrac12$ is rejected. This avoids a loss of at least half of any generator and rejects displacements outside the parent. The parent itself is not modified, so the branches that already leave it are unaffected, and every edge has its own deflated copy.

\section{Forward reachable sets and selection}\label{sec:step}

{\color{blue}Steering supplies, for a candidate parent $\Lambda=\zono{c}{G}\subseteq\mathcal R_j$, a nominal trajectory $\xn_{k+1}=f(\xn_k,\un_k)$, $k=0,\dots,\Ns-1$, and the {\color{blue}terminal} set $\Lambda'=\zono{\xn_\Ns}{G'}\subseteq\Lambda$ of the edge \eqref{eq:deflate}. This section turns this proposal into a certificate by computing zonotopes $\Lambda_0,\dots,\Lambda_{\Ns}$, centred at the nominal states, such that from every state of $\Lambda_k$ some admissible input leads into $\Lambda_{k+1}$ for every disturbance, $\Lambda_k\subseteq\Xs$ and $\Lambda_\Ns\subseteq\Lambda'$. The sets are propagated forward from a scaled template under affine feedback (Sections~\ref{sec:forward} and~\ref{sec:init}), and the candidates are then compared through them (Section~\ref{sec:select}).}

\subsection{Forward computation along the trajectory}\label{sec:forward}
{\color{blue}At each step $k$, state constraints and obstacles are enforced by a \emph{safe box} $\Bx$, a box centred at $\xn_k$ with radii $r_{x,k}$ that lies in the operating domain and avoids every obstacle, and the input bounds by an \emph{input box} $\Bu$, the largest box centred at $\un_k$ contained in $\U$, with radii $r_{u,k}$ (Appendix~\ref{app:cert}). Inside these boxes, $f$ is linearized about $(\xn_k,\un_k)$ with Jacobians $A_k=\partial f/\partial x$ and $B_k=\partial f/\partial u$. Let $h=(h_x,h_u)\ge0$ with $h_x\le r_{x,k}$ and $h_u\le r_{u,k}$. For $\abs{x-\xn_k}\le h_x$ and $\abs{u-\un_k}\le h_u$,
\begin{equation}\label{eq:lin}
f(x,u)\in \xn_{k+1}+A_k(x-\xn_k)+B_k(u-\un_k)+\hinterval{-e_k(h),e_k(h)},
\end{equation}
where the bound $e_k(h)\in\R^n$ of the linearization error is \cite{SerryYangOzayLiuACC}
\begin{equation}\label{eq:err}
e_{k,i}(h)=\tfrac12\,h^{\top}\overline H_{k,i}(h)\,h,\qquad i=1,\dots,n,
\end{equation}
and $\overline H_{k,i}(h)\ge0$ bounds the absolute Hessian of $f_i$ entrywise on the box of radii $h$. The matrices $\overline H_{k,i}$ are evaluated by interval arithmetic with outward rounding (Lemma~\ref{lem:taylor} in Appendix~\ref{app:hessian}). The analysis requires the bound to be continuous and monotone; nested enclosures give
\begin{equation}\label{eq:emono}
0\le h\le h'\ \Longrightarrow\ e_k(h)\le e_k(h').
\end{equation}}

{\color{blue}The sets then follow from a linear feedback. Let $K_k\in\R^{m\times n}$ be gains and $A^{\mathrm c}_k=A_k+B_kK_k$. The set at step $k$ is $\Lambda_k=\zono{\xn_k}{Z_k}$ with $Z_k=D_k\diag(\sigma_k)$, where $D_k\in\R^{n\times p_k}$ is a fixed template and $\sigma_k\ge0$ is a vector of scaling factors, starting from $D_0=\Theta$ and $\sigma_0=\sigma$. Under the feedback $u=\un_k+K_k(x-\xn_k)$, the successors of $\Lambda_k$ are enclosed by the zonotope centred at $\xn_{k+1}$ with generators
\begin{equation}\label{eq:fwdset}
\begin{aligned}
&[\,A^{\mathrm c}_kZ_k,\ \diag(\hat w_k)\,],\\
&\hat w_k=\wb+e_k\big(\abs{D_k}\sigma_k,\abs{K_kD_k}\sigma_k\big),
\end{aligned}
\end{equation}
where $\hat w_k$ bounds the disturbance and the remainder of step $k$ together.

\emph{Order reduction.} Every step would add $n$ generators. The order is therefore reduced at every step by an over-approximation: of the generators in \eqref{eq:fwdset}, at most $(o-1)n$ are kept, and the others are enclosed in a parallelotope with a nonsingular generator matrix $P_{k+1}$, where the order $o$ is a user-defined parameter (Appendix~\ref{app:params}). The template of the next set, $D_{k+1}=[\,\text{kept generators},\ P_{k+1}\,]$, has at most $on$ columns.

Three choices are compared for the directions of $P_{k+1}$: the parallelotope of the previous step carried along by $A^{\mathrm c}_k$, the principal directions of the generators in the metric of the Riccati matrix $P^{\mathrm r}_{k+1}$ below, and the coordinate axes; the one with the smallest enclosure in that metric is used. The generators that are kept are those that this parallelotope encloses worst, that is, those with the largest $\norm{y}_1-\norm{y}_\infty$ for $y=P_{k+1}^{-1}g$.

Each generator {\color{blue}of \eqref{eq:fwdset}} is thus a combination of the columns of $D_{k+1}$, which gives matrices $T_k\in\R^{p_{k+1}\times p_k}$ and $J_k\in\R^{p_{k+1}\times n}$ with
\begin{equation}\label{eq:fwdTJ}
D_{k+1}T_k=A^{\mathrm c}_kD_k,\qquad D_{k+1}J_k=I .
\end{equation}
At the last step the template is $D_\Ns=G'$, with $T_{\Ns-1}=RA^{\mathrm c}_{\Ns-1}D_{\Ns-1}$ and $J_{\Ns-1}=R$ for a right inverse $R$ of $G'$, $G'R=I$. The templates and the matrices $T_k,J_k$ are computed for one trial scaling and then kept fixed. For any other $\sigma$, only the scaling factors change:
\begin{equation}\label{eq:param}
\sigma_0=\sigma,\qquad \sigma_{k+1}=\abs{T_k}\sigma_k+\abs{J_k}\hat w_k .
\end{equation}

\begin{proposition}[Forward certificate]\label{prop:forward}
Let \eqref{eq:fwdTJ} and \eqref{eq:param} hold with $D_\Ns=G'$. If
\begin{equation}\label{eq:fwdcond}
\begin{split}
\abs{D_k}\sigma_k&\le r_{x,k},\quad \abs{K_kD_k}\sigma_k\le r_{u,k}\ \ (k<\Ns),\\
\sigma_\Ns&\le\one,
\end{split}
\end{equation}
then the feedback $u=\un_k+K_k(x-\xn_k)$ is admissible on $\Lambda_k$, $\Lambda_k\subseteq\Xs$ for $k<\Ns$, and it steers every state of $\Lambda_0$ through $\Lambda_1,\dots,\Lambda_\Ns$ into $\Lambda'$ for every disturbance sequence in $\W$.
\end{proposition}
\begin{proof}
Let $x=\xn_k+D_k\diag(\sigma_k)\beta$ with $\norm{\beta}_\infty\le1$. Then $\abs{x-\xn_k}\le\abs{D_k}\sigma_k\le r_{x,k}$, and the input deviation $v=K_k(x-\xn_k)$ satisfies $\abs v\le\abs{K_kD_k}\sigma_k\le r_{u,k}$. By \eqref{eq:lin}, $f(x,\un_k+v)+w-\xn_{k+1}=A^{\mathrm c}_kD_k\diag(\sigma_k)\beta+r$ with $\abs r\le\hat w_k$. By \eqref{eq:fwdTJ} this vector equals $D_{k+1}\gamma$ with $\gamma=T_k\diag(\sigma_k)\beta+J_kr$, and $\abs\gamma\le\sigma_{k+1}$ by \eqref{eq:param}. Finally, $\sigma_\Ns\le\one$ gives $\Lambda_\Ns\subseteq\zono{\xn_\Ns}{G'}=\Lambda'$.
\end{proof}

The representation \eqref{eq:fwdTJ} of generators by generators is a sufficient containment test \cite{SadraddiniTedrake19cont}. The proposition holds for every $\sigma$ and for every choice of the gains, of $R$, of the kept generators and of $P_{k+1}$, which affect only the size of the sets. Testing a new $\sigma$ costs one sweep of \eqref{eq:param}.

\emph{Gains and right inverse.} The gains come from a Riccati recursion, backward in time, whose terminal and stage weights are shaped by the {\color{blue}terminal} set, $P^{\mathrm r}_\Ns=Q=(G'G'^{\top})^{-1}$:
\begin{equation}\label{eq:riccati}
\begin{aligned}
K_k&=-(\mathcal R_k+B_k^{\top}P^{\mathrm r}_{k+1}B_k)^{-1}B_k^{\top}P^{\mathrm r}_{k+1}A_k,\\
P^{\mathrm r}_k&=Q+K_k^{\top}\mathcal R_kK_k+A^{\mathrm c\top}_kP^{\mathrm r}_{k+1}A^{\mathrm c}_k,
\end{aligned}
\end{equation}}
with $\mathcal R_k=r_{\mathrm K}\diag(r_{u,k})^{-2}$. Deviations are thus penalized in the directions in which $\Lambda'$ is thin, which matters because a small uniform tube need not fit into a thin parent. If no scaling can be certified, the recursion is repeated once with the diagonal weight $Q=\diag(\abs{G'}\one)^{-2}$. For the right inverse we take $R=\diag(\omega)G'^{\top}\big(G'\diag(\omega)G'^{\top}\big)^{-1}$, which is a right inverse for every $\omega>0$, and adapt $\omega$ to the set at hand by the update $\omega_i\leftarrow\omega_i\,(s_i/\max_js_j)^{-1/2}$ with {\color{blue}$s=\sigma_\Ns$}.

\subsection{Initial set: template and scaling}\label{sec:init}
{\color{blue}The initial set of an edge is $\Lambda_0=\zono{\xn_0}{\delta\,\Theta}$, a template $\Theta$ scaled by one scalar $\delta\ge0$, that is, $\sigma=\delta\one$ in $Z_0=\Theta\diag(\sigma)$.} {\color{blue}We use
\begin{equation}\label{eq:template}
\Theta=[\,\Theta_{\mathrm e},\ I\,],
\end{equation}
where $\Theta_{\mathrm e}$ consists of the columns of $(A_{\Ns-1}\cdots A_0)^{-1}$, normalized to unit length. These $n$ columns are the coordinate directions at the end of the edge pulled back to its start; they follow the dynamics along the edge. The $n$ coordinate directions guarantee full row rank. The template has only $2n$ columns, because the purpose of the forward propagation is to find \emph{a} certified neighbourhood of $\xn_0$; enlarging it is the task of Section~\ref{sec:qp}.}

{\color{blue}\emph{Scaling.} For fixed gains, templates and maps, the scaling factors $\sigma_k$ of \eqref{eq:param} are non-decreasing in $\sigma$, by the monotonicity \eqref{eq:emono} of the error bound, and so are the left-hand sides of \eqref{eq:fwdcond}. The values of $\delta$ that satisfy \eqref{eq:fwdcond} with $\sigma=\delta\one$ therefore form an interval $[0,\delta^\star]$, with
\begin{equation}\label{eq:deltafwd}
\delta^\star=\max\{\delta\ge0:\ \eqref{eq:fwdcond}\text{ holds with }\sigma=\delta\one\}.
\end{equation}
It is found by bisection. Zero scaling is tested first: if it fails, no initial scaling works with these gains and templates, and the trajectory is shortened or dropped. Otherwise the positive scale is bracketed by $0\le\delta\le\min_i r_{x,0,i}/(\abs{\Theta}\one)_i$, and the largest value that has been verified is retained. We write $\delta_j$ for the value obtained for candidate $j$.}

\subsection{Selecting the node to extend}\label{sec:select}
A short distance from a node centre to a sample says little about the size of the set that can be steered into that node. Even an accurate steering routine can return nearly identical endpoints for two candidates whose sets differ markedly in size. Obstacles and actuator limits can then make one trajectory much harder to certify.

{\color{blue}We therefore proceed in two stages. An inexpensive metric shortlists the candidate {\color{blue}parents}, and the candidates are then compared through \emph{certified sets}, with one trajectory per candidate.

\emph{Metric.} Closeness to a sample $x_{\mathrm s}$ is measured by a cost-to-go. Let $A_{\mathrm s}=f_x(x_{\mathrm s},u_{\mathrm c})$ and $B_{\mathrm s}=f_u(x_{\mathrm s},u_{\mathrm c})$. The backward dynamics linearized at the sample are $z^{+}=A_{\mathrm s}^{-1}z-A_{\mathrm s}^{-1}B_{\mathrm s}v$, and we use the value function of their infinite-horizon linear--quadratic regulator with the weights of the steering problem \eqref{eq:trajqp},
\begin{equation}\label{eq:metric}
d_{\mathrm s}(x)=\sqrt{(x-x_{\mathrm s})^{\top}\Pi_{\mathrm s}\,(x-x_{\mathrm s})},
\end{equation}
where $\Pi_{\mathrm s}$ is the stabilizing solution of the discrete-time algebraic Riccati equation for the pair $(A_{\mathrm s}^{-1},-A_{\mathrm s}^{-1}B_{\mathrm s})$ with the state weight $\diag(h)^{-2}$ and the input weight $r_u\diag(u_{\mathrm{half}})^{-2}$ (Appendix~\ref{app:tree}). One Riccati equation is solved per sample. In contrast to a fixed weighted norm, $d_{\mathrm s}$ is small in the directions along which the system reaches the sample with little input effort. It only ranks nodes and sets; no guarantee depends on it.

\emph{Candidates.} Every node $j$ carries the number $b_j$ of its \emph{bad children}, that is, of the extensions from node $j$ that gave no set or a set with little room for the disturbance (Section~\ref{sec:grow}). The candidate {\color{blue}parents} are the $n_{\mathrm c}$ nodes with the smallest value of
\begin{equation}\label{eq:rank}
(1+\lambda_{\mathrm b}b_j)\,d_{\mathrm s}(c_j),
\end{equation}
where $c_j$ is the centre of node $j$ and $\lambda_{\mathrm b}\ge0$ is a user-defined weight. A node with bad children thus competes as if it were farther from the sample, without being excluded. The penalty is a factor, so $\lambda_{\mathrm b}$ has no unit. Only the dead ends of Section~\ref{sec:grow} are never candidates. The values of $n_{\mathrm c}$, $\lambda_{\mathrm b}$ and $N_{\min}$ are given in Appendix~\ref{app:params}.} For each candidate {\color{blue}parent} $j$ (Fig.~\ref{fig:select}):
\begin{enumerate}
\item[(a)] \emph{Steer.} {\color{blue}One nominal trajectory is computed \emph{backward} in time from the centre of node $j$ towards $x_{\mathrm s}$ (Section~\ref{sec:trajopt}). Its initial guess is a constant input that is drawn uniformly from $\U_{\mathrm s}$ once per sample, so that all candidates start from the same guess.}
\item[(b)] \emph{Trim.} {\color{blue}Steps are removed from the start of the trajectory, the end away from the parent, until every remaining state is safe: the longest final segment that stays in $\Xs$ is kept, and the node drops out if fewer than $N_{\min}$ steps remain. The trimmed trajectory is simulated forward (Section~\ref{sec:correct}).} The parent set is recentred at the end of the forward trajectory and deflated, which gives the {\color{blue}terminal} set $\Lambda'_{j}=\zono{\xn^{j}_\Ns}{G'_{j}}$ of the edge \eqref{eq:deflate}.
\item[(c)] \emph{Certify.} A verified approximation $\delta_{j}$ to the largest positive scaling $\delta^\star$ in \eqref{eq:deltafwd} is computed by forward propagation of the template $\Theta$ into $\Lambda'_{j}$ (Section~\ref{sec:init}). If none exists, the first step of the trajectory is removed and the test is repeated, so that the longest certifiable part of the trajectory next to the parent is kept. {\color{blue}If no part can be certified, the node drops out and $b_j$ is increased by one.}
\item[(d)] \emph{Compare.} {\color{blue}With the steps of each certified trajectory numbered from its own start, let $\mathcal S_{j}=\zono{\xn^{j}_0}{\delta_{j}\Theta}$ be the certified initial set of candidate $j$. Two numbers are computed for it. The first is its distance to the sample,
\begin{equation}\label{eq:setdist}
d_{j}=\min_{y\in\mathcal S_{j}}d_{\mathrm s}(y),
\end{equation}
which is zero exactly when the sample belongs to $\mathcal S_{j}$. It is a bounded least-squares problem in the generator coefficients, $y=\xn^{j}_0+\delta_{j}\Theta\beta$ with $\norm{\beta}_\infty\le1$. The second is the \emph{disturbance share} of the set. For a zonotope $\zono{c}{G}$ with $G$ of full row rank, let
\begin{equation}\label{eq:share}
\nu\big(\zono{c}{G}\big)=\norm{\abs{G^{\dagger}}\wb}_\infty .
\end{equation}
Every $w\in\W$ equals $G\gamma$ with $\abs{\gamma}\le\abs{G^{\dagger}}\wb$, so $\nu$ bounds the fraction of each generator that the disturbance takes up, and $\nu\le1$ implies $\W\subseteq\zono{0}{G}$. An edge that ends in a set must fit the disturbance of its last step into that set; a small share therefore leaves room for later extensions, and a share above one indicates a set that can hardly be extended. With $\nu_j=\nu(\mathcal S_j)$, the candidate with the smallest score
\begin{equation}\label{eq:score}
(1+d_{j})(1+\nu_{j})
\end{equation}
is selected, and ties are broken by the order of \eqref{eq:rank}. The product needs no weight between its two factors. Without disturbance, $\nu_j=0$ and the score reduces to the distance $d_j$. Among sets that contain the sample, $d_j=0$ and the set with the smallest disturbance share is selected.}
\end{enumerate}

\begin{figure*}[t]
\centering
\includegraphics[width=\linewidth]{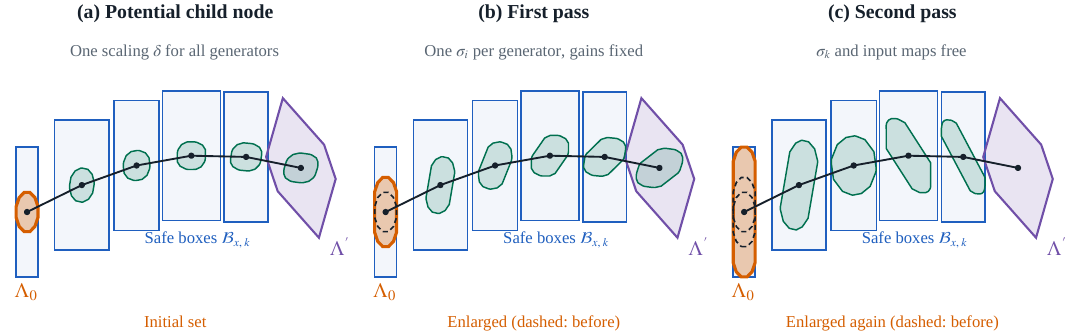}
\caption{Refining the potential child node. (a) The selected edge with its initial set from the common scaling $\delta_{j}$. (b) The first pass optimizes one scaling factor per generator with the gains {\color{blue}and maps} fixed, which enlarges the initial set. (c) The second pass also frees the input and successor maps, which enlarges it further. Dashed: earlier initial sets. {\color{blue}Blue: the safe boxes $\Bx$, which contain the sets in every pass; after the second pass, $\Lambda_0$ reaches every side of its box.} {\color{blue}Computed on a small planar linear example; in general the sets need not be nested.}}\label{fig:passes}
\end{figure*}

{\color{blue}Only the selected edge is refined (Fig.~\ref{fig:passes}), which keeps the rule affordable: steering and the search for $\delta_{j}$ are carried out at most $n_{\mathrm c}$ times per sample, whereas the two passes of the refinement are run for one edge per sample.} The price is that the comparison uses the unrefined sets, so the selected trajectory need not be the one whose \emph{refined} set would be closest.

\section{Refinement of an edge}\label{sec:qp}

{\color{blue}The forward propagation certifies the selected edge with a small initial set, whose generators all share the scaling factor $\delta_j$. This section enlarges that set in two passes. The first pass keeps the linear feedback and gives every generator its own scaling factor (Section~\ref{sec:firstpass}). The second pass generalizes the first: the input is no longer restricted to one gain per step, and the maps that generate the input and the successor sets are optimized together with the scaling factors (Section~\ref{sec:joint}). Both maximize the same size measure (Section~\ref{sec:objective}) by sequential convex programming (Section~\ref{sec:jointconv}).}

\subsection{First pass: scaling the generators}\label{sec:firstpass}
{\color{blue}The first pass keeps the gains $K_k$, the templates $D_k$ and the matrices $T_k,J_k$ of the forward propagation. By Proposition~\ref{prop:forward}, every initial scaling $\sigma_0\ge0$ that satisfies \eqref{eq:fwdcond} certifies the edge, not only the uniform scalings $\delta\one$. The first pass searches among them for the largest initial set. With $\varepsilon_k\in\R^n$ as an upper bound on the linearization error of step $k$, the problem reads
\begin{equation}\label{eq:first}
\begin{aligned}
\max\ \ &\phi(\sigma_0)\\
\text{s.t.}\ \ & \abs{T_k}\sigma_k+\abs{J_k}(\varepsilon_k+\wb)\le\sigma_{k+1},\\
& \abs{D_k}\sigma_k\le r_{x,k},\quad \abs{K_kD_k}\sigma_k\le r_{u,k},\\
& e_k\big(\abs{D_k}\sigma_k,\abs{K_kD_k}\sigma_k\big)\le\varepsilon_k,\\
& \sigma_k\ge0,\quad \sigma_\Ns\le\one .
\end{aligned}
\end{equation}
where the constraints hold for $k=0,\dots,\Ns-1$ and $\phi$ is the concave measure of the size of $\Lambda_0$ of Section~\ref{sec:objective}. The unknowns are the scaling factors $\sigma_0,\dots,\sigma_\Ns$ of all sets and the error bounds $\varepsilon_0,\dots,\varepsilon_{\Ns-1}$. The first constraint is the recursion \eqref{eq:param} written as an inequality: the generators of $\Lambda_{k+1}$ must be long enough to contain the propagated set, the linearization error and the disturbance. The second line keeps the sets in the safe boxes and the feedback in the input boxes, and the last scaling factors are bounded by one because $\Lambda_\Ns$ has to lie in the parent.

Every feasible point of \eqref{eq:first} certifies the edge. The proof of Proposition~\ref{prop:forward} only uses that the disturbance and the error of step $k$ are bounded by $\varepsilon_k+\wb$ and that the resulting coefficients are bounded by $\sigma_{k+1}$, and both remain true for the inequalities. Optimality is not needed: the optimization may be stopped at any feasible point, and its accuracy affects the size of the sets but never their validity. The scaling $\sigma_0=\delta_j\one$ of the forward propagation is a feasible start.}

\subsection{The objective}\label{sec:objective}
We assume $D_0$ has full row rank and remove zero columns. Let $\hat g_i$ be the columns of $D_0$ after each row has been divided by its absolute row sum, which makes the states comparable. We maximize
\begin{equation}\label{eq:obj}
\phi(\sigma)=\log\det M(\sigma),\qquad M(\sigma)=\sum_{i=1}^{p}\sigma_i\,\frac{\hat g_i\hat g_i^{\top}}{\norm{\hat g_i}_2}.
\end{equation}
We extend $\phi$ by $-\infty$ at singular $M$ and require a feasible start with $M\succ0$. $M$ is linear in $\sigma$, so $\phi$ is concave where $M(\sigma)\succ0$, with
\begin{equation}\label{eq:objder}
\frac{\partial\phi}{\partial\sigma_i}=\frac{\hat g_i^{\top}M^{-1}\hat g_i}{\norm{\hat g_i}_2},\qquad
-\frac{\partial^2\phi}{\partial\sigma_i\partial\sigma_j}=\frac{(\hat g_i^{\top}M^{-1}\hat g_j)^2}{\norm{\hat g_i}_2\norm{\hat g_j}_2},
\end{equation}
and $\phi(\gamma\sigma)=\phi(\sigma)+n\log\gamma$ for $\gamma>0$, which gives $\nabla\phi(\sigma)^{\top}\sigma=n$.

\begin{lemma}[The objective bounds the volume]\label{lem:volume}
Let $\hat D_0=[\hat g_1,\dots,\hat g_p]$. For every $\sigma\ge0$, $\mathrm{vol}\,\zono{0}{\hat D_0\diag(\sigma)}\ge2^n\det M(\sigma)$, with equality if every subset of $n$ generators with positive scaling factors is orthogonal or linearly dependent.
\end{lemma}
\begin{proof}
By the Cauchy--Binet formula, $\det M(\sigma)=\sum_{I}\det(\hat G_I)^2\prod_{i\in I}(\sigma_i/\norm{\hat g_i}_2)$ over the $n$-subsets $I$ of columns, where $\hat G_I=[\hat g_i]_{i\in I}$. The volume is $2^n\sum_I\abs{\det\hat G_I}\prod_{i\in I}\sigma_i$ \cite{GoverKrikorian10}. Hadamard's inequality $\abs{\det\hat G_I}\le\prod_{i\in I}\norm{\hat g_i}_2$ compares the sums term by term.
\end{proof}
The row scaling multiplies all volumes by the same constant. Increasing $\phi$ raises the corresponding lower bound. It implies neither inclusion of the previous set nor an increase in its true volume. The volume itself is also log-concave in $\sigma$, by the Brunn--Minkowski inequality, but it has $\binom{p}{n}$ terms, whereas $\phi$ and its derivatives cost $O(n^2p+p^2n)$.

\subsection{Sequential convex programming}\label{sec:jointconv}
{\color{blue}We describe the method for the first pass; the second pass uses it in the same form. All constraints of \eqref{eq:first} are linear except the error bound $e_k$. Its arguments, the radii $h_k=(\abs{D_k}\sigma_k,\abs{K_kD_k}\sigma_k)$, are linear in the unknowns, so only the function $e_k$ has to be approximated.

\emph{Convexification.} Let $h^j_k$ be the radii of the current iterate $j$. The error constraint is replaced by its tangent
\begin{equation}\label{eq:jelin}
e_k(h^j_k)+E^j_k\,(h_k-h^j_k)\le\varepsilon_k,\qquad \varepsilon_k\ge0,
\end{equation}
where the $i$th row of $E^j_k$ is $(h^j_k)^{\top}\overline H_{k,i}(h^j_k)$, with the Hessian bounds held fixed. This gives the convex program
\begin{equation}\label{eq:qp}
\begin{aligned}
\max\ \ &\phi(\sigma_0)-\tfrac{\mu_j}2\norm{\sigma_0-\sigma_0^j}_2^2\\
\text{s.t.}\ \ &\text{the constraints of \eqref{eq:first}, with }e_k(\cdot)\le\varepsilon_k\\
&\text{replaced by \eqref{eq:jelin}}
\end{aligned}
\end{equation}
over the unknowns of all steps at once. The proximal weight $\mu_j\ge0$ is used in the convergence analysis. A feasible iterate is feasible for \eqref{eq:qp}, so the program always has a solution whose value is at least $\phi(\sigma_0^j)$.

\emph{Verification.} The tangent \eqref{eq:jelin} may underestimate the error, so a solution of \eqref{eq:qp} is only a proposal. It is checked with the original error bounds. For its initial scaling $\sigma$, the recursion \eqref{eq:param} gives the scaling factors $\sigma_k(\sigma)$ of all sets with the nonlinear bounds $e_k$, and by \eqref{eq:fwdcond} the edge is certified if
\begin{equation}\label{eq:Gamma}
\Gamma(\sigma)=\begin{bmatrix}
\big(\abs{D_k}\sigma_k(\sigma)-r_{x,k}\big)_{k=0,\dots,\Ns-1}\\[2pt]
\big(\abs{K_kD_k}\sigma_k(\sigma)-r_{u,k}\big)_{k=0,\dots,\Ns-1}\\[2pt]
\sigma_\Ns(\sigma)-\one\end{bmatrix}\le0 .
\end{equation}
Let
\begin{equation}\label{eq:feasible}
\mathcal F=\{\sigma\ge0:\ \Gamma(\sigma)\le0\}.
\end{equation}

\begin{proposition}[Structure of the feasible set]\label{prop:mono}
\begin{enumerate}
\item[(i)] $\sigma_k$ and $\Gamma$ are non-decreasing in $\sigma$. Hence $\mathcal F$ is downward closed: if $\sigma\in\mathcal F$ and $0\le\sigma'\le\sigma$, then $\sigma'\in\mathcal F$.
\item[(ii)] $\mathcal F\neq\emptyset$ if and only if $0\in\mathcal F$. In that case, for every $\bar\sigma\ge0$ the set $\{\gamma\ge0:\gamma\bar\sigma\in\mathcal F\}$ is an interval containing $0$.
\item[(iii)] If the bounds $e_k$ are continuous, $\mathcal F$ is closed. If, in addition, no column of $D_0$ is zero, $\mathcal F$ is compact.
\end{enumerate}
\end{proposition}
The proof is in Appendix~\ref{app:mono}. By (ii), a proposal $z\ge0$ that violates $\Gamma\le0$ is corrected by scaling it towards the origin with
\begin{equation}\label{eq:gammastar}
\gamma^{\star}(z)=\max\{\gamma\in[0,1]:\ \gamma z\in\mathcal F\},
\end{equation}
if $\mathcal F\neq\emptyset$, which bisection approximates from below. The correction costs exactly $n\log(1/\gamma^{\star})$ in the objective.

\emph{Acceptance.} A corrected proposal is accepted only if it increases the objective; otherwise the step from the current iterate is halved. If no step is accepted, the incumbent is returned. Then the error is linearized at the radii of the new iterate, and the procedure is repeated (Algorithm~\ref{alg:qp}). Every iterate is thus verified with the original constraints, certifies the edge, and is at least as good as the point from which the iteration started. In the worst case, the first pass returns the initial set $\delta_j\Theta$ of the selection step. Generators whose final scaling factors are negligible are removed, which preserves feasibility by Proposition~\ref{prop:mono}(i).}

\begin{algorithm}[t]
\color{blue}
\caption{Sequential convex programming, used in both passes}\label{alg:qp}
\begin{algorithmic}[1]
\Require feasible point $z^0$ with $M(\sigma_0^0)\succ0$, $0<\varsigma<1$, where $z$ collects the unknowns of \eqref{eq:first} or \eqref{eq:joint}
\For{$j=0,1,2,\dots$}
  \State linearize $e_k$ at the radii $h^j_k$ of $z^j$
  \State solve the convex program \eqref{eq:qp} for $\hat z$
  \State $\Delta\gets\phi(\hat\sigma_0)-\phi(\sigma_0^j)$; \textbf{if} $\Delta=0$ \textbf{then return} $z^j$
  \For{$t=1,\tfrac12,\tfrac14,\dots$}
    \State $z\gets z^j+t\,(\hat z-z^j)$
    \State $\sigma\gets\gamma^\star(\sigma_0)\,\sigma_0$ \Comment{verified, \eqref{eq:gammastar}}
    \State \textbf{if} $\phi(\sigma)\ge\phi(\sigma_0^j)+\varsigma\,t\,\Delta$ \textbf{then break}
  \EndFor
  \State $z^{j+1}\gets$ the point that the recursion gives for $\sigma$
\EndFor
\end{algorithmic}
\end{algorithm}

\subsection{Second pass: free input maps}\label{sec:joint}
{\color{blue}In the first pass, one gain per step serves every state of the set, the input does not react to the linearization error, and the matrices $T_k,J_k$ carry the over-approximation of the order reduction from step to step. Certifying a step requires much less, only that \emph{some} admissible input exists for every state of the set. The second pass uses this freedom. We first state its optimization problem, then prove that its feasible points certify the edge, and finally relate it to the first pass.

\emph{The optimization problem.} The sets are $\Lambda_k=\zono{\xn_k}{\Dr{k}\diag(\sigma_k)}$, $k=0,\dots,\Ns$, with given templates $\Dr{k}\in\R^{n\times\pr{k}}$ of full row rank and $\Dr{\Ns}=G'$. The unknowns are
\begin{itemize}
\item the scaling factors $\sigma_k\in\R^{\pr{k}}$ of the sets;
\item the bounds $\varrho_k\in\R^m$ on the input deviation $u-\un_k$ and $\varepsilon_k\in\R^n$ on the linearization error;
\item the matrices $X_k,V_k$, which assign the deviation $x-\xn_k$ to the generators of $\Lambda_{k+1}$ and to the input, the matrices $Y_k,U_k$, which do the same for the linearization error, and $C_k$, which assigns the disturbance to the generators of $\Lambda_{k+1}$.
\end{itemize}
The second pass solves the \emph{joint program}
\begin{subequations}\label{eq:joint}
\begin{align}
\max\ \ &\phi(\sigma_0)\label{eq:jobj}\\
\text{s.t.}\ \ & \Dr{k+1}X_k-B_kV_k=A_k\Dr{k}\diag(\sigma_k),\label{eq:jT}\\
& \Dr{k+1}Y_k-B_kU_k=\diag(\varepsilon_k),\label{eq:jJ}\\
& \Dr{k+1}C_k=\diag(\wb),\label{eq:jC}\\
& \abs{X_k}\one+\abs{Y_k}\one+\abs{C_k}\one\le\sigma_{k+1},\label{eq:jx}\\
& \abs{V_k}\one+\abs{U_k}\one\le\varrho_k\le r_{u,k},\label{eq:ju}\\
& \abs{\Dr{k}}\sigma_k\le r_{x,k},\qquad\sigma_k\ge0,\label{eq:jbox}\\
& e_k\big(\abs{\Dr{k}}\sigma_k,\varrho_k\big)\le\varepsilon_k,\label{eq:je}\\
& \sigma_\Ns\le\one,\label{eq:jlast}
\end{align}
\end{subequations}
where \eqref{eq:jT}--\eqref{eq:je} hold for $k=0,\dots,\Ns-1$.

The constraints have a direct interpretation. By \eqref{eq:jT}, the image of every generator of $\Lambda_k$ is split between the generators of $\Lambda_{k+1}$ and the input; \eqref{eq:jJ} does the same for the linearization error, which the input may thus compensate in part; \eqref{eq:jC} assigns the disturbance to generators only, because the input is chosen before $w$ is known. The row sums in \eqref{eq:jx} and \eqref{eq:ju} add up what is used of each generator and of each input. Condition \eqref{eq:jx} requires $\Lambda_{k+1}$ to be large enough to contain all successors, \eqref{eq:ju} keeps the input in the input box, \eqref{eq:jbox} keeps $\Lambda_k$ in the safe box, and \eqref{eq:jlast} places the last set in the parent. In \eqref{eq:ju} and \eqref{eq:je}, the input bound and the error bound depend on each other, since the error depends on the input and the input reacts to the error. The proof of the following lemma resolves this circular dependence by a fixed-point argument.

\begin{lemma}[Safety and reachability of a step]\label{thm:onestep}
Let \eqref{eq:jT}--\eqref{eq:je} hold at step $k$. Then $\Lambda_k\subseteq\Xs$, and for every $x\in\Lambda_k$ there is an input $u\in\U$ with $\abs{u-\un_k}\le\varrho_k$ such that $f(x,u)+w\in\Lambda_{k+1}$ for all $w\in\W$.
\end{lemma}
\begin{proof}
Let $x=\xn_k+\Dr{k}\diag(\sigma_k)\beta$ with $\norm{\beta}_\infty\le1$. By \eqref{eq:jbox}, $\abs{x-\xn_k}\le\abs{\Dr{k}}\sigma_k\le r_{x,k}$, so $x\in\Xs$. For $v$ in the compact convex set $\mathcal V=\{v:\abs v\le\varrho_k\}$ let
\begin{equation*}
\psi(v)=f(x,\un_k+v)-\xn_{k+1}-A_k(x-\xn_k)-B_kv
\end{equation*}
be the linearization error. By \eqref{eq:lin} and \eqref{eq:je}, $\abs{\psi(v)}\le\varepsilon_k$ on $\mathcal V$. Hence $\psi(v)=\diag(\varepsilon_k)\eta(v)$ with $\norm{\eta(v)}_\infty\le1$, where $\eta_i(v)=\psi_i(v)/\varepsilon_{k,i}$ if $\varepsilon_{k,i}>0$ and $\eta_i(v)=0$ otherwise, and $\eta$ is continuous. Consider the map
\begin{equation}\label{eq:brouwer}
\Upsilon(v)=V_k\beta+U_k\,\eta(v).
\end{equation}
It is continuous, and $\abs{\Upsilon(v)}\le\abs{V_k}\one+\abs{U_k}\one\le\varrho_k$ by \eqref{eq:ju}, so it maps $\mathcal V$ into itself. By Brouwer's fixed point theorem there is $v^{\star}\in\mathcal V$ with $v^{\star}=\Upsilon(v^{\star})$, and $u=\un_k+v^\star\in\U$ since $\varrho_k\le r_{u,k}$. Let $\gamma=X_k\beta+Y_k\,\eta(v^{\star})$. By \eqref{eq:jT} and \eqref{eq:jJ},
\begin{equation*}
\begin{aligned}
\Dr{k+1}\gamma-B_kv^{\star}&=(\Dr{k+1}X_k-B_kV_k)\beta\\
&\quad+(\Dr{k+1}Y_k-B_kU_k)\,\eta(v^{\star})\\
&=A_k(x-\xn_k)+\psi(v^{\star}),
\end{aligned}
\end{equation*}
hence $f(x,\un_k+v^{\star})=\xn_{k+1}+\Dr{k+1}\gamma$. For $w=\diag(\wb)\omega\in\W$ with $\norm{\omega}_\infty\le1$, the next state is $\xn_{k+1}+\Dr{k+1}(\gamma+C_k\omega)$ by \eqref{eq:jC}, and $\abs{\gamma+C_k\omega}\le\sigma_{k+1}$ by \eqref{eq:jx}.
\end{proof}

\begin{theorem}[Certified edge]\label{cor:chain}
Every feasible point of \eqref{eq:joint} certifies the edge: $\Lambda_k\subseteq\Xs$ for $k<\Ns$, and from every state of $\Lambda_0$ there are inputs in $\U$, chosen causally, that keep the state in $\Lambda_1,\dots,\Lambda_{\Ns-1}$ and bring it into $\Lambda'$ for every disturbance sequence in $\W$.
\end{theorem}
\begin{proof}
Apply Lemma~\ref{thm:onestep} for $k=0,\dots,\Ns-1$. The input at step $k$ depends only on the current state. By \eqref{eq:jlast}, $\Lambda_\Ns=\zono{\xn_\Ns}{G'\diag(\sigma_\Ns)}\subseteq\zono{\xn_\Ns}{G'}=\Lambda'$.
\end{proof}

The generator identities \eqref{eq:jT}--\eqref{eq:jC} and the row sums \eqref{eq:jx} are an instance of the linear encodings of zonotope containment of \cite{SadraddiniTedrake19cont}. Here the input and the error are added as further generators, and the same coefficients serve the state and the input. No Minkowski difference and no intersection is computed.

\emph{Relation to the first pass.} The first pass is the special case of \eqref{eq:joint} in which the matrices are fixed up to the scaling. With $\Dr{k}=D_k$, set
\begin{equation}\label{eq:fwdmaps}
\begin{gathered}
X_k=T_k\diag(\sigma_k),\quad V_k=K_kD_k\diag(\sigma_k),\\
Y_k=J_k\diag(\varepsilon_k),\quad U_k=0,\\
C_k=J_k\diag(\wb),\quad \varrho_k=\abs{K_kD_k}\sigma_k.
\end{gathered}
\end{equation}
By \eqref{eq:fwdTJ} and $A^{\mathrm c}_k=A_k+B_kK_k$, the equalities \eqref{eq:jT}--\eqref{eq:jC} then hold for all $\sigma_k$ and $\varepsilon_k$, and the remaining constraints of \eqref{eq:joint} are those of \eqref{eq:first}. To give the sets more freedom of shape, the second pass also adds the coordinate directions to the intermediate templates,
\begin{equation}\label{eq:pass2templates}
\begin{gathered}
\Dr{0}=D_0,\qquad \Dr{\Ns}=G',\\
\Dr{k}=[\,D_k,\ I_n\,]\quad(0<k<\Ns),
\end{gathered}
\end{equation}
so that every set has at most $(o+1)n$ generators.

\begin{proposition}[The second pass does not lose the first]\label{cor:joint}
Every feasible point of \eqref{eq:first} gives a feasible point of \eqref{eq:joint} with the templates \eqref{eq:pass2templates} and the same $\sigma_0$. Hence the optimal value of the second pass is at least that of the first, and Algorithm~\ref{alg:qp}, started at this point, returns a certified set whose objective is not smaller and is strictly larger whenever a step is accepted.
\end{proposition}
\begin{proof}
Give the added columns the scaling factor zero, extend the matrices $X_k,V_k,Y_k,C_k$ of \eqref{eq:fwdmaps} by zero rows for the added columns of $\Dr{k+1}$ and by zero columns for those of $\Dr{k}$, and keep $\varrho_k$, $\varepsilon_k$ and $U_k=0$. The products $\Dr{k+1}X_k$, $\Dr{k+1}Y_k$, $\Dr{k+1}C_k$ and $\Dr{k}\diag(\sigma_k)$ change only by zero columns, and the row sums of the original rows do not change, so all constraints hold. The last claim is the acceptance rule.
\end{proof}

The proposition covers any further columns added to the templates, since they may be given zero scaling.

\emph{Solution.} The equalities of \eqref{eq:joint} are linear and the row sums are convex functions of the matrices, so \eqref{eq:je} is again the only nonconvex constraint, now with the radii $h_k=(\abs{\Dr{k}}\sigma_k,\varrho_k)$. Algorithm~\ref{alg:qp} applies with \eqref{eq:joint} in place of \eqref{eq:first}, and the error is first linearized at the radii of the first pass. Only the verification needs an additional step, because the maps now change with every solution. They are recovered from the matrices,
\begin{equation}\label{eq:subst}
\begin{aligned}
T^x_k&=X_k\diag(\sigma_k)^{-1}, & T^u_k&=V_k\diag(\sigma_k)^{-1},\\
J^x_k&=Y_k\diag(\varepsilon_k)^{-1}, & J^u_k&=U_k\diag(\varepsilon_k)^{-1},
\end{aligned}
\end{equation}
where columns that belong to zero entries are defined in Appendix~\ref{app:inputradius}. With the maps fixed, the smallest admissible input radii $\varrho_k(\sigma)$ and scaling factors $\sigma_{k+1}(\sigma)$ are computed forward in time with the nonlinear bounds $e_k$ by the recursion \eqref{eq:recursion} in Appendix~\ref{app:inputradius}, which generalizes \eqref{eq:param}. The proposal is then checked and corrected by \eqref{eq:Gamma}--\eqref{eq:gammastar}, with $\abs{\Dr{k}}\sigma_k(\sigma)$ and $\varrho_k(\sigma)$ in place of $\abs{D_k}\sigma_k(\sigma)$ and $\abs{K_kD_k}\sigma_k(\sigma)$. Proposition~\ref{prop:mono} holds for these quantities as well. The second-pass sets are kept if they pass this check and if their objective is strictly larger than that of the first pass; otherwise the edge keeps its certificate with linear feedback. If they are kept, generators of $\Lambda_0$ that are negligible relative to the interval hull of the set are removed (Appendix~\ref{app:params}); this gives a subset of $\Lambda_0$, so the certificate remains valid.

\begin{remark}[Fixing the maps in advance]\label{rem:fixedmaps}
The maps could also be fixed in another way, for example by computing them from \eqref{eq:jT}--\eqref{eq:jC} with the Moore--Penrose inverse of $[\,\Dr{k+1}\ \ -B_k\,]$. The problem may then become infeasible, and the resulting sets may not be larger than those of the first pass. We therefore keep the maps as unknowns.
\end{remark}}

\subsection{Convergence}\label{sec:conv}
{\color{blue}Because every proposal is verified before it is accepted, both passes can be stopped at any time (Proposition~\ref{prop:anytime} in Appendix~\ref{app:conv}). In the first pass, Algorithm~\ref{alg:qp} converges under smoothness, compactness, a regularity condition on the active constraints and proximal weights that are bounded and bounded away from zero: every accumulation point of the iterates is a KKT point of $\max_{\mathcal F}\phi$ (Theorem~\ref{thm:sqp} in Appendix~\ref{app:conv}). For the second pass, the tangent in \eqref{eq:jelin} can be replaced by a convex majorant of the error that is tight at the current iterate. Every convex program is then an inner approximation of \eqref{eq:joint}, so its solution needs no correction, and the accumulation points are KKT points of \eqref{eq:joint} (Theorem~\ref{thm:joint} in Appendix~\ref{app:jointconv}).

\begin{remark}[What the implementation does]\label{rem:jointimpl}
The implementation uses the tangent \eqref{eq:jelin} without the proximal term. Instead of solving each convex program to optimality before the next linearization, each pass runs the interior-point method once and updates the linearization and the Hessian bounds at its iterates, until it is close to convergence (Appendices~\ref{app:qpdetails} and~\ref{app:jointsolver}). Theorems~\ref{thm:sqp} and~\ref{thm:joint} do not cover this variant; Proposition~\ref{prop:anytime} does, because only the verified output is used. A rigorous floating-point guarantee would also require validated error allowances in the check \eqref{eq:Gamma} (Appendix~\ref{app:qpdetails}).
\end{remark}}

\begin{remark}[Relation to zonotopic TMPC]
{\color{blue}The generator scaling used in our refinement is related to the optimization of zonotopic tube cross-sections in TMPC. Diaconescu et al.~\cite{DiaconescuEtAl24} use elastically scaled zonotopes for systems with additive disturbances. Zhang et al.~\cite{ZhangPleusAlthoff26} optimize the nominal trajectory and the generator lengths online for linear systems with additive and parametric uncertainty, with prescribed gains and parallelotopes. In contrast, we fix the nominal trajectory of a selected edge and enlarge its certified initial set subject to reaching a prescribed parent set. The second pass also optimizes the input maps, without a prescribed feedback gain and without enumerating the facets of the zonotopes, and a fixed-point argument accounts for the dependence of the linearization error on the input.}
\end{remark}

\section{Tree growth and controller}\label{sec:tree}

{\color{blue}A node of the tree stores a zonotope $\Lambda=\zono{c}{G}$, its parent, and the nominal inputs and the certificate of the edge that connects it to its parent.}

\subsection{Growing the tree}\label{sec:grow}
{\color{blue}Algorithm~\ref{alg:tree} lists the complete procedure. The target set $\Xt$ itself is the root of the tree. Samples are drawn as in Section~\ref{sec:sampling}, a node and its trajectory are selected as in Section~\ref{sec:select}, and the selected edge is refined as in Section~\ref{sec:qp}, which gives sets $\Lambda_0,\dots,\Lambda_{\Ns-1}$.}

The set $\Lambda_0$ becomes the new node, connected to the node of the selected trajectory by an edge that stores the inputs $\un_0,\dots,\un_{\Ns-1}$, the sets along the edge and the data of the controller (Section~\ref{sec:controller}). {\color{blue}The new node is always added: it is certified, it covers states, and it may contain $x_0$. Its disturbance share \eqref{eq:share} decides how it is treated afterwards.
\begin{itemize}
\item If $\nu(\Lambda_0)<\tfrac12$, more than half of every generator remains after a further disturbance is absorbed, and the node is a regular node.
\item If $\nu(\Lambda_0)\ge\tfrac12$, the node is a \emph{bad child}. It is kept and may be extended later, but the counter $b_j$ of its parent is increased by one, which lowers the rank of the parent in \eqref{eq:rank}.
\item If $\nu(\Lambda_0)\ge1$, the node is in addition a \emph{dead end}: it stays in the tree, but it is never a candidate parent.
\end{itemize}
The counter of the parent is also increased when the refinement of the selected edge returns no verified set, in which case the sample adds no node. The test is sufficient only (Appendix~\ref{app:tree}), so a dead end is a node that this test cannot extend, not a set that is proved to have no predecessor.}

The search succeeds when a set contains $x_0$. {\color{blue}Further details of the candidates and of the connection phase are given in Appendix~\ref{app:tree}.}

\begin{algorithm}[t]
\caption{\ztrees{}}\label{alg:tree}
\begin{algorithmic}[1]
\Require $f$, $\U$, $\W$, $\Xs$, $\Xt$, $x_0$, $\Theta$, node and trial budgets
\State $\mathcal T\gets\{\Xt\}$ \Comment{seed}
\While{budgets remain and $x_0$ is uncovered}
  \State draw a sample by Appendix~\ref{app:tree}, counting every attempt
  \State skip rejected samples or stop if no node is extendable
  \State initialize the list of certified edges to empty
  \For{{\color{blue}each of the $n_{\mathrm c}$ candidates $\zono{c_j}{G_j}$ of \eqref{eq:rank}}}
    \State steer from $c_j$ to $x_{\mathrm s}$ \Comment{Section~\ref{sec:trajopt}}
    \State trim until safe
    \State \textbf{skip} the node if {\color{blue}fewer than $N_{\min}$ steps remain}
    \State simulate with $f$; form \eqref{eq:deflate}, skip if invalid
    \Repeat
      \State gains $K_k$ \eqref{eq:riccati}; $\delta_{j}\gets$ \eqref{eq:deltafwd}
      \State if no positive scale is verified, shorten the edge
      \State recheck the shortened trajectory and parent if needed
    \Until{$\delta_{j}>0$ or no step is left}
    \State {\color{blue}if the edge is empty, $b_j\gets b_j+1$ and skip}
    \State skip failed filters
    \State record the verified edge, {\color{blue}$d_j$ \eqref{eq:setdist} and $\nu_j$ \eqref{eq:share}}
  \EndFor
  \State if the list is empty, continue
  \State {\color{blue}$j^\ast\gets\arg\min_{j}\,(1+d_{j})(1+\nu_j)$ among recorded edges}
  \State first pass on edge $j^\ast$ \Comment{{\color{blue}\eqref{eq:first}, Algorithm~\ref{alg:qp}}}
  \State {\color{blue}add the axes to the templates} \Comment{{\color{blue}\eqref{eq:pass2templates}}}
  \State $(\Lambda_k)\gets$ second pass; verify \Comment{{\color{blue}\eqref{eq:joint}, Algorithm~\ref{alg:qp}}}
  \State retain a verified fallback if needed
  \State return a solution if a verified set contains $x_0$
  \State {\color{blue}if no set is verified, $b_{j^\ast}\gets b_{j^\ast}+1$ and continue}
  \State {\color{blue}add $\Lambda_0$ as a node}
  \State {\color{blue}if $\nu(\Lambda_0)\ge\tfrac12$, $b_{j^\ast}\gets b_{j^\ast}+1$; if $\nu(\Lambda_0)\ge1$, mark $\Lambda_0$ as a dead end}
\EndWhile
\end{algorithmic}
\end{algorithm}
{\color{blue}A node budget alone cannot bound the number of unsuccessful draws, so the number of trials is bounded as well. Exhausting a budget reports failure to find a certificate, without a claim of infeasibility.}

\subsection{Solution and controller}\label{sec:controller}
\begin{figure}[t]
\centering
\includegraphics[width=\linewidth]{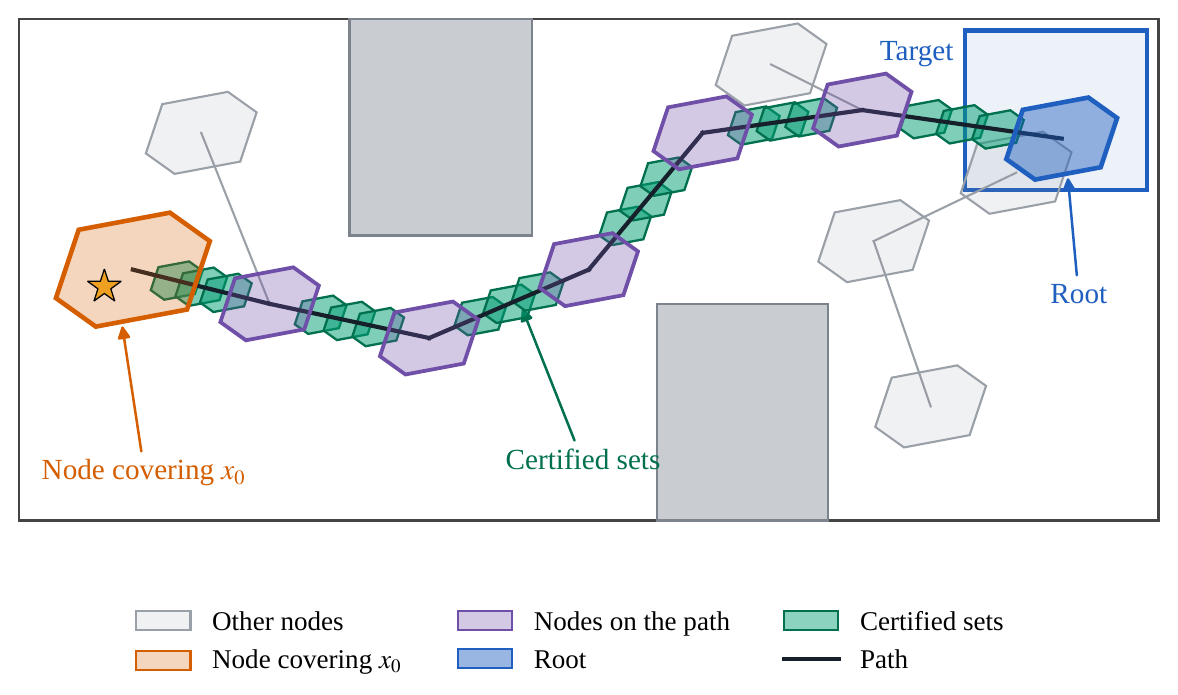}
\caption{Solution extraction: the node covering the initial state is connected to the root, which is the target set; the sets along the edges are part of the certificates of the edges.}\label{fig:path}
\end{figure}

When a set contains $x_0$, the path from that set to the root is read off the tree by following parents (Fig.~\ref{fig:path}). {\color{blue}If that set is an intermediate set of an edge, the edge is followed from there.} Each edge of the path provides its nominal trajectory $(\xn_k,\un_k)$, its sets and its {\color{blue}terminal} set in the parent. The result is a sequence of sets $\Lambda_0,\dots,\Lambda_N$ with $x_0\in\Lambda_0$ and $\Lambda_N\subseteq\Xt$.

After the second pass, the input exists by Lemma~\ref{thm:onestep}, but no formula for it is available. The controller is computed from the sets: at every step it applies any input in
\begin{equation}\label{eq:ctrl}
\mu(x,k)\in\{u:\ \abs{u-\un_k}\le r_{u,k},\ f(x,u)+\W\subseteq\Lambda_{k+1}\}.
\end{equation}
For input-affine dynamics $f(x,u)=f_0(x)+f_1(x)u$, such an input is found by an LP that is feasible by Lemma~\ref{thm:onestep} (Proposition~\ref{prop:ctrl} in Appendix~\ref{app:ctrl}). It uses the true dynamics at the measured state, so no linearization error enters online.

On an edge that keeps the forward linear-feedback certificate, the affine feedback
\begin{equation}\label{eq:affine}
\mu(x,k)=\un_k+K_k(x-\xn_k)
\end{equation}
is an explicit alternative that requires no optimization online (Proposition~\ref{prop:forward}).

\begin{theorem}[Soundness]\label{thm:sound}
{\color{blue}Let $\Lambda$ be a node connected to the root $\Xt$ by verified edges, and let the inputs satisfy \eqref{eq:ctrl} on every edge, or \eqref{eq:affine} on edges certified by Proposition~\ref{prop:forward}. Such inputs exist. Then, for every initial state in $\Lambda$ and every disturbance sequence,} the inputs belong to $\U$, the states remain in $\Xs$, and the state reaches $\Xt$ at the common terminal time given by the sum of the edge lengths. If $x_0\in\Lambda$, this solves Problem~\ref{prob}.
\end{theorem}
\begin{proof}
Consider an edge from a child $\Lambda_0$ to a parent $\Lambda_{\mathrm p}$, with {\color{blue}terminal} set $\Lambda'$. By Proposition~\ref{prop:forward}, or by {\color{blue}Theorem}~\ref{cor:chain} and the selection rule \eqref{eq:ctrl}, the inputs are admissible, the states stay in $\Lambda_k\subseteq\Xs$ and the last state lies in $\Lambda'$. By Lemma~\ref{lem:deflate}, $\Lambda'\subseteq\Lambda_{\mathrm p}$, so the argument applies to the next edge, starting in $\Lambda_{\mathrm p}$. After finitely many edges the state lies in the root $\Xt\subseteq\Xs$. If $\Lambda$ is an intermediate set of a chain, the first edge starts at that set.
\end{proof}

\begin{corollary}\label{cor:pred}
Theorem~\ref{thm:sound} holds for a tree grown with an approximate predecessor, for any map $g$.
\end{corollary}
\begin{proof}
The map $g$ enters only through the inputs $u_k$ and the end point $\hat x_0$, that is, through the choice of the nominal trajectory. The sets are computed along the trajectory \eqref{eq:fwd}, which satisfies the dynamics, and the edge ends in $\Lambda'\subseteq\Lambda$ by Lemma~\ref{lem:deflate}, which is what the proof of Theorem~\ref{thm:sound} uses.
\end{proof}

\section{Numerical examples}\label{sec:examples}

{\color{blue}We consider three systems of the form~\eqref{eq:sys}, obtained by an Euler discretization with step $\tau$: a four-state kinematic bicycle with two inputs, a six-state planar quadrotor with two inputs and a nine-state reduced-order three-dimensional quadrotor with three inputs. Their dynamics, constraints, targets and initial states are given in Appendix~\ref{app:models}. Lengths are in metres, times in seconds and angles in radians.}

\paragraph*{Setup} The settings are those of Appendix~\ref{app:params}. For each system, eight trees are grown with the random seeds $0,\dots,7$, and a run is \emph{successful} if a certified set of the tree contains $x_0$ within the node budget. For the first successful seed, the closed loop of Section~\ref{sec:controller} is simulated $100$ times {\color{blue}along the solution with the fewest steps among the certified sets of the final tree that contain $x_0$}. One run starts at $x_0$ and the others at random points of the certified set that contains $x_0$; the disturbances are drawn uniformly from $\W$ in half of the runs and from the vertices of $\W$ in the other half. {\color{blue}In all three examples, all $100$ closed-loop runs stay safe and end in the target set.}

\paragraph*{Computational resources} The planner is implemented in Python~3.13 with compiled C++ kernels (g++~13.3). Every tree is grown by one process, without parallel evaluation of the candidates, on a virtual machine with two virtual cores of an Intel Xeon processor and 8\,GB of memory, running Linux. {\color{blue}Every process uses one thread, and two trees were grown at the same time. The reported times are CPU times of the planner process.}

\subsection{Kinematic bicycle}
\begin{figure*}[t]
\centering
\includegraphics[width=0.325\linewidth]{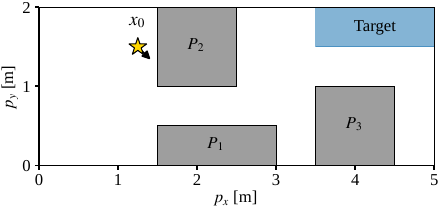}\hfill
\includegraphics[width=0.325\linewidth]{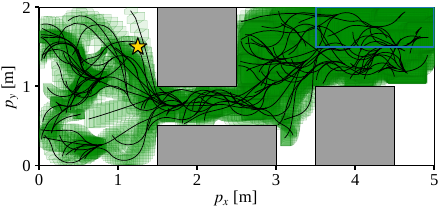}\hfill
\includegraphics[width=0.325\linewidth]{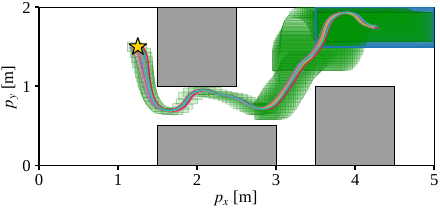}
\caption{Kinematic bicycle, seed 0. Left: the map with the obstacles, the target set (blue) and the initial state (star). Middle: the tree; every certified set is shown in green and the nominal trajectories of the edges in black. Right: the certified sets along the solution from $x_0$ and $30$ closed-loop trajectories.}\label{fig:exbicycle}
\end{figure*}

The vehicle starts at $x_0$ with speed $3.5$\,m/s and has to come to rest, $\abs{v}\le0.3$, in the target set, which lies behind the obstacles $P_1$ and $P_2$ (Fig.~\ref{fig:exbicycle}, left). The time step is $\tau=0.02$\,s and every extension has $\Ns=20$ steps, that is, $0.4$\,s. The node budget is $250$, and the growth stops as soon as $x_0$ is covered.

Table~\ref{tab:bicycle} lists the eight runs. The initial state is covered in 5 of 8 runs, {\color{blue}after 11 to 14\,s of CPU time; the other runs use the whole budget, in about 17\,s, without covering it}. Figure~\ref{fig:exbicycle} shows the tree of seed 0, with {\color{blue}202} nodes. Its solution has 5 edges and 100 steps (2\,s).

\begin{table}[t]
\centering\small
\caption{Kinematic bicycle: node budget $250$; a run stops when $x_0$ is covered.}\label{tab:bicycle}
\begin{tabular}{@{}cccc@{}}
\toprule
Seed & $x_0$ covered & Nodes & CPU time [s]\\\midrule
0 & {\color{blue}yes} & {\color{blue}202} & {\color{blue}11.7}\\
1 & {\color{blue}no} & {\color{blue}250} & {\color{blue}17.0}\\
2 & {\color{blue}yes} & {\color{blue}218} & {\color{blue}13.6}\\
3 & {\color{blue}yes} & {\color{blue}202} & {\color{blue}11.6}\\
4 & {\color{blue}yes} & {\color{blue}202} & {\color{blue}11.7}\\
5 & {\color{blue}yes} & {\color{blue}202} & {\color{blue}11.5}\\
6 & {\color{blue}no} & {\color{blue}250} & {\color{blue}17.4}\\
7 & {\color{blue}no} & {\color{blue}250} & {\color{blue}17.1}\\
\bottomrule
\end{tabular}
\end{table}

\subsection{Planar quadrotor}
\begin{figure*}[t]
\centering
\includegraphics[width=0.30\linewidth]{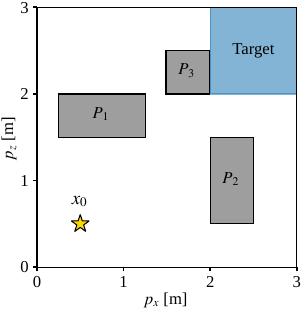}\hfill
\includegraphics[width=0.30\linewidth]{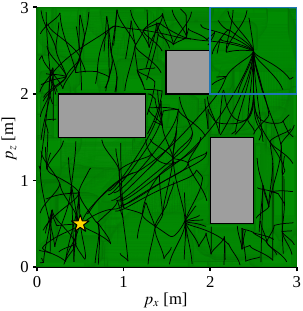}\hfill
\includegraphics[width=0.30\linewidth]{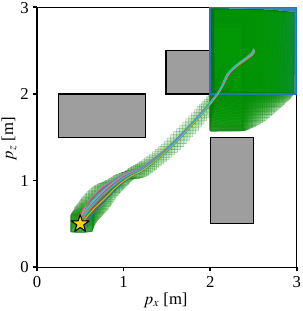}
\caption{{\color{blue}Planar quadrotor, seed 0. Panels and colours as in Fig.~\ref{fig:exbicycle}.}}\label{fig:exquad}
\end{figure*}

The quadrotor starts at rest at $x_0$ and has to reach the target set in the opposite corner of the domain, between three obstacles (Fig.~\ref{fig:exquad}, left). The time step is $\tau=0.02$\,s and every extension has $\Ns=50$ steps, that is, $1$\,s. Samples of the exploration phase have zero pitch, velocities and pitch rate. Every tree is grown to the full budget of $300$ nodes.

Table~\ref{tab:quad} lists the eight runs. {\color{blue}The initial state is covered in all 8 runs, after 3 to 41\,s of CPU time and at most $83$ nodes, that is, already in the exploration phase; a tree of $300$ nodes takes 177 to 198\,s.} Figure~\ref{fig:exquad} shows the tree of seed 0. Its solution has {\color{blue}3 edges and 149 steps (3\,s)}.

\begin{table}[t]
\centering\small
\caption{Planar quadrotor: node budget $300$.}\label{tab:quad}
\begin{tabular}{@{}ccccc@{}}
\toprule
 & $x_0$ & Nodes at & \multicolumn{2}{c}{CPU time [s]}\\
Seed & covered & coverage & to coverage & 300 nodes\\\midrule
0 & {\color{blue}yes} & {\color{blue}36} & {\color{blue}17} & {\color{blue}198}\\
1 & {\color{blue}yes} & {\color{blue}71} & {\color{blue}35} & {\color{blue}192}\\
2 & {\color{blue}yes} & {\color{blue}9} & {\color{blue}3} & {\color{blue}186}\\
3 & {\color{blue}yes} & {\color{blue}34} & {\color{blue}16} & {\color{blue}196}\\
4 & {\color{blue}yes} & {\color{blue}83} & {\color{blue}41} & {\color{blue}196}\\
5 & {\color{blue}yes} & {\color{blue}67} & {\color{blue}34} & {\color{blue}191}\\
6 & {\color{blue}yes} & {\color{blue}74} & {\color{blue}36} & {\color{blue}177}\\
7 & {\color{blue}yes} & {\color{blue}40} & {\color{blue}20} & {\color{blue}188}\\
\bottomrule
\end{tabular}
\end{table}

\subsection{Three-dimensional quadrotor}
\begin{figure*}[t]
\centering
\includegraphics[width=0.325\linewidth]{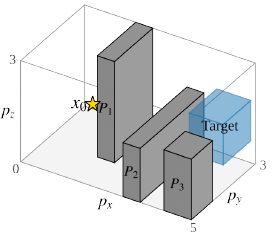}\hfill
\includegraphics[width=0.325\linewidth]{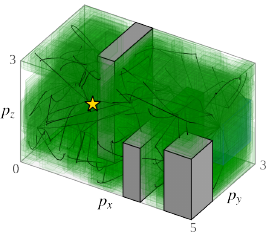}\hfill
\includegraphics[width=0.325\linewidth]{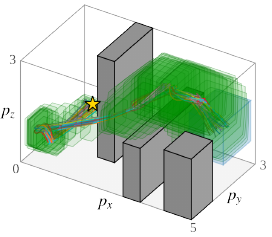}
\caption{{\color{blue}Three-dimensional quadrotor, seed 0. Oblique views; every set is the projection of its position zonotope. Panels and colours as in Fig.~\ref{fig:exbicycle}.}}\label{fig:exquad3d}
\end{figure*}

The quadrotor starts at hover at $x_0$ and has to reach the target set at the other end of the domain. The wall $P_1$ leaves an opening on one side, and the walls $P_2$ and $P_3$ have to be flown over (Fig.~\ref{fig:exquad3d}, left). The time step is $\tau=0.2$\,s and every extension has $\Ns=10$ steps, that is, $2$\,s. Samples of the exploration phase have zero velocities, roll and pitch. Every tree is grown to the full budget of $300$ nodes.

Table~\ref{tab:quad3d} lists the eight runs. The initial state is covered in 7 of 8 runs, {\color{blue}after 27 to 42\,s of CPU time; a tree of $300$ nodes takes 31 to 56\,s. The disturbance matters most in this example: between 44 and 146 of the $300$ nodes of a tree are dead ends (Section~\ref{sec:grow}), which count towards the node budget. In the run that does not cover $x_0$, they are 90 of the first 240 nodes.} Figure~\ref{fig:exquad3d} shows the tree of seed 0 in an oblique view. Its solution has {\color{blue}6 edges and 60 steps (12\,s)}.

\begin{table}[t]
\centering\small
\caption{Three-dimensional quadrotor: node budget $300$.}\label{tab:quad3d}
\begin{tabular}{@{}ccccc@{}}
\toprule
 & $x_0$ & Nodes at & \multicolumn{2}{c}{CPU time [s]}\\
Seed & covered & coverage & to coverage & 300 nodes\\\midrule
0 & {\color{blue}yes} & {\color{blue}240} & {\color{blue}42} & {\color{blue}56}\\
1 & {\color{blue}yes} & {\color{blue}241} & {\color{blue}31} & {\color{blue}39}\\
2 & {\color{blue}no} & {\color{blue}--} & {\color{blue}--} & {\color{blue}31}\\
3 & {\color{blue}yes} & {\color{blue}241} & {\color{blue}40} & {\color{blue}53}\\
4 & {\color{blue}yes} & {\color{blue}241} & {\color{blue}35} & {\color{blue}44}\\
5 & {\color{blue}yes} & {\color{blue}250} & {\color{blue}27} & {\color{blue}33}\\
6 & {\color{blue}yes} & {\color{blue}241} & {\color{blue}36} & {\color{blue}48}\\
7 & {\color{blue}yes} & {\color{blue}241} & {\color{blue}35} & {\color{blue}45}\\
\bottomrule
\end{tabular}
\end{table}

\subsection{Comparison with the ellipsoidal extension step of smart abstractions}\label{sec:ellipsoids}
We compare the propagation of certified sets along a given trajectory with the extension step of smart abstractions \cite{CalbertEgidioJungers24}, that is, the computation of a new cell from an existing one. This is not a comparison with the smart-abstraction approach as a whole: its construction of the cover by an RRT-like search with rewiring, its transition costs and its graph search are not implemented, and only its set propagation is. There, a transition into a given ellipsoid is designed by the convex program \cite[Eq.~(29), Corollary~1]{CalbertEgidioJungers24}: an ellipsoid of largest volume around a given centre and an affine feedback are computed subject to the matrix inequalities \cite[Eqs.~(25)--(28)]{CalbertEgidioJungers24}. The linearization remainder is bounded by a Lipschitz constant of the Jacobian times the squared radii of the state and input sets, the disturbance enters at the vertices of its set, and domain bounds and obstacles are handled by scaling the ellipsoid. We implemented this program with weight $\lambda=0$ on the transition cost, so that only the volume is maximized, and applied it backward, one time step at a time. Since the disturbance in \eqref{eq:sys} is additive, it does not enter the remainder, and the corresponding term of the bound in \cite{CalbertEgidioJungers24} is omitted, which favours the ellipsoids.

Both methods use the nominal trajectory of the bicycle solution of Fig.~\ref{fig:exbicycle}, with $100$ steps, and the same target: the target box for the zonotopes and the largest ellipsoid inside it for the ellipsoids. The zonotopes are computed as in the tree, on five edges of $20$ steps. Besides the program as published, with Euclidean norms over all states and inputs in the remainder bound, we tested a strengthened variant of our own, in which the norms are taken only over the variables that enter the nonlinearity, $\theta$, $v$ and $\kappa$, scaled by the region on which the curvature is bounded; the best of ten such regions is kept at every step.

\begin{figure*}[t]
\centering
\includegraphics[width=0.8\linewidth]{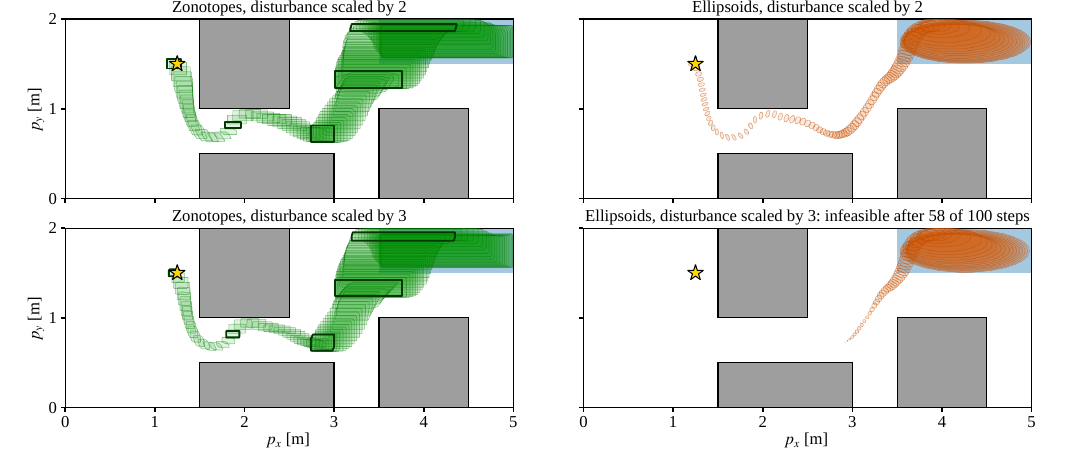}
\caption{Kinematic bicycle: certified zonotopes (left) and ellipsoids of the strengthened {\color{blue}variant of the program \cite[Eq.~(29)]{CalbertEgidioJungers24}} (right) along the same nominal trajectory, {\color{blue}with the disturbance bound of Appendix~\ref{sec:bicycle} multiplied by $2$ (top) and by $3$ (bottom); position projections. At the factor $3$, the ellipsoidal program becomes infeasible after $58$ steps. The sets of the five nodes, that is, the first set of each edge, are outlined in dark green.}}\label{fig:ellipsoids}
\end{figure*}

{\color{blue}The two computations differ in structure, and not only in the set representation. In \cite{CalbertEgidioJungers24}, every transition covers one time step: an ellipsoid and its affine feedback are computed by one program \cite[Eq.~(29)]{CalbertEgidioJungers24} from the ellipsoid that follows it, which is then kept fixed. The path thus consists of $100$ transitions that are optimized one at a time. Here, the $20$ sets of an edge are optimized jointly (Section~\ref{sec:qp}), so that a set can be shaped for what follows several steps later, and only the first set of an edge becomes a node. The five node sets are outlined in Fig.~\ref{fig:ellipsoids}. The comparison uses the time step $\tau=0.02$\,s of our example; a coarser discretization would need fewer transitions of the ellipsoidal method and was not tested.}

{\color{blue}The disturbance bound $\wb$ of Appendix~\ref{sec:bicycle} is multiplied by a factor, which is increased until a method no longer reaches the start of the trajectory. Table~\ref{tab:ellipsoids} lists, for each method, the largest tested factor for which the start is reached and the smallest for which it is not, and Fig.~\ref{fig:ellipsoids} shows the sets at two factors. Without disturbance all three computations reach the start, which confirms the setup.

The zonotopes reach the start for factors up to $3.25$ and fail at $3.5$, where one edge can be certified over only $18$ of its $20$ steps; in the tree, such an edge would be shortened. The strengthened variant of the ellipsoidal program \cite[Eq.~(29)]{CalbertEgidioJungers24} reaches it at a factor of $2$ and becomes infeasible at $3$, after $58$ of the $100$ steps. The program \cite[Eq.~(29)]{CalbertEgidioJungers24} as published reaches the start at a factor of $0.1$ and is infeasible from $0.15$ on; with the disturbance of the example itself, it stops after $9$ steps. Where both methods succeed, the zonotopes are larger. At a factor of $2$, the last zonotope has the half-widths $0.08$\,m and $0.05$\,m in position, $0.22$\,rad in heading and $0.25$\,m/s in speed, against $0.03$\,m, $0.03$\,m, $0.15$\,rad and $0.21$\,m/s for the interval hull of the last ellipsoid of the strengthened variant.

The two methods treat the constraints differently: an ellipsoid is scaled as a whole to satisfy a bound on one state, whereas the condition \eqref{eq:safecert} acts on each state separately. Both the set representation and the joint optimization over an edge may contribute to the difference; we did not separate their effects. The comparison covers one trajectory, which was generated by our planner, and the factors were tested on a coarse grid. We do not compare computation times, since the implementations differ.}

\begin{table}[t]
\centering\small
\caption{{\color{blue}Kinematic bicycle: zonotopes and ellipsoids of the extension step of \cite{CalbertEgidioJungers24}, computed by the convex program \cite[Eq.~(29)]{CalbertEgidioJungers24}, along the same nominal trajectory of $100$ steps, with the disturbance bound of Appendix~\ref{sec:bicycle} multiplied by a factor. Largest tested factor for which the start of the trajectory is reached, and smallest tested factor for which it is not.}}\label{tab:ellipsoids}
\begin{tabular}{@{}lcc@{}}
\toprule
{\color{blue}Method} & {\color{blue}Start reached} & {\color{blue}Start not reached}\\\midrule
{\color{blue}zonotopes} & {\color{blue}3.25} & {\color{blue}3.5}\\
{\color{blue}ellipsoids, strengthened} & {\color{blue}2} & {\color{blue}3}\\
{\color{blue}ellipsoids, as published} & {\color{blue}0.1} & {\color{blue}0.15}\\
\bottomrule
\end{tabular}
\end{table}

\section{Conclusion}\label{sec:conclusion}
We presented \ztrees{}, which grow a tree of certified zonotopes backward from the target for nonlinear systems with bounded additive disturbances. Each set is certified by conditions that account for the disturbance and the linearization error, without computing under-approximations of Minkowski differences or intersections, and safety is enforced by bounding componentwise deviations. Candidate edges are compared through a common scaling of a template, which is inexpensive, and the two refinement passes enlarge the sets of the selected edge only. In the examples, with eight random seeds per system, the initial state was covered in five runs for the bicycle{\color{blue}, in all runs for the planar quadrotor and in seven runs for the three-dimensional quadrotor}, and all closed-loop simulations on the reported solutions stayed safe and reached the target. {\color{blue}Along one bicycle trajectory, the zonotopes tolerated more than three times the disturbance of the example, whereas the ellipsoidal extension step of \cite{CalbertEgidioJungers24}, implemented on its own, tolerated about a tenth of it as published and twice as much in a strengthened form.}

The approach has limitations. It certifies neighbourhoods of the sampled trajectories only, so it is sound but not complete: {\color{blue}it may fail to cover an initial state from which Problem~\ref{prob} is solvable. It also} returns a first certified solution rather than an optimal one. Conservatism accumulates along a branch, which limits the admissible disturbance level. {\color{blue}Under larger disturbances, many extensions produce sets that are too thin to be extended, and these consume the node budget.} The guarantees hold for the discrete-time model~\eqref{eq:sys}; transferring them to a continuous-time system requires a validated discretization error and a separate check between samples. Finally, uniform sampling is inefficient in long, narrow passages. Future work includes guided sampling, {\color{blue}a more economical treatment of such nodes,} and evaluating the effect of set-based selection and of each refinement pass on coverage, computation time and robustness.

\section*{Declaration of generative AI and AI-assisted technologies in the writing process}
During the preparation of this work the authors used AI assistants (Claude, ChatGPT) to assist with software implementation, numerical experiments and drafting of the manuscript. The authors reviewed and edited the content as needed and take full responsibility for the content of the publication.

\bibliographystyle{ieeetr}
\bibliography{refs}

\appendices

\section{{\color{blue}Safe boxes and one-step certificate}}\label{app:cert}
\subsection{Safe boxes and input boxes}
{\color{blue}Fix $k\in[0;\Ns-1]$, let $\xn_k\in\Xs$ and $\un_k\in\U$, and write $\Xd=\hinterval{\underline x_{\mathrm d},\overline x_{\mathrm d}}$. Following \cite[Sec.~IV-A]{SerryYangOzayLiuACC}, the radii are initialized by the domain and the input bounds,
\[
\begin{aligned}
 r_{x,k}&=\min(\xn_k-\underline x_{\mathrm d},\overline x_{\mathrm d}-\xn_k),\\
 r_{u,k}&=\min(\un_k-\underline u,\overline u-\un_k).
\end{aligned}
\]
For each obstacle $\mathcal O_l$, let
\[
 d^{(l)}=\max\{\underline x^{(l)}-\xn_k,\ \mathbf 0,\ \xn_k-\overline x^{(l)}\}
\]
be the vector of distances to its coordinate intervals. An obstacle that leaves a coordinate unconstrained is given the full domain interval in that coordinate. With $i_l\in\arg\max_id^{(l)}_i$, only this coordinate is updated,
\begin{equation}\label{eq:boxupdate}
 (r_{x,k})_{i_l}\leftarrow\min\{(r_{x,k})_{i_l},\ \eta\,d^{(l)}_{i_l}\},
\end{equation}
with a factor $\eta\in\mathopen{]}0,1\mathclose{[}$; we use $\eta=0.99$. The \emph{safe box} and the \emph{input box} are $\Bx=\xn_k+\hinterval{-r_{x,k},r_{x,k}}$ and $\Bu=\un_k+\hinterval{-r_{u,k},r_{u,k}}$.

\begin{lemma}[Safe box]\label{lem:safebox}
$\Bx\subseteq\Xs$ and $\Bu\subseteq\U$.
\end{lemma}
\begin{proof}
The initial radii are the largest for which the boxes lie in $\Xd$ and $\U$, and the updates only decrease them. Since $\xn_k\notin\mathcal O_l$, $d^{(l)}_{i_l}>0$. Every $y\in\mathcal O_l$ satisfies $\abs{y_{i_l}-(\xn_k)_{i_l}}\ge d^{(l)}_{i_l}>\eta\,d^{(l)}_{i_l}\ge(r_{x,k})_{i_l}$, so $y\notin\Bx$.
\end{proof}

A trajectory is discarded if any component of either radius is zero. For a set $\Lambda_k=\zono{\xn_k}{D_k\diag(\sigma_k)}$, which shares its centre with $\Bx$,
\begin{equation}\label{eq:safecert}
\Lambda_k\subseteq\Bx\quad\Longleftrightarrow\quad\abs{D_k}\,\sigma_k\le r_{x,k},
\end{equation}
a linear condition on the scaling factors that acts on each state separately.}

\subsection{Verifying an edge with fixed maps}\label{app:inputradius}
{\color{blue}Consider a solution of a convex program of the second pass, which satisfies all constraints of \eqref{eq:joint} except possibly \eqref{eq:je}. For $\sigma_{k,i}>0$ and $\varepsilon_{k,i}>0$, the columns of the maps are given by \eqref{eq:subst}. For $\sigma_{k,i}=0$, let the $i$th column of $T^u_k$ be zero and that of $T^x_k$ any solution $y$ of $\Dr{k+1}y=A_k\Dr{k}\mathbf e_i$, which exists because $\Dr{k+1}$ has full row rank; for $\varepsilon_{k,i}=0$, let the $i$th column of $J^u_k$ be zero and that of $J^x_k$ any solution of $\Dr{k+1}y=\mathbf e_i$. By \eqref{eq:jT}--\eqref{eq:jC}, the maps satisfy
\begin{equation}\label{eq:maps}
\begin{aligned}
\Dr{k+1}T^x_k-B_kT^u_k&=A_k\Dr{k},\\
\Dr{k+1}J^x_k-B_kJ^u_k&=I,\qquad \Dr{k+1}C_k=\diag(\wb).
\end{aligned}
\end{equation}
Conversely, for any maps with \eqref{eq:maps} and any $\sigma_k,\varrho_k\ge0$, the matrices $X_k=T^x_k\diag(\sigma_k)$, $V_k=T^u_k\diag(\sigma_k)$, $Y_k=J^x_k\diag(\varepsilon_k)$ and $U_k=J^u_k\diag(\varepsilon_k)$ with $\varepsilon_k=e_k(\abs{\Dr{k}}\sigma_k,\varrho_k)$ satisfy \eqref{eq:jT}--\eqref{eq:jC} and \eqref{eq:je}. The row sums \eqref{eq:ju} and \eqref{eq:jx} become
\begin{align}
\abs{T^u_k}\sigma_k+\abs{J^u_k}\,e_k\big(\abs{\Dr{k}}\sigma_k,\varrho_k\big)&\le\varrho_k\le r_{u,k},\label{eq:post}\\
\abs{T^x_k}\sigma_k+\abs{J^x_k}\,e_k\big(\abs{\Dr{k}}\sigma_k,\varrho_k\big)+\abs{C_k}\one&\le\sigma_{k+1}.\label{eq:widthstep}
\end{align}
When the maps are fixed, only the initial scaling $\sigma$ is free, and the remaining quantities are computed forward in time. Suppose that $\sigma_k$ is known. Condition \eqref{eq:post} reads $F_{\sigma_k}(\varrho)\le\varrho\le r_{u,k}$ with the map
\begin{equation}\label{eq:Fmap}
F_{\sigma}(\varrho)=\abs{T^u_k}\sigma+\abs{J^u_k}\,e_k\big(\abs{\Dr{k}}\sigma,\varrho\big).
\end{equation}
The left-hand side of \eqref{eq:widthstep} is non-decreasing in $\varrho$, so the smallest admissible $\varrho$ requires the smallest scaling factors at the next step. This is the least fixed point of $F_{\sigma_k}$, denoted by $\varrho_k(\sigma_k)$ (Lemma~\ref{lem:radius}). With this choice and equality in \eqref{eq:widthstep}, the \emph{scaling recursion} is $\sigma_0=\sigma$ and, for $k=0,\dots,\Ns-1$,
\begin{equation}\label{eq:recursion}
\sigma_{k+1}=\abs{T^x_k}\sigma_k+\abs{J^x_k}\,e_k\big(\abs{\Dr{k}}\sigma_k,\varrho_k(\sigma_k)\big)+\abs{C_k}\one .
\end{equation}
If $\Gamma(\sigma)\le0$ in \eqref{eq:Gamma}, formed with $\abs{\Dr{k}}\sigma_k$ and $\varrho_k(\sigma_k)$, the quantities of the recursion form a feasible point of \eqref{eq:joint}, and the edge is certified by Theorem~\ref{cor:chain}. For the maps of the first pass, $J^u_k=0$, $\varrho_k(\sigma_k)=\abs{K_kD_k}\sigma_k$, and \eqref{eq:recursion} is \eqref{eq:param}.

It remains to compute $\varrho_k(\sigma)$.} An \emph{upper solution} of $F_\sigma$ is a vector with $F_\sigma(\varrho)\le\varrho\le r_{u,k}$. By \eqref{eq:emono}, $F_\sigma$ is non-decreasing, which permits monotone iteration when an upper solution exists.

\begin{lemma}[Computing the input radius]\label{lem:radius}
Let $e_k$ be continuous, $\varrho^{(0)}=0$ and $\varrho^{(i+1)}=F_\sigma(\varrho^{(i)})$.
\begin{enumerate}
\item[(i)] The iterates are non-decreasing. If an upper solution $\varrho\le r_{u,k}$ exists, they converge to a fixed point $\varrho_k(\sigma)\le\varrho$, the least fixed point of $F_\sigma$. If an iterate violates $\varrho^{(i)}\le r_{u,k}$, no admissible upper solution exists.
\item[(ii)] Among all admissible $\varrho$, $\varrho_k(\sigma)$ gives the smallest left-hand side in \eqref{eq:widthstep}.
\item[(iii)] Suppose that $F_\sigma$ is continuously differentiable near $\varrho_k(\sigma)<r_{u,k}$ and that its derivative there has spectral radius less than one. Then there is $d>0$ such that, for every small enough $\theta>0$, $\varrho^{(i)}+\theta d$ is an admissible upper solution for all large enough $i$.
\end{enumerate}
\end{lemma}

The proof is in Appendix~\ref{app:radius}. The iteration approaches the least fixed point \emph{from below}, so a finite iterate satisfies $F_\sigma(\varrho^{(i)})\ge\varrho^{(i)}$ and certifies the input bound only if equality holds. Part (iii) justifies the remedy used in the implementation: the last iterate is inflated slightly, and the inequality $F_\sigma(\varrho)\le\varrho$ is then \emph{verified}; the set is rejected if it fails. Two special cases need no iteration. If $J^u_k=0$, the input does not react to the remainder and $\varrho_k(\sigma)=\abs{T^u_k}\sigma$. If $f$ is affine in $u$, the input--input Hessian blocks are set to zero and the remaining bounds are held fixed, $e_k$ is affine in $\varrho$, $F_\sigma(\varrho)=b+M\varrho$ with $b,M\ge0$, and $\varrho_k(\sigma)=(I-M)^{-1}b$ when the spectral radius of $M$ is less than one and this vector fits the input box.

\section{Convergence results and proofs for Sections~\ref{sec:step} and~\ref{sec:qp}}\label{app:qp}

\subsection{Proof of Lemma~\ref{lem:radius}}\label{app:radius}
We drop the indices $k$ and $\sigma$. $F$ is non-decreasing by \eqref{eq:emono} and continuous, and $F\ge0$.

(i) $\varrho^{(1)}=F(0)\ge0=\varrho^{(0)}$, and $\varrho^{(i)}\ge\varrho^{(i-1)}$ implies $\varrho^{(i+1)}=F(\varrho^{(i)})\ge F(\varrho^{(i-1)})=\varrho^{(i)}$. Let $\varrho\le r_u$ satisfy $F(\varrho)\le\varrho$. Then $\varrho^{(0)}\le\varrho$, and $\varrho^{(i)}\le\varrho$ implies $\varrho^{(i+1)}\le F(\varrho)\le\varrho$. The iterates are therefore bounded and converge, and by continuity the limit $\varrho^{\star}$ is a fixed point with $\varrho^{\star}\le\varrho$. Every fixed point in the input box is an upper solution, so $\varrho^{\star}$ is the least one. The last claim is the contrapositive of $\varrho^{(i)}\le\varrho\le r_u$.

(ii) The left-hand side of \eqref{eq:widthstep} is non-decreasing in $\varrho$, and $\varrho^{\star}$ is below every admissible upper solution.

(iii) Let $F'\ge0$ be the derivative at $\varrho^{\star}$. Its spectral radius is less than one, so $d=(I-F')^{-1}\one=\sum_{l\ge0}(F')^l\one\ge\one$ and $F'd=d-\one$. Hence $F(\varrho^{\star}+\theta d)=\varrho^{\star}+\theta(d-\one)+o(\theta)<\varrho^{\star}+\theta d<r_u$ for every small enough $\theta>0$. For such a $\theta$, both sides of $F(\varrho^{(i)}+\theta d)\le\varrho^{(i)}+\theta d$ converge as $i\to\infty$ to the two sides of a strict inequality, so it holds for all large $i$.\qed

\subsection{Proof of Proposition~\ref{prop:mono}}\label{app:mono}
{\color{blue}We prove the proposition for the recursion \eqref{eq:recursion} with any fixed maps, which covers both passes; \eqref{eq:param} is the special case $J^u_k=0$, $\varrho_k(\sigma_k)=\abs{K_kD_k}\sigma_k$.}

(i) Let $\sigma\le\sigma'$. If $\sigma_k\le\sigma'_k$, then $F_{\sigma_k}\le F_{\sigma'_k}$ pointwise. The least fixed point $\varrho_k(\sigma'_k)$ of $F_{\sigma'_k}$ satisfies $F_{\sigma_k}(\varrho_k(\sigma'_k))\le\varrho_k(\sigma'_k)$, so $\varrho_k(\sigma_k)\le\varrho_k(\sigma'_k)$ by Lemma~\ref{lem:radius}. All terms of \eqref{eq:recursion} are non-decreasing, so $\sigma_{k+1}\le\sigma'_{k+1}$. Induction gives the claim for $\Gamma$, and $\Gamma(\sigma)\le\Gamma(\sigma')\le0$ gives the second one.

(ii) If $\sigma\in\mathcal F$, then $0\le\sigma$ gives $0\in\mathcal F$; the rest follows from (i) applied to {\color{blue}$\gamma\bar\sigma\le\gamma'\bar\sigma$ for $\gamma\le\gamma'$}.

(iii) Let $\sigma^{i}\in\mathcal F$ with $\sigma^{i}\to\sigma$. The vectors $\sigma^{i}_k$ and $\varrho^{i}_k=\varrho_k(\sigma^{i}_k)$ of the recursion are bounded, so along a subsequence they converge to $\bar\sigma_k$ and $\bar\varrho_k$ with $\bar\sigma_0=\sigma$. By continuity, $\bar\varrho_k\le r_{u,k}$ is a fixed point of $F_{\bar\sigma_k}$, the $\bar\sigma_k$ satisfy \eqref{eq:recursion} with $\bar\varrho_k$ in place of the least fixed point, and all constraints hold for them. By induction as in (i), $\sigma_k\le\bar\sigma_k$ and $\varrho_k(\sigma_k)\le\bar\varrho_k$ for the recursion started at $\sigma$. Hence $\Gamma(\sigma)\le0$. If no column of {\color{blue}$\Dr{0}$} is zero, {\color{blue}$\abs{\Dr{0}}\sigma\le r_{x,0}$} bounds every entry of $\sigma$.\qed

\subsection{{\color{blue}Convergence of the first pass}}\label{app:conv}
{\color{blue}The first statement covers both passes and every variant of the method, including the one implemented.

\begin{proposition}[Accepted updates]\label{prop:anytime}
Let no column of $\Dr{0}$ be zero, let the initial point be feasible with finite objective, and let a proposal be accepted only if $\Gamma\le0$ has been verified for it and $\phi$ increases by at least $\epsilon_\phi>0$. Then every iterate certifies the edge, the objective increases, and at most $\big(\bar\phi-\phi(\sigma^0_0)\big)/\epsilon_\phi$ proposals are accepted, where $\bar\phi=\max\{\phi(\sigma):\sigma\ge0,\ \abs{\Dr{0}}\sigma\le r_{x,0}\}$.
\end{proposition}
\begin{proof}
The acceptance test and Theorem~\ref{cor:chain} give the first two claims. The set in the definition of $\bar\phi$ is compact and contains every accepted $\sigma_0$, so $\det M$ attains a finite positive maximum there. Summing the required increases gives the bound.
\end{proof}

The second statement concerns the limit of Algorithm~\ref{alg:qp} in the first pass. The maps are the same in all iterations, and $\sigma=\sigma_0$ determines all other quantities by \eqref{eq:param}. The sign constraints on $\varepsilon_k$ and on $\sigma_k$, $k\ge1$, are redundant in \eqref{eq:first} and are omitted in its convexification. The variables $\varepsilon_k$ and $\sigma_k$, $k\ge1$, can then be eliminated, because all coefficients are non-negative and their smallest admissible values are the best ones. The recursion being linear in $\varepsilon_k$, this turns \eqref{eq:qp} into
\begin{equation}\label{eq:qpred}
\begin{aligned}
\max_{v\ge0}\ \ &\phi(v)-\tfrac{\mu_j}2\norm{v-\sigma^{j}}_2^2\\
\text{s.t.}\ \ &\Gamma(\sigma^{j})+\Gamma'(\sigma^{j})(v-\sigma^{j})\le0 ,
\end{aligned}
\end{equation}
where $\Gamma'$ follows by differentiating \eqref{eq:param}. We write $d^j=v-\sigma^j$ for its solution $v$. A point $\bar\sigma\in\mathcal F$ is a \emph{KKT point} of $\max_{\mathcal F}\phi$ if there are $\lambda,\omega\ge0$ with
\begin{equation}\label{eq:kkt}
\nabla\phi(\bar\sigma)=\Gamma'(\bar\sigma)^{\top}\lambda-\omega,\quad \lambda^{\top}\Gamma(\bar\sigma)=0,\quad \omega^{\top}\bar\sigma=0 .
\end{equation}

\begin{assumption}\label{ass:qp}
(a) $\Gamma$ is non-decreasing and continuously differentiable with a Lipschitz continuous derivative on a box $\hinterval{0,\bar\sigma_{\max}}$ containing $\mathcal F$ and all trial points. (b) $\mathcal F$ is compact. (c) If $\sigma\in\mathcal F$, $M(\sigma)\succ0$ and $\Gamma_i(\sigma)=0$, then $\Gamma_i'(\sigma)\sigma>0$. (d) $0<\underline\mu\le\mu_j\le\overline\mu$.
\end{assumption}

\begin{theorem}[Convergence of the first pass]\label{thm:sqp}
Let Assumption~\ref{ass:qp} hold. Then, in the first pass:
\begin{enumerate}
\item[(i)] every iterate of Algorithm~\ref{alg:qp} lies in $\mathcal F$, and $\phi(\sigma^{j})$ is non-decreasing and converges;
\item[(ii)] the backtracking terminates, with step sizes $t_j\ge\underline t$ for some $\underline t>0$ that does not depend on $j$;
\item[(iii)] the steps vanish, $\sum_j\norm{d^{j}}_2^2<\infty$, and
\begin{equation}\label{eq:rate}
\min_{0\le j<J}\norm{d^{j}}_2^2\le\frac{\max_{\mathcal F}\phi-\phi(\sigma^0)}{\varsigma\,\underline t\,\underline\mu\,J};
\end{equation}
\item[(iv)] if $d^{j}=0$, $\sigma^{j}$ is a KKT point; otherwise every accumulation point of the iterates is a KKT point. Its multipliers satisfy $\lambda^{\top}\Gamma'(\bar\sigma)\bar\sigma=n$.
\end{enumerate}
\end{theorem}}

The proof is given in Appendix~\ref{app:sqpproof}. {\color{blue}The scaling \eqref{eq:gammastar} restores feasibility after each step; feasible-iterate SQP methods for general problems do so by other means, for example by bending the search direction \cite{PanierTits93}.}

For the forward recursion the following sufficient conditions cover parts (a)--(c). {\color{blue}Part (d) is a choice of the proximal weights.}

\begin{lemma}\label{lem:assumption}
Let $\Theta$ have full row rank and no zero columns. Let the forward constraints be used with Hessian bounds $\overline H_{k,i}$ that are held fixed on given trust boxes contained in the safe and input boxes, with the trust radii in place of $r_{x,k}$ and $r_{u,k}$. Then $\Gamma$ is a polynomial whose coefficients are non-negative except for the constant terms, and Assumption~\ref{ass:qp}(a),(b) hold. {\color{blue}With $\Phi_{k}=A^{\mathrm c}_{k-1}\cdots A^{\mathrm c}_0$, Assumption~\ref{ass:qp}(c) holds if the rows of $\Phi_{k}$, $K_k\Phi_{k}$ and $R\Phi_{\Ns}$} that belong to active constraints are non-zero.
\end{lemma}
\begin{proof}
{\color{blue}By \eqref{eq:param}, $\sigma_{k+1}$ is affine in $\sigma_k$ and $\hat w_k$ with non-negative coefficients, and $\hat w_k=\wb+\tfrac12(h_k^{\top}\overline H_{k,i}h_k)_i$ is a quadratic form with non-negative coefficients in the radii $h_k$, which are linear in $\sigma_k$. Induction on $k$ gives the first claim and a smooth function on every bounded box.} The initial-state inequalities are affine and bound every nonnegative trial {\color{blue}point of \eqref{eq:qpred}} just as they bound the feasible points. Hence one such box suffices for (a). $\Theta$ has no zero column, so $\abs{\Theta}\sigma\le r_{x,0}$ bounds $\sigma$, which gives (b) with Proposition~\ref{prop:mono}. For (c), {\color{blue}let $l^{\top}$ be the row of $\Phi_{k}$, $K_k\Phi_{k}$ or $R\Phi_{\Ns}$ of constraint $i$. By \eqref{eq:fwdTJ}, $D_kT_{k-1}\cdots T_0=\Phi_k\Theta$ for $k<\Ns$ and $T_{\Ns-1}\cdots T_0=R\Phi_\Ns\Theta$. The part of $\Gamma'_i(\sigma)\sigma$ that does not come from the errors is a product of the absolute values of these factors with $\sigma$, and the part that comes from the errors is non-negative, so $\Gamma_i'(\sigma)\sigma\ge\abs{l^{\top}\Theta}\sigma=\norm{l^{\top}\Theta\diag(\sigma)}_1$.} Since $M(\sigma)\succ0$, $\Theta\diag(\sigma)$ has full row rank, and the right-hand side is positive for $l\neq0$.
\end{proof}

\begin{corollary}[Global optimality without {\color{blue}error}]\label{cor:global}
Under the hypotheses of Theorem~\ref{thm:sqp}, if the errors $e_k$ do not depend on $\sigma$, for example because $f$ is affine or because each $e_k$ is replaced by a fixed upper bound, then, in the setting of Lemma~\ref{lem:assumption}, $\Gamma$ is affine, $\max_{\mathcal F}\phi$ is a convex problem, $\phi(\sigma^{j})\to\max_{\mathcal F}\phi$, and $M(\sigma)$ is the same at every maximizer.
\end{corollary}
\begin{proof}
A concave function is maximized over a polytope, so KKT points are global maximizers, and $\phi(\sigma^{j})$ is monotone. $\log\det$ is strictly concave in $M$, and $M$ is linear in $\sigma$.
\end{proof}

\subsection{Proof of Theorem~\ref{thm:sqp}}\label{app:sqpproof}
Write $\sigma=\sigma^{j}$, $d=d^{j}$, $g=\nabla\phi(\sigma)$ and $\norm{\cdot}=\norm{\cdot}_2$. Let $L$ be such that $\Gamma_i(\sigma+y)\le\Gamma_i(\sigma)+\Gamma_i'(\sigma)y+\tfrac L2\norm{y}^2$ for all $i$ on the box of Assumption~\ref{ass:qp}(a), and let $\mathcal K=\{\sigma\in\mathcal F:\phi(\sigma)\ge\phi(\sigma^0)\}$. $\mathcal K$ is compact and $\det M\ge e^{\phi(\sigma^0)}>0$ on it, so $\phi$ is smooth near $\mathcal K$.

{\color{blue}\emph{Step 1: ascent property of the convex program.} The program \eqref{eq:qpred} is feasible, since $v=\sigma$ is, and strictly concave, so $d$ is unique, and $M(v)\succ0$. Its constraints are linear; hence there are $\lambda,\omega\ge0$ with}
\begin{gather}
\nabla\phi(v)-\mu_jd=\Gamma'(\sigma)^{\top}\lambda-\omega,\label{eq:qpkkt}\\
\lambda^{\top}\big(\Gamma(\sigma)+\Gamma'(\sigma)d\big)=0,\qquad\omega^{\top}(\sigma+d)=0.\nonumber
\end{gather}
{\color{blue}Let $\Delta=\phi(v)-\phi(\sigma)$. Since $\phi$ is concave, $\Delta\ge\nabla\phi(v)^{\top}d$. Multiplying \eqref{eq:qpkkt} by $d$ and using the complementarity conditions,
\begin{equation}\label{eq:ascent}
\Delta\ge\mu_j\norm d^2-\lambda^{\top}\Gamma(\sigma)+\omega^{\top}\sigma\ge\underline\mu\norm{d}^2 .
\end{equation}
Since also $\Delta\le g^{\top}d$, $\norm d\le\norm g/\underline\mu$, which is bounded on $\mathcal K$. If $d=0$, \eqref{eq:qpkkt} is \eqref{eq:kkt}; and $\Delta=0$ implies $d=0$.}

\emph{Step 2: cost of restoring feasibility.} By (c) and compactness of $\mathcal K$ there are $\epsilon,\kappa>0$ such that $\Gamma_i'(\sigma)\sigma\ge\kappa$ whenever $\sigma\in\mathcal K$ and $\Gamma_i(\sigma)\ge-\epsilon$; otherwise a convergent sequence would give a point that violates (c). Let $z=\sigma+td$ with $t\in\mathopen{]}0,1]$. The linearized constraints and $\Gamma(\sigma)\le0$ give
\begin{equation}\label{eq:viol}
\begin{aligned}
\Gamma_i(z)&\le(1-t)\Gamma_i(\sigma)+t\big(\Gamma_i(\sigma)+\Gamma_i'(\sigma)d\big)+\tfrac L2t^2\norm{d}^2\\
&\le\tfrac L2t^2\norm d^2 .
\end{aligned}
\end{equation}
Let $\gamma=1-\tfrac L\kappa t^2\norm d^2$. There is $t_1>0$, the same for all $\sigma\in\mathcal K$, such that for $t\le t_1$: $\gamma\ge\tfrac12$; for $i$ with $\Gamma_i(\sigma)\ge-\epsilon$, $\Gamma_i'(\zeta)z\ge\kappa/2$ on the segment from $\gamma z$ to $z$, because this segment tends to $\sigma$ uniformly as $t\to0$; and for all other $i$, $\Gamma_i(z)\le0$. In the first case, the mean value theorem gives $\Gamma_i(\gamma z)\le\tfrac L2t^2\norm d^2-(1-\gamma)\tfrac\kappa2=0$; in the second, $\Gamma_i(\gamma z)\le\Gamma_i(z)\le0$ by monotonicity. Therefore
\begin{equation}\label{eq:gammabound}
\gamma^{\star}(z)\ge1-\tfrac L\kappa\,t^2\norm{d}^2\qquad(t\le t_1).
\end{equation}

\emph{Step 3: step sizes.} {\color{blue}By concavity, $\phi(z)\ge\phi(\sigma)+t\Delta$ for $z=\sigma+td$. Since $\phi(\gamma z)=\phi(z)+n\log\gamma$ and $\log\gamma\ge-2(1-\gamma)$ for $\gamma\in[\tfrac12,1]$, \eqref{eq:gammabound} yields
\begin{equation*}
\phi\big(\gamma^{\star}(z)z\big)\ge\phi(\sigma)+t\Delta-\tfrac{2nL}\kappa\,t^2\norm{d}^2\qquad(t\le t_1).
\end{equation*}
By \eqref{eq:ascent}, $(1-\varsigma)t\Delta\ge(1-\varsigma)t\underline\mu\norm d^2$. The acceptance test therefore holds for all $t\le t_2$ with some $t_2>0$ that is the same for all $\sigma\in\mathcal K$, and backtracking by halves gives $t_j\ge\underline t=t_2/2$ (or $t_j=1$).} This proves (ii). Every accepted point is in $\mathcal F$ by \eqref{eq:gammastar} and does not decrease $\phi$, so all iterates stay in $\mathcal K$ and $\phi(\sigma^{j})$ converges, which is (i).

\emph{Step 4: vanishing steps.} The test and \eqref{eq:ascent} give $\phi(\sigma^{j+1})-\phi(\sigma^{j})\ge\varsigma\underline t\,{\color{blue}\underline\mu}\norm{d^{j}}^2$. Summation over $j<J$ gives (iii).

\emph{Step 5: accumulation points.} Let $\sigma^{j}\to\bar\sigma\in\mathcal K$ along a subsequence, with multipliers $\lambda^{j},\omega^{j}$ in \eqref{eq:qpkkt} {\color{blue}and solutions $v^j=\sigma^j+d^j\to\bar\sigma$. Multiplying \eqref{eq:qpkkt} by $v^{j}$ and using $\nabla\phi(v^j)^{\top}v^j=n$,
\begin{equation}\label{eq:multbound}
(\lambda^{j})^{\top}\Gamma'(\sigma^{j})v^{j}=n-\mu_j(d^{j})^{\top}v^{j}\to n .
\end{equation}}If $\lambda^{j}_i>0$, then $\Gamma_i(\sigma^{j})=-\Gamma_i'(\sigma^{j})d^{j}\to0$, so for large $j$ the constraint is among those with $\Gamma_i'(\sigma^{j})\sigma^{j}\ge\kappa$. The left-hand side of \eqref{eq:multbound} is thus at least $\tfrac\kappa2\norm{\lambda^{j}}_1$ for large $j$, and $\lambda^{j}$ is bounded; by \eqref{eq:qpkkt}, so is $\omega^{j}$. Along a further subsequence they converge to $\lambda,\omega\ge0$. Passing to the limit in \eqref{eq:qpkkt} and in the complementarity conditions, with {\color{blue}$\mu_j\norm{d^{j}}\le\overline\mu\norm{d^{j}}\to0$ and the continuity of $\nabla\phi$ at $\bar\sigma$}, gives \eqref{eq:kkt}. Multiplying \eqref{eq:kkt} by $\bar\sigma$ gives $\lambda^{\top}\Gamma'(\bar\sigma)\bar\sigma=n$.\qed

\subsection{Convergence of the second pass}\label{app:jointconv}
The constraint \eqref{eq:je} is the only nonconvex one in \eqref{eq:joint}. The following bound replaces it by a convex constraint. {\color{blue}
\begin{lemma}[Convex majorant of the error]\label{lem:major}
Let $\overline H_{k,i}\ge0$ be fixed and symmetric and let $L_{k,i}=\max_a\sum_b(\overline H_{k,i})_{ab}$. For $h,\hat h\ge0$ let
\begin{equation}\label{eq:major}
\begin{aligned}
\hat e_{k,i}(h;\hat h)={}&e_{k,i}(\hat h)+(\overline H_{k,i}\hat h)^{\top}(h-\hat h)\\
&+\tfrac{L_{k,i}}2\norm{h-\hat h}_2^2 .
\end{aligned}
\end{equation}
Then $\hat e_{k,i}$ is convex in $h$ and continuous in $\hat h$, $e_{k,i}(h)\le\hat e_{k,i}(h;\hat h)$, and value and gradient of both functions agree at $h=\hat h$.
\end{lemma}
\begin{proof}
The difference $\hat e_{k,i}(h;\hat h)-e_{k,i}(h)$ is $\tfrac12(h-\hat h)^{\top}(L_{k,i}I-\overline H_{k,i})(h-\hat h)$, which is non-negative because no eigenvalue of $\overline H_{k,i}$ exceeds its largest row sum $L_{k,i}$. The other claims are immediate.
\end{proof}}

Given a feasible point $z^j$ of \eqref{eq:joint}, form $h^j_k=(|\Dr{k}|\sigma^j_k,\varrho^j_k)$. Let $z^{j+1}$ solve the convex program obtained by replacing \eqref{eq:je} with
\begin{equation}\label{eq:jmaj}
\hat e_k\big((\abs{\Dr{k}}\sigma_k,\varrho_k);\,h^{j}_k\big)\le\varepsilon_k .
\end{equation}
This is an inner approximation scheme in the sense of \cite{MarksWright78}.

\begin{theorem}[Convergence of the second pass]\label{thm:joint}
Let the Hessian bounds be fixed on trust boxes contained in the safe and input boxes, with the trust radii in place of $r_{x,k},r_{u,k}$, let no column of any $\Dr{k}$ be zero, and let $z^0$ be feasible for \eqref{eq:joint} with $\phi(\sigma^0_0)>-\infty$. Then
\begin{enumerate}
\item[(i)] every $z^{j}$ is feasible for \eqref{eq:joint} and therefore certifies the edge, and $\phi(\sigma^{j}_0)$ is non-decreasing and converges;
\item[(ii)] {\color{blue}let $\bar z$ be an accumulation point, and let the convex program at $\bar z$ have a feasible point at which \eqref{eq:jmaj} is strict.} Then $\bar z$ is a KKT point of \eqref{eq:joint};
\item[(iii)] if the bounds $e_k$ do not depend on the variables, keep \eqref{eq:je} unchanged and solve once. Then $z^1$ is a global solution.
\end{enumerate}
\end{theorem}
The proof is given in Appendix~\ref{app:jointproof}. {\color{blue}The first-pass solution is an admissible start $z^0$ by Proposition~\ref{cor:joint}. Statement (iii) shows that, for constant error vectors, the second pass finds the best certificate of the form \eqref{eq:joint} for the given templates.}

\subsection{{\color{blue}Proof of Theorem~\ref{thm:joint}}}\label{app:jointproof}
Let $\mathcal Z$ be the feasible set of \eqref{eq:joint}, and let $\mathcal Z(\hat h)$ be the convex feasible set with \eqref{eq:jmaj} for the radii $\hat h=(\hat h_0,\dots,\hat h_{\Ns-1})$. {\color{blue}By Lemma~\ref{lem:major}, $\mathcal Z(\hat h)\subseteq\mathcal Z$, and a point $z\in\mathcal Z$ with radii $h$ lies in $\mathcal Z(h)$, because the majorant is tight at $h$.}

$\mathcal Z$ is bounded: \eqref{eq:jbox} bounds $\sigma_k$, since no column of $\Dr{k}$ is zero; \eqref{eq:jx} and \eqref{eq:ju} bound the matrices and $\varrho_k$; and \eqref{eq:jJ} bounds $\varepsilon_k$. It is closed because all functions are continuous. The convex programs therefore have solutions.

(i) $z^{j}\in\mathcal Z(h^{j})\subseteq\mathcal Z$ by induction, and $z^{j}$ is a feasible point of the program that defines $z^{j+1}$, so $\phi(\sigma^{j+1}_0)\ge\phi(\sigma^{j}_0)$. $\phi$ is bounded above on the compact set $\mathcal Z$.

(ii) Let $z^{j}\to\bar z$ along a subsequence, and let $\bar\phi=\lim_j\phi(\sigma^{j}_0)=\phi(\bar\sigma_0)$; the last equality holds since $\phi(\sigma^{j}_0)\ge\phi(\sigma^0_0)$ keeps the iterates in a set on which $\phi$ is continuous. Suppose that some $z^{\star}\in\mathcal Z(\bar h)$ had $\phi(\sigma^{\star}_0)>\bar\phi$. Let $z^{\mathrm s}$ be the point of the assumption, and $z_\theta=(1-\theta)z^{\star}+\theta z^{\mathrm s}$. By convexity, $z_\theta\in\mathcal Z(\bar h)$ and \eqref{eq:jmaj} is strict at $z_\theta$ for $\theta\in\mathopen{]}0,1]$ in every nonlinear row. By continuity at $\sigma^\star_0$ with $M(\sigma^\star_0)\succ0$, $\phi(\sigma_{\theta,0})>\bar\phi$ for small $\theta>0$; fix such a $\theta$. All other constraints do not depend on $\hat h$, and $\hat e_k(h;\hat h)$ is continuous in $\hat h$. Hence $z_\theta\in\mathcal Z(h^{j})$ for all large $j$ of the subsequence, and $\phi(\sigma^{j+1}_0)\ge\phi(\sigma_{\theta,0})>\bar\phi$, a contradiction. So $\bar z$ maximizes $\phi$ over $\mathcal Z(\bar h)$. With the absolute values written as linear inequalities in the positive and negative parts of the matrices, the only nonlinear constraints of this convex program are \eqref{eq:jmaj}, and one can mix the assumed point with $\bar z$ to obtain finite objective and strict nonlinear inequalities. This gives the refined Slater condition; hence $\bar z$ satisfies its KKT conditions. By Lemma~\ref{lem:major}, value and gradient of the constraints \eqref{eq:jmaj} and \eqref{eq:je} agree at $\bar z$, so these are the KKT conditions of \eqref{eq:joint}.

(iii) In this case \eqref{eq:je} is a linear constraint on $\varepsilon_k$, the program for $z^1$ is \eqref{eq:joint} itself, and it is convex.\qed

\subsection{Solving the joint program}\label{app:jointsolver}
\emph{Structure.} The matrices are written as differences of non-negative parts, so that \eqref{eq:jx} and \eqref{eq:ju} become linear, and the program is solved by a primal--dual interior-point method with a predictor--corrector step. The Newton system is reduced in three stages. (1) Every column of $[X_k;V_k]$, $[Y_k;U_k]$ and $C_k$ occurs in its own $n$ equalities \eqref{eq:jT}--\eqref{eq:jC} only and is eliminated with an $n\times n$ matrix. (2) The row sums \eqref{eq:jx}, \eqref{eq:ju} of a step couple these columns; their multipliers are eliminated with a matrix of size $\pr{k+1}+m$. (3) What remains is a symmetric positive definite system in $(\sigma_k,\varrho_k)$ that is block tridiagonal in $k$, since \eqref{eq:jx} couples consecutive steps only. With at most $p$ generators per set, $p\ge n\ge m$, one iteration costs $O(\Ns np^3)$ operations. Stages (1) and (2) are independent for different $k$ and are carried out in parallel.

\emph{Linearization.} At the start, $e_k$ is linearized at the radii of the first pass, and the radii may grow by at most a fixed factor. Once the iterates are nearly feasible, the linearization, the Hessian bounds and the limits on the radii are updated in every iteration; they are kept fixed again near convergence. The iteration stops at a small relative duality gap.

{\color{blue}\emph{Verification.} The check \eqref{eq:Gamma} is made after the forward propagation, after the first pass and after the second pass, with zero tolerance. The recursion is evaluated with Hessian bounds re-evaluated at the radii of the point under test, by interval arithmetic with outward rounding (Appendix~\ref{app:hessian}).}

\emph{Scaling.} States are measured in units of the interval hull of the templates, inputs in units of $r_{u,k}$ and errors in units of the first-pass errors, with positive replacement scales for zero entries. This matters when the disturbance bounds are several orders of magnitude smaller than the sets.

\emph{Recovery.} {\color{blue}The maps} follow from \eqref{eq:subst}. The small residuals in {\color{blue}\eqref{eq:jT}--\eqref{eq:jC}} left by the solver are removed by a weighted least-norm correction, and the corrected matrices are verified.

\subsection{{\color{blue}Solving the convex programs of the first pass}}\label{app:qpdetails}
{\color{blue}Problem \eqref{eq:first} contains only the vectors $\sigma_k$ and $\varepsilon_k$. It is solved by the same primal--dual interior-point method, with the exact gradient and Hessian \eqref{eq:objder} of the objective. After the elimination of the slack variables and of $\varepsilon_k$, the Newton system in $(\sigma_0,\dots,\sigma_{\Ns-1})$ is block tridiagonal, since every inequality couples at most two consecutive steps, and its blocks have the size $p_k\le on$ of the reduced templates. One iteration therefore costs $O(\Ns(on)^3)$ operations. The linearization and the Hessian bounds are updated as in the second pass.}

\emph{Numerical safety.} If the stored centres have a defect $d=f(\xn_k,\un_k)-\xn_{k+1}$, bound $|d|\le b$ componentwise. In \eqref{eq:fwdset} add $b$ to $\hat w_k$. {\color{blue}In \eqref{eq:joint}} one may instead use $e_k+b$ everywhere the remainder is allocated and keep $C_k$ for the physical disturbance. The fixed-point proof then uses $\psi(v)+d$ in place of the Taylor remainder. Charge the defect once. {\color{blue}Interval Hessian enclosures alone do not validate the double-precision arithmetic of the certificate. A rigorous implementation must also bound the rounding errors of the recursion, of the map identities, of the membership tests and of the online input computation.}
\section{Linearization error by interval arithmetic}\label{app:hessian}

\subsection{The error bound}
\begin{lemma}[\cite{SerryYangOzayLiuACC}]\label{lem:taylor}
Let $z=(x,u)$, $z_0=(\xn_k,\un_k)$, $h=(h_x,h_u)$ and let $\overline H_i\in\R^{(n+m)\times(n+m)}$ satisfy $(\overline H_i)_{ab}\ge\sup_{\abs{z-z_0}\le h}\abs{\partial^2f_i(z)/\partial z_a\partial z_b}$. Then \eqref{eq:lin} holds with $e_{k,i}(h)=\tfrac12h^{\top}\overline H_ih$.
\end{lemma}
\begin{proof}
By Taylor's theorem with the Lagrange remainder, $f_i(z)-f_i(z_0)-\nabla f_i(z_0)^{\top}(z-z_0)=\tfrac12(z-z_0)^{\top}\nabla^2f_i(\zeta_i)(z-z_0)$ for some $\zeta_i$ on the segment from $z_0$ to $z$, which lies in the box. With $\abs{z-z_0}\le h$, the right-hand side is at most $\tfrac12\sum_{a,b}(\overline H_i)_{ab}h_ah_b$ in absolute value.
\end{proof}

\subsection{Interval enclosures}
An interval is $\ivl{x}=[\underline x,\overline x]$. The elementary operations are
\begin{equation}
\begin{aligned}
\ivl x+\ivl y&=[\underline x+\underline y,\ \overline x+\overline y],\qquad -\ivl x=[-\overline x,-\underline x],\\
\ivl x\cdot\ivl y&=[\min P,\ \max P],\quad P=\{\underline x\underline y,\underline x\overline y,\overline x\underline y,\overline x\overline y\},\\
\cos\ivl x&=\big[\,\underline c,\ \overline c\,\big],\qquad \sin\ivl x=\cos(\ivl x-\tfrac{\pi}{2}),
\end{aligned}
\end{equation}
where $\overline c=1$ if $\ivl x$ contains a multiple of $2\pi$ and $\overline c=\max(\cos\underline x,\cos\overline x)$ otherwise, and $\underline c=-1$ if $\ivl x$ contains an odd multiple of $\pi$ and $\underline c=\min(\cos\underline x,\cos\overline x)$ otherwise. By the fundamental theorem of interval arithmetic \cite{MooreKearfottCloud09}, evaluating an expression with every variable replaced by its interval yields an interval that contains the range of the expression over the box. Each non-zero Hessian entry is written as an expression in the state and input variables and evaluated in this way; with the resulting enclosure $\ivl{H_{i,ab}}$, we set $(\overline H_i)_{ab}=\max(\abs{\underline H_{i,ab}},\abs{\overline H_{i,ab}})$, rounded up to the next floating-point number. The compiled kernels evaluate these expressions with outward rounding; the interval module of mpmath \cite{mpmath}, at double precision with outward rounding, serves as the reference implementation.

\subsection{Hessian entries of the examples}
The non-zero second derivatives are, up to the factor $\tau$ where applicable:
\begin{itemize}
\item bicycle: $\partial^2_{\theta\theta}f_1=-v\cos\theta$, $\partial^2_{\theta v}f_1=-\sin\theta$, $\partial^2_{\theta\theta}f_2=-v\sin\theta$, $\partial^2_{\theta v}f_2=\cos\theta$, $\partial^2_{v\kappa}f_3=1/L$;
\item planar quadrotor: $\partial^2_{\theta\theta}f_1=-v_x\cos\theta+v_z\sin\theta$, $\partial^2_{\theta v_x}f_1=-\sin\theta$, $\partial^2_{\theta v_z}f_1=-\cos\theta$, $\partial^2_{\theta\theta}f_2=-v_x\sin\theta-v_z\cos\theta$, $\partial^2_{\theta v_x}f_2=\cos\theta$, $\partial^2_{\theta v_z}f_2=-\sin\theta$, $\partial^2_{\theta\theta}f_4=g\sin\theta$, $\partial^2_{v_zq}f_4=1$, $\partial^2_{\theta\theta}f_5=g\cos\theta$, $\partial^2_{v_xq}f_5=-1$;
\item three-dimensional quadrotor, with $f_4,f_5,f_6$ the equations of $v_x,v_y,v_z$: $\partial^2_{\theta\theta}f_4=f\sin\theta$, $\partial^2_{f\theta}f_4=-\cos\theta$; $\partial^2_{\theta\theta}f_5=\partial^2_{\phi\phi}f_5=-f\cos\theta\sin\phi$, $\partial^2_{\theta\phi}f_5=-f\sin\theta\cos\phi$, $\partial^2_{f\theta}f_5=-\sin\theta\sin\phi$, $\partial^2_{f\phi}f_5=\cos\theta\cos\phi$; $\partial^2_{\theta\theta}f_6=\partial^2_{\phi\phi}f_6=-f\cos\theta\cos\phi$, $\partial^2_{\theta\phi}f_6=f\sin\theta\sin\phi$, $\partial^2_{f\theta}f_6=-\sin\theta\cos\phi$, $\partial^2_{f\phi}f_6=-\cos\theta\sin\phi$.
\end{itemize}
\section{Trajectory optimization}\label{app:steer}

\subsection{Backward rollout}
By Assumption~\ref{ass:f} and the implicit function theorem, {\color{blue}the map $x\mapsto f(x,u)$ is locally invertible for each $u$, with the predecessor $\chi(x,u)$ as its inverse.} Given a node centre $c$ and inputs $\mathbf u=(u_0,\dots,u_{\Ns-1})$, the backward trajectory is $x_\Ns=c$ and $x_k=\chi(x_{k+1},u_k)$, $k=\Ns-1,\dots,0$. For the three-dimensional quadrotor the predecessor is available in closed form and is used: with successor quantities marked by a superscript $+$, $f=f^+-\tau u_f$, $\phi=\phi^+-\tau u_\phi$, $\theta=\theta^+-\tau u_\theta$, then
\[
 v=v^+-\tau\begin{bmatrix}-f\sin\theta\\ f\cos\theta\sin\phi\\ f\cos\theta\cos\phi-g\end{bmatrix},\qquad p=p^+-\tau v .
\]
For the bicycle and the planar quadrotor, {\color{blue}$\chi$ is approximated by the fixed-point iteration \eqref{eq:fp} (Appendix~\ref{app:pred}).}

\subsection{Sensitivities}
Let $A_k=\partial f/\partial x$ and $B_k=\partial f/\partial u$ at $(x_k,u_k)$. Differentiating $f(x_k,u_k)=x_{k+1}$ gives $A_k\delta x_k+B_k\delta u_k=\delta x_{k+1}$, i.e.
\begin{equation}
\delta x_k=A_k^{-1}\delta x_{k+1}-A_k^{-1}B_k\,\delta u_k,\qquad\delta x_\Ns=0 .
\end{equation}
Hence $S_k=\partial x_k/\partial\mathbf u\in\R^{n\times m\Ns}$ satisfies $S_\Ns=0$ and
\begin{equation}
S_k=A_k^{-1}S_{k+1}-A_k^{-1}B_k\,E_k,
\end{equation}
where $E_k$ selects $u_k$ from $\mathbf u$. {\color{blue}With $g$ in place of $\chi$, $A_k$ and $B_k$ are evaluated at the computed states $(\hat x_k,u_k)$.}

\subsection{Solving the QPs}
With $y=\mathbf u-(u_{\mathrm c},\dots,u_{\mathrm c})$, problem \eqref{eq:trajqp} reads $\min\frac12y^\top Hy-b^\top y$ subject to $\underline y\le y\le\overline y$. Since $r_u>0$, $H$ is positive definite and the solution is unique. It is computed by a primal--dual interior-point method with predictor and corrector steps, which stops when the stationarity residual and the complementarity gap are negligible.

\subsection{{\color{blue}Initial guess, stopping rule and number of steps}}\label{app:horizon}
{\color{blue}For each sample, one constant input sequence serves as the initial guess of every candidate {\color{blue}parent}; its value is drawn uniformly from $\U_{\mathrm s}$. The step of an iteration is halved at most six times. The iterations stop when the relative decrease of $J$ in one iteration is below $10^{-3}$, when no step decreases $J$, when $J$ has decreased by less than $5\%$ over the last five iterations, or after $n_{\mathrm r}=20$ iterations.} {\color{blue}In the examples, the number of steps $\Ns$ of an edge is fixed for each system, the same for all candidates and in both phases (Table~\ref{tab:params}). It can also take different values: for instance, a set of values can be tried for every candidate, with the longer ones used for samples far from the tree, or the value can be increased after failed extensions. A larger $\Ns$ lets an edge reach farther, but it adds constraints and lets the disturbance accumulate over more steps, which can only make the terminal condition $\sigma_{\Ns}\le\one$ harder to satisfy.} A state is safe if it is in $\Xs$ and admits a safe box (Lemma~\ref{lem:safebox}) with radii above {\color{blue}the margin $0.02$}. {\color{blue}Two auxiliary tests of Appendix~\ref{app:tree}, the dismissal of samples and the rejection of duplicates, use the fixed weighted distance}
\begin{equation}\label{eq:dist}
{\color{blue}d_{\omega}(x,y)}=\norm{(x-y)_{\mathrm{pos}}}_2+\sum_{i\notin\mathrm{pos}}\omega_i\abs{x_i-y_i},
\end{equation}
with weights $\omega_i$ on the non-position states (Table~\ref{tab:params}). For the three-dimensional quadrotor the Euclidean norm is taken over $(p_x,p_y)$, and $p_z$ enters the sum with weight one.

\section{Approximate predecessor}\label{app:pred}

\subsection{Convergence of the fixed-point iteration}\label{app:predconv}
Use compatible vector norms and their induced matrix norms. Let $A=f_x$, $B=f_u$ and let $K$ be a compact set of successor--input pairs $(x,u)$. Assume a continuous branch $\chi$ satisfying $f(\chi(x,u),u)=x$ is defined on a neighbourhood of $K$. Set $\rho(x,u)=\norm{x-\chi(x,u)}$, $\rho_{\max}=\max_K\rho$ and $\mathcal B(x,u)=\{y:\norm{y-\chi(x,u)}\le\rho(x,u)\}$. Assume $f$ is $C^2$ on a neighbourhood of all $(y,u)$ so obtained.

\begin{theorem}[Convergence of the iterates]\label{thm:fp}
Suppose that there are constants $0<q<1$, $b$, $L_A$ and $L_B$ such that, for all $(x,u)\in K$ and all $y,y'\in\mathcal B(x,u)$,
\begin{gather*}
\norm{I-A(y,u)}\le q,\qquad \norm{B(y,u)}\le b,\\
\norm{A(y,u)-A(y',u)}\le L_A\norm{y-y'},\\ \norm{B(y,u)-B(y',u)}\le L_B\norm{y-y'} .
\end{gather*}
Then the iterates $y_k(x,u)$ of \eqref{eq:fp} stay in $\mathcal B(x,u)$, and, with $A_k=A(y_k,u)$ and $B_k=B(y_k,u)$, uniformly on $K$ and for every $k\ge0$:
\begin{enumerate}
\item[(i)] $\norm{y_k-\chi}\le q^k\rho_{\max}$;
\item[(ii)] the Jacobians of the predecessor evaluated at the iterates satisfy
\begin{gather*}
\Big\|A_k^{-1}-\frac{\partial\chi}{\partial x}\Big\|\le\frac{L_A\rho_{\max}}{(1-q)^2}\,q^k,\\
\Big\|A_k^{-1}B_k+\frac{\partial\chi}{\partial u}\Big\|\le\Big(\frac{L_B}{1-q}+\frac{L_Ab}{(1-q)^2}\Big)\rho_{\max}\,q^k .
\end{gather*}
\end{enumerate}
\end{theorem}

{\color{blue}Part (ii) concerns the sensitivities used by the steering. The Lipschitz constants exist because $f$ is twice continuously differentiable (Assumption~\ref{ass:f}).}

\subsection{Finite termination for triangular dynamics}\label{app:predtri}
Suppose the components of $R$ can be ordered so that $R_i(x,u)$ depends on $x$ only through $x_1,\dots,x_{i-1}$, so that $I-A=-\tau\,\partial R/\partial x$ is strictly triangular. Then the iteration \eqref{eq:fp} is exact after finitely many steps: $y_{k,i}=\chi_i(x,u)$ for every $k\ge i$. Indeed, $y_{k+1,i}=x_i-\tau R_i(y_{k,1},\dots,y_{k,i-1},u)$. For $i=1$ the right-hand side does not depend on $y_k$, so $y_{1,1}=\chi_1$. If $y_{k,j}=\chi_j$ for all $j<i$ and all $k\ge i-1$, then $y_{k+1,i}=x_i-\tau R_i(\chi_1,\dots,\chi_{i-1},u)=\chi_i$ for $k\ge i-1$. After $n$ steps the whole vector is exact, with no condition on $\tau$. For the bicycle, the speed depends on no other state, the heading on the speed, and the position on the speed and heading, so the speed, heading and position are exact after one, two and three steps.

\subsection{Stopping rule}
{\color{blue}The fixed-point iteration stops at the tolerance $\epsilon_\chi$ or after $k_{\max}$ steps (Table~\ref{tab:params}).} Under the conditions of Theorem~\ref{thm:fp}, $\norm{y_k-\chi(x,u)}\le\epsilon'_\chi/(1-q)$, where $\epsilon'_\chi$ bounds the residual in the norm of the theorem, since $y_k-y^\ast=(y_k-y_{k+1})+(T(y_k)-T(y^\ast))$ with $T(y)=y+x-f(y,u)$. If the fixed-point iteration does not reach the tolerance, the last iterate is used; the correction of Section~\ref{sec:correct} then absorbs, or rejects, the larger error.

\subsection{Proof of Theorem~\ref{thm:fp}}
Fix $(x,u)\in K$ and write $y^\ast=\chi(x,u)$, $A_k=A(y_k,u)$, $B_k=B(y_k,u)$, $A^\ast=A(y^\ast,u)$, $B^\ast=B(y^\ast,u)$ and $\rho=\rho(x,u)\le\rho_{\max}$.

(i) Let $T(y)=y+x-f(y,u)$, so that $y_{k+1}=T(y_k)$, $T(y^\ast)=y^\ast$ and $\partial T/\partial y=I-A$. The ball $\mathcal B(x,u)$ is convex, so the mean value inequality gives $\norm{T(y)-y^\ast}\le q\norm{y-y^\ast}$ for $y\in\mathcal B(x,u)$. Since $y_0=x\in\mathcal B(x,u)$, induction gives $y_k\in\mathcal B(x,u)$ and $\norm{y_k-y^\ast}\le q^k\rho$.

Since $\norm{I-A}\le q<1$ on the ball, $A=I-(I-A)$ is invertible there with $\norm{A^{-1}}\le\sum_j q^j=1/(1-q)$ (Neumann series). By the implicit function theorem, $\chi$ is continuously differentiable with $\partial\chi/\partial x=(A^\ast)^{-1}$ and $\partial\chi/\partial u=-(A^\ast)^{-1}B^\ast$.

(ii) {\color{blue}With (i) and the Lipschitz bounds, $\norm{A^\ast-A_k}\le L_Aq^k\rho$ and $\norm{B^\ast-B_k}\le L_Bq^k\rho$.} Use $A_k^{-1}-(A^\ast)^{-1}=A_k^{-1}(A^\ast-A_k)(A^\ast)^{-1}$. Both inverse norms are at most $1/(1-q)$. Therefore
\begin{align*}
\norm{A_k^{-1}-(A^\ast)^{-1}}&\le\frac{\norm{A^\ast-A_k}}{(1-q)^2}
 \le\frac{L_A\rho q^k}{(1-q)^2},\\
\norm{A_k^{-1}B_k-(A^\ast)^{-1}B^\ast}&\le\norm{A_k^{-1}}\norm{B_k-B^\ast}\\
&\quad+\norm{A_k^{-1}-(A^\ast)^{-1}}\norm{B^\ast}\\
&\le\Big(\frac{L_B}{1-q}+\frac{L_Ab}{(1-q)^2}\Big)\rho\,q^k .
\end{align*}
The estimates are uniform because $\rho\le\rho_{\max}$ on $K$.\qed

\subsection{Deflation}
{\color{blue}The best choice of $\xi$} in the sense of the largest guaranteed fraction $1-\norm{\xi}_\infty$ of every generator is the solution of the LP
\begin{equation}\label{eq:xilp}
\min_{\xi,\,t}\ t\quad\text{s.t.}\quad G\xi=\xn_\Ns-c,\quad -t\one\le\xi\le t\one,
\end{equation}
whose optimal value is the gauge of $\xn_\Ns$ in $\Lambda$. The implementation avoids the LP and uses a weighted least-norm solution $\xi=\diag(\omega)G^{\top}(G\diag(\omega)G^{\top})^{-1}(\xn_\Ns-c)$, whose weights are adapted in a few iterations to reduce the largest entries. Safety of the forward trajectory \eqref{eq:fwd} is tested state by state before $\xi$ is computed.

\section{Tree growth in detail}\label{app:tree}

\subsection{Sampling}
In the exploration phase, the position of a sample is uniform in the domain. For the bicycle, the heading is uniform in its range and the speed in $[-1.5,6]$. For the planar quadrotor, the pitch, the velocities and the pitch rate of a sample are zero. For the three-dimensional quadrotor, the velocities, the roll and the pitch are zero, and the thrust is uniform in $[0.8g,1.2g]$. {\color{blue}A sample is dismissed if it lies in the set of one of its five nearest nodes in the distance \eqref{eq:dist}.} If no node is available for an extension towards $x_0$ (see below), the sample is drawn uniformly instead.

\subsection{{\color{blue}Metric and candidates}}
{\color{blue}The matrix $\Pi_{\mathrm s}$ of \eqref{eq:metric} is computed once per sample. With $\bar A=A_{\mathrm s}^{-1}$, $\bar B=-A_{\mathrm s}^{-1}B_{\mathrm s}$, $Q_{\mathrm s}=\diag(h)^{-2}$ and $R_{\mathrm s}=r_u\diag(u_{\mathrm{half}})^{-2}$, it is the stabilizing solution of
\begin{equation*}
\Pi=\bar A^{\top}\Pi\bar A-\bar A^{\top}\Pi\bar B\big(R_{\mathrm s}+\bar B^{\top}\Pi\bar B\big)^{-1}\bar B^{\top}\Pi\bar A+Q_{\mathrm s}.
\end{equation*}
If there is no such solution or it is ill-conditioned, as can happen for the bicycle at rest, $\Pi_{\mathrm s}=Q_{\mathrm s}$ is used. The candidates are the nodes with the smallest value of \eqref{eq:rank}, with $\lambda_{\mathrm b}=0.5$: $n_{\mathrm c}=10$ of them in the exploration phase and $30$ in the connection phase. Dead ends are excluded. A node whose extension towards $x_0$ failed or was rejected is \emph{stuck} and is skipped for samples equal to $x_0$.}

\subsection{Certification of a candidate}
{\color{blue}The gains \eqref{eq:riccati} are computed first with the weights shaped by the parent and then, if no scaling is found, with the diagonal weights. The bisection for $\delta_{j}$ uses a finite number of trials, so failure to find a positive value need not exclude smaller scales. Two adaptations of $R$ to $\sigma_\Ns$ at the current $\delta$ are made between searches, and feasibility is rechecked after each. When the first step of the trajectory is dropped, the remaining trajectory is recomputed with the inputs of the last $\Ns-1$ steps and its own $\xi$, down to a single step.}

\subsection{Selection}
For samples equal to $x_0$, a trajectory is considered only if the start of its certified trajectory is closer to $x_0$ than the centre of its node {\color{blue}in the metric \eqref{eq:metric}}, so that the branch makes progress. A trajectory is also rejected if the start of its trajectory is within distance $0.02$ of an existing node centre {\color{blue}in the distance \eqref{eq:dist}}. {\color{blue}The minimum in \eqref{eq:setdist} is computed by a bounded-variable least-squares method. Values below $10^{-9}$ are set to zero, so that ties among sets that contain the sample are resolved by the order of \eqref{eq:rank} and not by rounding.}

\subsection{{\color{blue}Disturbance share}}
{\color{blue}Let $\zono{\xn}{G}$ be a set with $G$ of full row rank. Every $w\in\W$ satisfies $w=G\gamma$ with $\gamma=G^{\dagger}w$ and $\abs{\gamma}\le\abs{G^{\dagger}}\wb$. The vector
\begin{equation}\label{eq:trunc}
s=\one-\abs{G^{\dagger}}\wb,\qquad \min_i s_i=1-\nu\big(\zono{\xn}{G}\big),
\end{equation}
is therefore the fraction of every generator that remains after the disturbance of a further edge is absorbed with this allocation. In these terms, a regular node of Section~\ref{sec:grow} has $\min_is_i>\tfrac12$, and a dead end has $\min_is_i\le0$. The test is sufficient only: other allocations of the disturbance can succeed when it fails.}

\subsection{{\color{blue}Membership}}
{\color{blue}The membership tests of samples and of $x_0$ first check the necessary condition $\abs{y-c}\le\abs{G}\one$. A point $y$ belongs to $\zono{c}{G}$ if and only if the LP
\begin{equation}\label{eq:member}
\gamma^{\star}=\min_{z,\gamma}\ \gamma\quad\text{s.t.}\quad Gz=y-c,\ \ -\gamma\one\le z\le\gamma\one
\end{equation}
has $\gamma^{\star}\le1$. The state $x_0$ is tested for every set of the refined chain.}

\section{Set-based controller}\label{app:ctrl}
Let $\Dr{k+1}$, $C_k$ and $\sigma_{k+1}$ be the data of a certified edge (if $\sigma_\Ns$ is replaced by $\one$, use $\Lambda_\Ns=\Lambda^\prime$ throughout the terminal guarantee). For $f(x,u)=f_0(x)+f_1(x)u$ and a measured state $x\in\Lambda_k$, the controller solves the feasibility LP
\begin{equation}\label{eq:ctrllp}
\begin{aligned}
\text{find}\ \ & v\in\R^m,\ \gamma\in\R^{\pr{k+1}}\\
\text{s.t.}\ \ & f_0(x)+f_1(x)(\un_k+v)-\xn_{k+1}=\Dr{k+1}\gamma,\\
& \abs{v}\le r_{u,k},\qquad\abs{\gamma}\le\sigma_{k+1}-\abs{C_k}\one,
\end{aligned}
\end{equation}
and applies $u=\un_k+v$.

\begin{proposition}\label{prop:ctrl}
Assume $f$ is input-affine. Let the edge satisfy {\color{blue}the constraints of \eqref{eq:joint}}. For every $x\in\Lambda_k$, \eqref{eq:ctrllp} is feasible, and every feasible point gives $u\in\U$ and $f(x,u)+w\in\Lambda_{k+1}$ for all $w\in\W$.
\end{proposition}
\begin{proof}
Feasibility: the pair $(v^{\star},\gamma)$ of the proof of Lemma~\ref{thm:onestep} satisfies the equality, $\abs{v^{\star}}\le\varrho_k\le r_{u,k}$, and {\color{blue}$\abs\gamma\le\abs{X_k}\one+\abs{Y_k}\one\le\sigma_{k+1}-\abs{C_k}\one$}. Robustness: for a feasible point and $w=\diag(\wb)\omega$, $\norm\omega_\infty\le1$, $f(x,u)+w=\xn_{k+1}+\Dr{k+1}(\gamma+C_k\omega)$ with $\abs{\gamma+C_k\omega}\le\sigma_{k+1}$.
\end{proof}
A linear or epigraph cost such as $\norm v_\infty$ can select among feasible solutions without changing the guarantee. The bound $\abs v\le r_{u,k}$ may also be replaced by $\un_k+v\in\U$, which enlarges the feasible set and keeps the guarantee. The simulations of Section~\ref{sec:examples} use this form and minimize the largest input deviation relative to the input range. On input-affine edges certified by Proposition~\ref{prop:forward}, \eqref{eq:affine} supplies a feasible input for the LP using the corresponding certificate maps. For a general nonlinear input dependence, the selection condition \eqref{eq:ctrl} still holds, but the LP equality is no longer exact. A separate nonlinear solve or a verified conservative reformulation is required.

\section{Implementation and parameters}\label{app:params}
The steering, the certification of an edge and both passes of the refinement are compiled (C++, with Eigen for linear algebra, {\color{blue}and the interior-point methods of Appendices~\ref{app:qpdetails} and~\ref{app:jointsolver} for the two passes}); the tree and its bookkeeping are in Python. Membership and controller LPs are solved by HiGHS \cite{HuangfuHall18}. {\color{blue}The Riccati equation of the metric \eqref{eq:metric} and the bounded least-squares problems \eqref{eq:setdist} are solved with SciPy.} Table~\ref{tab:params} lists the parameters; they are the same for all examples unless stated.

\begin{table}[ht]
\centering\footnotesize
\caption{Parameters.}\label{tab:params}
\begin{tabular}{@{}p{0.6\linewidth}p{0.33\linewidth}@{}}
\toprule
Parameter & Value\\\midrule
\multicolumn{2}{@{}l}{\emph{Tree}}\\
Candidate nodes $n_{\mathrm c}$ (exploration, connection) & {\color{blue}10}, 30\\
{\color{blue}Weight $\lambda_{\mathrm b}$ of bad children in \eqref{eq:rank}} & {\color{blue}0.5}\\
Exploration phase & 80\% of the node budget\\
{\color{blue}Disturbance share $\nu$: bad child, dead end} & {\color{blue}$\ge0.5$, $\ge1$}\\
Duplicate distance & 0.02\\
Largest $\norm{\xi}_\infty$ & 0.5\\[2pt]
\multicolumn{2}{@{}l}{\emph{Steering}}\\
Number of steps $\Ns$ of an edge (bicycle, planar, 3-D quadrotor) & 20, 50, 10\\
Shortest trimmed trajectory $N_{\min}$ & 10, 10, 1\\
{\color{blue}Initial guesses per sample} & {\color{blue}1}\\
{\color{blue}Largest number of iterations $n_{\mathrm r}$} & {\color{blue}20}\\
{\color{blue}Relative tolerance on the cost $J$} & {\color{blue}$10^{-3}$}\\
Steering weights $r_u$, $\omega$ & 0.01, 1\\
{\color{blue}Nominal input box $\theta_{\mathrm s}$ (bicycle, planar, 3-D quadrotor)} & {\color{blue}0.75, 0.5, 0.5}\\
{\color{blue}Smallest safe-box radius of a safe state} & {\color{blue}0.02}\\
End-point penalty $\lambda_{\mathrm s}$ (fallback) & 0.03 (0.3)\\
Position scale $h_i$ & 1.5\,m\\
Predecessor fixed-point iteration: $\epsilon_\chi$, $k_{\max}$ & $10^{-12}$, 50\\
{\color{blue}Weights $\omega_i$ of \eqref{eq:dist}}: bicycle & 1 (heading), 0.3 (speed)\\
\quad planar quadrotor & 0.3 (pitch), 0.1 (velocities), 0.05 (pitch rate)\\
\quad 3-D quadrotor & 1 ($p_z$), 0.1 (velocities), 0.02 (thrust), 0.3 (angles)\\[2pt]
\multicolumn{2}{@{}l}{\emph{Forward certification {\color{blue}and first pass}}}\\
{\color{blue}Template directions (edge-dependent, axes)} & {\color{blue}$n$, $n$}\\
{\color{blue}Order $o$ of the propagated sets} & {\color{blue}3}\\
Riccati weight $r_{\mathrm K}$ (parent / diagonal) & 3 / 0.03\\
{\color{blue}Relative gap, first pass} & {\color{blue}0.003}\\
\multicolumn{2}{@{}l}{\emph{Second pass}}\\
Initial generators removed & $<10^{-6}$ of the longest\\
{\color{blue}Generators of $\Lambda_0$ removed after the pass} & {\color{blue}$<10^{-3}$ of the longest (scaled)}\\
{\color{blue}Directions added to the intermediate templates} & {\color{blue}$n$ axes}\\
Growth of the radii per linearization & at most 2.5\\
Relative gap{\color{blue}, second pass} & 0.03\\[2pt]
\multicolumn{2}{@{}l}{\emph{Safe boxes}}\\
Safe-box factor $\eta$ & 0.99\\\bottomrule
\end{tabular}
\end{table}

\section{Models and constraints of the numerical examples}\label{app:models}
All systems are of the form~\eqref{eq:sys}. A state is safe, $x\in\Xs$, if $x\in\Xd$ and its position $p$ lies outside every obstacle.

\subsection{Kinematic bicycle}\label{sec:bicycle}
The state is $x=(p_x,p_y,\theta,v)$ (position, heading, speed) and the input is $u=(a,\kappa)$, with acceleration $a$ and $\kappa$ the tangent of the steering angle:
\begin{equation}
\begin{aligned}
p_x^{+}&=p_x+\tau v\cos\theta+w_1,\\
p_y^{+}&=p_y+\tau v\sin\theta+w_2,\\
\theta^{+}&=\theta+\tau v\kappa/L+w_3,\\
v^{+}&=v+\tau a+w_4,
\end{aligned}
\end{equation}
with $\tau=0.02$ and $L=1$. The constraints are
\begin{equation*}
\begin{gathered}
\U=\{u:\ \abs{a}\le10,\ \abs{\kappa}\le\tan 80^{\circ}\},\\
\W=\{w:\ \abs{w}\le(2\cdot10^{-4},\,2\cdot10^{-4},\,10^{-3},\,10^{-2})\},\\
\Xd=\{x:\ 0\le p_x\le5,\ 0\le p_y\le2,\\
\hspace{4.6em}\abs{\theta}\le\pi/2,\ -2\le v\le8\},\\
\Xs=\{x\in\Xd:\ p=(p_x,p_y)\notin P_1\cup P_2\cup P_3\},\\
P_1=[1.5,3]\times[0,0.5],\quad P_2=[1.5,2.5]\times[1,2],\\
P_3=[3.5,4.5]\times[0,1],\\
\Xt=\{x:\ 3.5\le p_x\le5,\ 1.5\le p_y\le2,\\
\hspace{4.2em}\abs{\theta}\le\pi/5,\ \abs{v}\le0.3\},\\
x_0=(1.25,\,1.5,\,-\pi/4,\,3.5).
\end{gathered}
\end{equation*}

\subsection{Planar quadrotor}\label{sec:planar}
The second system is the planar quadrotor of \cite{SerryYangOzayLiuACC}. The state is $x=(p_x,p_z,\theta,v_x,v_z,q)$ (position, pitch, body velocities, pitch rate) and the inputs $u=(u_1,u_2)$ are the rotor thrusts:
\begin{equation}
\begin{aligned}
p_x^{+}&=p_x+\tau(v_x\cos\theta-v_z\sin\theta)+w_1,\\
p_z^{+}&=p_z+\tau(v_x\sin\theta+v_z\cos\theta)+w_2,\\
\theta^{+}&=\theta+\tau q+w_3,\\
v_x^{+}&=v_x+\tau(v_zq-g\sin\theta)+w_4,\\
v_z^{+}&=v_z+\tau\big(-v_xq-g\cos\theta+(u_1+u_2)/m_{\mathrm q}\big)+w_5,\\
q^{+}&=q+\tau l(u_1-u_2)/J+w_6,
\end{aligned}
\end{equation}
with $\tau=0.02$, $g=9.81$, $m_{\mathrm q}=0.486$, $l=0.25$ and $J=0.00383$. The constraints are
\begin{equation*}
\begin{gathered}
\U=\{u:\ 0\le u_i\le 2m_{\mathrm q}g,\ i=1,2\},\\
\W=\{w:\ \abs{w_i}\le2\cdot10^{-6},\ i=1,2,3,\\
\hspace{4.6em}\abs{w_i}\le2\cdot10^{-5},\ i=4,5,6\},\\
\Xd=\{x:\ 0\le p_x,p_z\le3,\ \abs{\theta}\le\pi/3,\\
\hspace{4.6em}\abs{v_x}\le3,\ \abs{v_z}\le2,\ \abs{q}\le\pi\},\\
\Xs=\{x\in\Xd:\ p=(p_x,p_z)\notin P_1\cup P_2\cup P_3\},\\
P_1=[0.25,1.25]\times[1.5,2],\quad P_2=[2,2.5]\times[0.5,1.5],\\
P_3=[1.49,1.99]\times[2,2.5],\\
\Xt=\{x:\ 2\le p_x,p_z\le3,\ \abs{\theta}\le\pi/4,\\
\hspace{4.2em}\abs{v_x},\abs{v_z}\le1,\ \abs{q}\le\pi/4\},\\
x_0=(0.5,\,0.5,\,0,\,0,\,0,\,0).
\end{gathered}
\end{equation*}

\subsection{Three-dimensional quadrotor}\label{sec:quad3d}
The third system is the reduced-order quadrotor model of \cite{SinghLandryMajumdarSlotinePavone19}, written with the $z$ axis pointing up and without the yaw angle, which does not enter the remaining equations. The state is $x=(p,v,f,\phi,\theta)$, with position $p=(p_x,p_y,p_z)$, velocity $v=(v_x,v_y,v_z)$, mass-normalized thrust $f$, roll $\phi$ and pitch $\theta$. The inputs are the rates $u=(u_f,u_\phi,u_\theta)$ of the last three states:
\begin{equation}
\begin{aligned}
p^{+}&=p+\tau v,\\
v_x^{+}&=v_x-\tau f\sin\theta+w_4,\\
v_y^{+}&=v_y+\tau f\cos\theta\sin\phi+w_5,\\
v_z^{+}&=v_z+\tau(f\cos\theta\cos\phi-g)+w_6,\\
f^{+}&=f+\tau u_f,\\
\phi^{+}&=\phi+\tau u_\phi,\\
\theta^{+}&=\theta+\tau u_\theta,
\end{aligned}
\end{equation}
with $\tau=0.2$ and $g=9.81$. The constraints are
\begin{equation*}
\begin{gathered}
\U=\{u:\ \abs{u_f}\le g,\ \abs{u_\phi},\abs{u_\theta}\le\pi\},\\
\W=\{w:\ \abs{w_i}\le0.03,\ i=4,5,6,\ \ w_i=0\ \text{otherwise}\},\\
\Xd=\{x:\ 0\le p_x\le5,\ 0\le p_y,p_z\le3,\\
\hspace{4.6em}\abs{v_x},\abs{v_y}\le3,\ \abs{v_z}\le2,\\
\hspace{4.6em}0.5g\le f\le2g,\ \abs{\phi},\abs{\theta}\le\pi/3\},\\
\Xs=\{x\in\Xd:\ p\notin P_1\cup P_2\cup P_3\},\\
P_1=[1.5,2]\times[1.2,3]\times[0,3],\\
P_2=[3,3.5]\times[0,3]\times[0,1.6],\\
P_3=[4.2,5]\times[0,1]\times[0,1.8],\\
\Xt=\{x:\ 4\le p_x\le5,\ 1.5\le p_y\le2.8,\ 0.8\le p_z\le2,\\
\hspace{4.2em}\abs{v_x},\abs{v_y},\abs{v_z}\le1,\ 0.8g\le f\le1.2g,\\
\hspace{4.2em}\abs{\phi},\abs{\theta}\le\pi/4\},\\
x_0=(0.6,\,2.4,\,0.6,\,0,\,0,\,0,\,g,\,0,\,0).
\end{gathered}
\end{equation*}

\end{document}